\documentclass[preprint,11pt]{elsarticle}

\usepackage[a4paper,left=2.2cm,right=2.2cm,top=2.4cm,bottom=2.4cm]{geometry}
\usepackage[T1]{fontenc}
\usepackage{newtxtext,newtxmath}
\usepackage{microtype}
\usepackage{bm,mathtools}
\usepackage{graphicx}
\usepackage{booktabs,array}
\usepackage{placeins}
\usepackage{xcolor}
\usepackage{pdfpages}
\usepackage[colorlinks=true,linkcolor=blue,citecolor=blue,urlcolor=blue]{hyperref}
\graphicspath{{./figures/}}
\journal{Journal of Computational Physics}

\newcommand{\Ma}{\mathit{Ma}}
\newcommand{\dd}{\mathrm{d}}
\newcommand{\lamone}{\lambda_1}
\newcommand{\nh}{\hat{n}}
\newcommand{\avg}[1]{\langle #1\rangle}
\newcommand{\bv}{\boldsymbol{v}}
\newcommand{\bc}{\boldsymbol{c}}

\newcommand{\SM}[1]{Section~\ref{S-#1} of the Supplementary Material}


\begin{document}

\begin{frontmatter}

\title{Cold-beam treatment of strong shock waves in the hard-sphere Boltzmann equation}

\author{Ehsan Roohi\corref{cor}}
\ead{roohie@umass.edu}
\cortext[cor]{Corresponding author.}
\address{Department of Mechanical and Industrial Engineering, University of Massachusetts Amherst, 160 Governors Drive, Amherst, MA 01003, USA}

\begin{abstract}
We develop cold-beam treatments for three deterministic solvers of the hard-sphere Boltzmann equation. The methods address the widely separated velocity scales of the cold upstream population and the hot downstream gas in strong shock waves, for which a uniform velocity grid needs a number of nodes growing as the Mach number cubed. Each solver computes the cold upstream population on its own velocity scale. The finite-volume and discontinuous Galerkin fast spectral solvers split the distribution into an analytic beam, whose four coefficients obey moment equations, and a smooth remainder on a velocity cube. In Tcheremissine's conservative projection method a cubature stratified over five velocity regions lowers the rejected share of the weighted collision amount at Mach 8 from 30\,\% to below $10^{-7}$. To our knowledge, this is the first direct comparison of fast spectral and conservative projection solutions for an infinitely strong hard-sphere shock in which both methods retain the full nonlinear collision integral for the scattered molecules. They give temperature overshoots of 1.305\,\% and 1.300\,\%, against 1.268\,\% from direct simulation Monte Carlo (DSMC). At Mach 5 to 15 the spectral solvers differ from DSMC by at most 0.03\,\% in density, velocity and temperatures and 0.32\,\% in the moments $m$, $R$ and $\Delta$ (relative $L_2$ norm), whose peak values are tabulated.

\end{abstract}


\end{frontmatter}

\section{Introduction}
\label{sec:intro}

The steady plane shock wave is the simplest flow in which a gas is far from equilibrium. Its end states are fixed by the Rankine--Hugoniot relations, and the fluxes of mass, momentum and energy are constant across it, so that every numerical solution carries its own check. It has been the standard test of continuum and approximate kinetic theories \cite{GilbargPaolucci1953,MottSmith1951} and of numerical methods for the Boltzmann equation \cite{Bird1970,Ohwada1993,DoduladTcheremissine2013}. A method that reproduces a strong shock evaluates the collision integral correctly for distributions very far from a Maxwellian.

Most of what is known about strong shocks comes from experiment and from the direct simulation Monte Carlo (DSMC) method \cite{Bird1994}, which converges to a solution of the Boltzmann equation as the number of simulated molecules grows \cite{Wagner1992}. Bird \cite{Bird1970} found that the density profiles of hard-sphere shocks at Mach numbers $\Ma=8$, 25 and 100 coincide when lengths are measured in upstream mean free paths. Density profiles were measured in argon \cite{Schmidt1969,Alsmeyer1976} and used to infer the intermolecular potential \cite{SturtevantSteinhilper1974}; velocity distributions measured at $\Ma=7$ in argon \cite{HoltzMuntz1983} and at $\Ma=25$ in helium \cite{PhamVanDiepEtAl1989} served to validate DSMC \cite{ErwinEtAl1991}, and molecular dynamics gives an independent check \cite{SalomonsMareschal1992,ValentiniSchwartzentruber2009}. DSMC has no difficulty with a strong shock, since each molecule carries its own velocity, and its cost has been reduced by parallel codes \cite{PlimptonEtAl2019} and improved collision schemes \cite{RoohiStefanov2016,ShojaSaniEtAl2021}. Its statistical scatter, however, limits the accuracy of the high moments and of the distribution function in the upstream part of the shock, where few molecules have been scattered. Deterministic solvers have no scatter, and several run on graphics processing units (GPUs) \cite{FrezzottiEtAl2011,KlossEtAl2010b,MalkovEtAl2015}.

Deterministic methods for the full collision integral are reviewed by Dimarco and Pareschi \cite{DimarcoPareschi2014}. The earliest shock solutions evaluated the integral by Monte Carlo quadrature on a velocity grid, for hard spheres \cite{HicksEtAl1972} and for Maxwell molecules at $\Ma=1.1$ to 10 \cite{YenNg1974}; the maximum of the temperature inside the shock \cite{Yen1966} and the singular points at its two ends \cite{ElliottBaganoff1974} were studied at that time. Discrete-velocity methods store the distribution function at the nodes of a velocity grid; they keep only the collisions whose post-collision velocities fall on nodes \cite{RogierSchneider1994,Buet1996} or distribute each post-collision velocity over neighbouring nodes so that mass, momentum and energy are conserved \cite{PanferovHeintz2002,MorrisEtAl2011}. The conservative projection method of Tcheremissine \cite{Tcheremissine1998,Tcheremissine2006} is of this kind: it evaluates the collision integral on a Korobov lattice, and its interpolation makes the collision integral of a Maxwellian vanish on any grid. It has been implemented on GPUs \cite{KlossEtAl2010,KlossEtAl2010b}, accelerated \cite{Tcheremissine2015,Tcheremissine2023b} and applied in the continuum regime \cite{Tcheremissine2023}; it is used with the conservative splitting of the transport and collision steps \cite{AristovCheremisin1980,BobylevOhwada2001}. Spectral methods represent the distribution function by a Fourier series on a periodic velocity cube \cite{PareschiPerthame1996,BobylevRjasanow1999,PareschiRusso2000}. The fast spectral method reduces the cost to $O(MN^3\log N)$ for $N^3$ nodes and $M$ directions \cite{MouhotPareschi2006,FilbetEtAl2006,GambaEtAl2017,DimarcoEtAl2018}. Discontinuous Galerkin (DG) discretisations of the velocity space also exist \cite{AlekseenkoJosyula2014,AlekseenkoLimbacher2019}.

Solutions of strong shocks by these methods are few. Ohwada \cite{Ohwada1993} solved the hard-sphere equation by finite differences for $\Ma=1.2$ to 3, Yue \cite{Yue2015} computed hard-sphere profiles at $\Ma=1.2$ to 3 with a deterministic scheme, and shocks were computed with a spectral-Lagrangian method \cite{GambaTharkabhushanam2010}. With the fast spectral method on a finite-volume grid, Wu et al.\ \cite{WuEtAl2013,WuEtAl2014} computed a hard-sphere shock at $\Ma=3$ and shocks in Lennard-Jones argon at $\Ma=2.8$ and 5, and a solution for Maxwell molecules at $\Ma=1.5$ to 7 served Yan and Shan \cite{YanShan2024} as the reference for a lattice Boltzmann model; they plotted its moments of third and fourth order. Jaiswal, Alexeenko and Hu \cite{JaiswalEtAl2019} combined the fast spectral collision term with a DG discretisation in space and explicit time stepping (DGFS). They computed hard-sphere shocks at $\Ma=1.59$ and 3 and mixture shocks at $\Ma=1.5$ and 3 \cite{JaiswalEtAl2019b}, checked against finite-difference solutions \cite{Ohwada1993,KosugeEtAl2001}, and used many GPUs \cite{JaiswalEtAl2019c}; the open code of the method was demonstrated on argon shocks at $\Ma=1.55$ and 1.75 \cite{VorozhbitEtAl2026}. Su et al.\ \cite{SuEtAl2020b} solved the steady equation by an implicit DG method with fast spectral collisions and upwind sweeps through the elements, for argon with an inverse-power-law kernel at $\Ma=2.05$ and 9. This is the strongest shock that we have found in a spectral solution of the full equation. Shocks up to $\Ma=6.5$ were computed for Maxwell molecules with two velocity components \cite{HuWang2022}, and shocks at $\Ma=6.5$ and 9 by the Burnett spectral method of Hu and Cai \cite{HuCai2020}, whose collision term is quadratic for the low moments only.

Discrete-velocity methods have gone further. Morris, Varghese and Goldstein \cite{MorrisEtAl2011} sampled the collisions on the grid by a Monte Carlo procedure and computed a travelling shock of pseudo-Maxwell molecules at $\Ma=10$, with visible noise upstream. Malkov et al.\ \cite{MalkovEtAl2015} solved the hard-sphere shock at $\Ma=4$ and 8 on a GPU, with attention to the small maximum of the temperature. Theofilis \cite{Theofilis2026} recently corrected an asymmetry of their collision operator and computed the hard-sphere shock at $\Ma=2$, 4 and 8; at $\Ma=8$ the end states reached the Rankine--Hugoniot values only after the velocity range was extended to six downstream thermal speeds beyond the mean velocity, which shows how a velocity grid that must hold both the cold beam and the hot downstream gas limits these methods. With the projection method Dodulad and Tcheremissine \cite{DoduladTcheremissine2013} computed shocks of hard spheres and of Lennard-Jones molecules for $\Ma=1.1$ to 20, up to the heat flux, and estimated the error as within $3\,\%$ for the thickness and $1\,\%$ for density and temperature. A mixture shock at $\Ma=3$ was computed in the same way \cite{SitnikovTcheremissine2025}.

In the limit $\Ma\to\infty$ at fixed upstream velocity the upstream Maxwellian becomes a delta function, and Grad \cite{Grad1969} proposed to write the distribution function as a multiple of it plus a smoother remainder. Narasimha and Das \cite{NarasimhaDas1990} solved the resulting hard-sphere equations with the full collision integral and the remainder expanded in six orthogonal modes. Cercignani, Frezzotti and Grosfils \cite{CercignaniEtAl1999} computed the infinitely strong shock by DSMC and found a temperature maximum of about $1\,\%$ above the downstream value and a singularity of the remainder at the upstream velocity. Takata, Aoki and Cercignani \cite{TakataEtAl2000} solved the equation of the remainder by finite differences, with the exact hard-sphere term for its collisions with the beam and the Bhatnagar--Gross--Krook (BGK) model \cite{BhatnagarEtAl1954} for its collisions with itself; they stated that the result should not be expected to give the precise profiles of a hard-sphere gas.

The obstacle is the same for all methods on a velocity grid. Upstream the gas is a cold, narrow beam, downstream its thermal speed grows in proportion to $\Ma$, and inside the shock both populations are present. A uniform grid that resolves the beam and covers the hot gas needs a number of nodes that grows as $\Ma^3$ (Section~\ref{sec:methods}). With a grid suited to the hot gas, a spectral method produces oscillations and negative values, and a discrete-velocity method loses the positivity of its collision step. One remedy adapts the velocity grid to the local state of the gas \cite{Aristov1977,KolobovEtAl2007,ArslanbekovEtAl2013}; the local and adaptive grids of \cite{BrullMieussens2014,BarangerEtAl2014,ChenEtAl2012} were developed for model collision terms. The other separates the cold part of the distribution, as in the bimodal form of Mott-Smith \cite{MottSmith1951,SolovchukSheu2011} and, exactly, in the limit of infinite Mach number.

Three things are therefore missing. No grid-based spectral solver separates the beam at finite Mach number, and none treats the limit. Several algorithms have been compared on the structure of shocks in a monatomic gas \cite{KowalczykEtAl2008}, but not at high Mach number, and not with the moments of third and fourth order; for strong shocks the published comparisons set one deterministic method against DSMC, so that the uncertainty of the reference profiles is not known from the differences between independent methods. And the moments beyond the heat flux are scarce. The moments $m$, $R$ and $\Delta$ of third and fourth order (Section~\ref{sec:problem}) are the quantities that moment equations must close \cite{Grad1949,Struchtrup2005,GuEmerson2009}, and they test the relaxation models \cite{BhatnagarEtAl1954,Holway1966,Shakhov1968,Mieussens2000}. DSMC profiles have been compared with the regularised moment equations \cite{TorrilhonStruchtrup2004,TimokhinEtAl2017}, Yan and Shan \cite{YanShan2024} plotted such moments for Maxwell molecules, and profiles of $m$, $R$ and $\Delta$ for hard spheres at $\Ma=8$ and 10 are reported in \cite{Roohi2026}, but we have not found them tabulated for a hard-sphere Boltzmann shock.

In this paper the hard-sphere shock is solved from $\Ma=3$ to the limit $\Ma\to\infty$ by three deterministic solvers and by DSMC. The solvers apply one principle: the cold upstream population is computed on its own velocity scale. The fast spectral method with finite volumes in space is called FSM from here on, and the steady DG fast spectral solver DGFS; the third solver is the conservative projection method on a GPU.

In FSM the distribution function is split into a beam, the upstream Maxwellian multiplied by a polynomial with four coefficients, and a remainder on a fixed velocity cube. The coefficients obey moment equations integrated from upstream, the collisions between the beam and the remainder are evaluated by a quadrature on the scale of the beam, and those within the beam from a table; the collision integral of the remainder is that of Mouhot and Pareschi \cite{MouhotPareschi2006}, unchanged. A split of this form was used by the first author in a physics-informed neural network for the same shock at $\Ma=2$ to 10 \cite{Roohi2026}: there the collision term is evaluated by the fast spectral method, and at $\Ma=3$ and 5 the beam is split off as the upstream Maxwellian times a polynomial, with its collisions in closed form. In the present work the split is built into grid-based finite-volume and DG solvers, the beam coefficients follow from moment equations, the range extends to $\Ma=50$ and to the limit, and the results are checked by independent methods.

DGFS solves the steady equation by upwind sweeps with a source iteration, as Su et al.\ \cite{SuEtAl2020b} did; the published DGFS \cite{JaiswalEtAl2019} advances in time. New here is the split inside the DG discretisation: the beam is a second DG field, found by Newton's method in each element. DGFS was run at $\Ma=3$ to 20.

In the projection method the conservative projection, the interpolation, the Korobov lattices and the GPU implementations are prior work \cite{Tcheremissine2006,KlossEtAl2010b}, and at finite Mach number the distribution function stays on one grid. New are the stratified cubature, in which the velocity nodes are divided into five regions and each of the 15 pairs of regions has its own lattice, the rule for the number of points of each lattice, the balance weight that combines the two pairs from which the same collision can be sampled, and the collision operator of the delta-function beam in the limit. At $\Ma=8$ a uniform lattice required the rejection of $30\,\%$ of the weighted collision amount to keep the solution positive; with the stratified cubature and the balance weight the rejected share is below $10^{-7}$.

In the limit $\Ma\to\infty$ the beam is a delta function in FSM and in the projection method, as in \cite{NarasimhaDas1990,TakataEtAl2000}, and the collisions of the remainder with itself are computed with the full hard-sphere collision integral on a velocity grid. We have not found an earlier deterministic solution of this limit that neither truncates nor models these collisions. To our knowledge it is computed here for the first time by two independent deterministic methods, which are compared with each other and with DSMC: the temperature overshoot is $1.305\,\%$ with FSM, $1.300\,\%$ with the projection method and $1.268\,\%$ with DSMC.

At finite Mach number, for the two spectral solvers at $\Ma=5$ to 15, the relative $L_2$ differences from DSMC are at most $0.03\,\%$ in density, velocity and the two temperatures and $0.32\,\%$ in $m$, $R$ and $\Delta$; those of the projection method, and of FSM at $\Ma\ge20$, are larger (Section~\ref{sec:results}). The density thickness, the temperature overshoot and the extreme values of $T_{xx}$, $\sigma$, $q$, $m$, $R$ and $\Delta$ are tabulated for every method.

Section~\ref{sec:problem} states the problem, the moments and the measures of difference. Section~\ref{sec:methods} describes the four methods, and Section~\ref{sec:verification} the tests of each. Section~\ref{sec:results} compares the solutions: the profiles and peak values of the moments, their dependence on the Mach number, the limit $\Ma\to\infty$ and the computing time. Section~\ref{sec:conclusions} gives the conclusions. Formulas of the published methods and additional convergence tables are in the Supplementary Material.

\section{Problem and definitions}
\label{sec:problem}

\subsection{Equation, boundary states and units}
\label{sec:problem:equation}

A monatomic gas of hard spheres of diameter $d$ and mass $m_0$ flows in the $x$ direction through a steady plane shock. Its distribution function $f(x,\bv)$ of the molecular velocity $\bv=(v_x,v_y,v_z)$ is normalised to the mass density, $\rho=\int f\,\dd\bv$, and satisfies
\begin{equation}
v_x\,\frac{\partial f}{\partial x}=Q(f,f),
\label{eq:problem:boltzmann}
\end{equation}
with the collision integral
\begin{equation}
Q(f,f)(\bv)=\frac{d^2}{4m_0}\int_{\mathbb{R}^3}\int_{S^2}v_r\,
\bigl[f(\bv')f(\bv_*')-f(\bv)f(\bv_*)\bigr]\,\dd\boldsymbol{\omega}\,\dd\bv_* ,
\label{eq:problem:Q}
\end{equation}
where $v_r=|\bv-\bv_*|$ is the relative speed. The unit vector $\boldsymbol{\omega}$ runs over the sphere $S^2$ and gives the direction of the relative velocity after the collision,
\begin{equation}
\bv'=\tfrac12(\bv+\bv_*)+\tfrac12v_r\,\boldsymbol{\omega},\qquad
\bv_*'=\tfrac12(\bv+\bv_*)-\tfrac12v_r\,\boldsymbol{\omega}.
\label{eq:problem:post}
\end{equation}
Hard spheres scatter isotropically in this variable, and the total cross-section is $\pi d^2$. The dependence of $f$ on $x$ is not written in \eqref{eq:problem:Q}.

Far upstream ($x\to-\infty$, $i=1$) and far downstream ($x\to+\infty$, $i=2$) the gas is in equilibrium,
\begin{equation}
f\to M_i=\frac{\rho_i}{(2\pi RT_i)^{3/2}}\exp\!\left(-\frac{|\bv-u_i\boldsymbol{e}_x|^2}{2RT_i}\right),
\label{eq:problem:bc}
\end{equation}
where $R$ is the specific gas constant and $\boldsymbol{e}_x$ the unit vector along $x$. The upstream velocity is $u_1=\Ma\,(5RT_1/3)^{1/2}$ with the Mach number $\Ma$, and the downstream state follows from the Rankine--Hugoniot relations
\begin{equation}
\frac{\rho_2}{\rho_1}=\frac{u_1}{u_2}=\frac{4\Ma^2}{\Ma^2+3},\qquad
\frac{T_2}{T_1}=\frac{(5\Ma^2-1)(\Ma^2+3)}{16\,\Ma^2}.
\label{eq:problem:rh}
\end{equation}
The solution is determined up to a shift in $x$.

Densities are measured in $\rho_1$, temperatures in $T_1$, velocities in $\sqrt{RT_1}$ and lengths in the upstream mean free path
\begin{equation}
\lamone=\frac{1}{\sqrt{2}\,\pi n_1 d^2},
\label{eq:problem:lambda}
\end{equation}
where $n_1=\rho_1/m_0$ is the upstream number density. In these units $u_1=\Ma\sqrt{5/3}$, the factor in front of the integral in \eqref{eq:problem:Q} becomes $1/(4\sqrt{2}\,\pi)$, and a gas at rest with density $\rho$ and temperature $T$ has the mean collision frequency $\rho\,(8T/\pi)^{1/2}$. The mean free path of hard spheres does not depend on temperature, so that the downstream mean free path is $\lamone\rho_1/\rho_2$, which lies between $\lamone/3$ and $\lamone/4$ for $\Ma\ge3$. From here on all quantities are dimensionless unless units are written.

\subsection{Moments}
\label{sec:problem:moments}

Angle brackets denote $\avg{\psi}=\int\psi f\,\dd\bv$. The density, velocity and temperature are
\begin{equation}
\rho=\avg{1},\qquad \rho u=\avg{v_x},\qquad 3\rho\theta=\avg{C^2},\qquad \theta=RT,
\label{eq:problem:rhouT}
\end{equation}
with the peculiar velocity $\bc=\bv-u\boldsymbol{e}_x$, its component $c_x$ along $x$ and $C^2=|\bc|^2$. The distribution function is symmetric about the $x$ axis, so that each tensor moment has one independent component. We use the longitudinal temperature $T_{xx}$ and the following moments, which are those of the regularised moment equations reduced to one dimension:
\begin{subequations}
\label{eq:problem:moments}
\begin{align}
\rho RT_{xx} &= \avg{c_x^2}, &
\sigma &= \avg{c_x^2-\tfrac13 C^2}, &
q &= \tfrac12\avg{C^2 c_x}, \\
m &= \avg{c_x^3-\tfrac35\,c_xC^2}, &
R &= \avg{(C^2-7\theta)(c_x^2-\tfrac13 C^2)}, &
\Delta &= \avg{C^4}-15\rho\theta^2 .
\end{align}
\end{subequations}
Here $\sigma$ is the $xx$ component of the stress deviator, $q$ the heat flux along $x$, and $RT_{xx}=\theta+\sigma/\rho$. The gas constant appears only in the products $RT$, $RT_1$ and $RT_2$; $R$ alone is the fourth-order moment. The moments $\sigma$, $q$, $m$, $R$ and $\Delta$ vanish for a Maxwellian. A moment of order $k$ in the velocity is given in units of $\rho_1(RT_1)^{k/2}$.

Integration of \eqref{eq:problem:boltzmann} over $\bv$ with the weights $1$, $v_x$ and $|\bv|^2/2$ gives three constant fluxes,
\begin{subequations}
\label{eq:problem:fluxes}
\begin{align}
\rho u&=\rho_1u_1,\\
\rho u^2+\rho\theta+\sigma&=\rho_1u_1^2+\rho_1\theta_1,\\
\rho u\left(\tfrac12u^2+\tfrac52\theta\right)+u\sigma+q&=\rho_1u_1\left(\tfrac12u_1^2+\tfrac52\theta_1\right).
\end{align}
\end{subequations}
Their constancy is used as a test of every solution; the largest relative deviation of the three fluxes from their upstream values is called the flux error. The first two relations give $T_{xx}$ as a function of the density alone, so that $T_{xx}$ tests the density profile a second time.

The position inside the shock is measured by the normalised density
\begin{equation}
\nh=\frac{\rho-\rho_1}{\rho_2-\rho_1},
\label{eq:problem:nh}
\end{equation}
and all profiles are shifted so that $\nh=1/2$ at $x=0$. The normalised rises of the temperatures, $\hat T=(T-T_1)/(T_2-T_1)$ and $\hat T_{xx}=(T_{xx}-T_1)/(T_2-T_1)$, are defined in the same way. The density thickness is
\begin{equation}
\delta_\rho=\frac{\rho_2-\rho_1}{\max_x(\dd\rho/\dd x)} .
\label{eq:problem:thickness}
\end{equation}
The value of $\delta_\rho$ depends on how the derivative is taken from discrete data. In the tables of Section~\ref{sec:results} the thickness of every solution that is given on points is obtained from a local polynomial of fifth degree fitted to the density over $\pm0.4\,\lamone$ about the steepest point, which is the estimator used for DSMC; the DGFS value is the largest slope of its piecewise polynomial. The verification tests of Section~\ref{sec:verification} use the finite differences of each solver, which changes the value by up to $0.3\,\%$.

\subsection{The limit of infinite Mach number}
\label{sec:problem:inf}

For hard spheres the limit $\Ma\to\infty$ exists at fixed $\rho_1$, $u_1$ and $\lamone$, because $\lamone$ does not depend on the upstream temperature. The natural variables are then $\rho_1$, $u_1$ and $\lamone$: velocities are measured in $u_1$, $\theta$ in $u_1^2$, and a moment of order $k$ in $\rho_1u_1^k$. In these variables the upstream temperature is $\theta_1/u_1^2=3/(5\Ma^2)$. As $\Ma\to\infty$ it vanishes, the upstream Maxwellian becomes
\begin{equation}
M_1\to\rho_1\,\delta(\bv-u_1\boldsymbol{e}_x),
\label{eq:problem:delta}
\end{equation}
and \eqref{eq:problem:rh} gives the downstream state
\begin{equation}
\rho_2=4\rho_1,\qquad u_2=\tfrac14u_1,\qquad RT_2=\tfrac{3}{16}u_1^2 .
\label{eq:problem:rhinf}
\end{equation}
Equation \eqref{eq:problem:boltzmann} is unchanged, and the factor in front of the collision integral remains $1/(4\sqrt{2}\,\pi)$. All results for this limit are normalised with the exact downstream temperature of \eqref{eq:problem:rhinf}. The profiles at finite Mach number, written in the same variables, tend to those of this limit. For this reason the peak values of the moments are given below in units of $\rho_1u_1^k$ at every Mach number; in these units the peak values of $\sigma$, $q$, $m$, $R$ and $\Delta$ change by less than a factor of $1.5$ between $\Ma=3$ and $\Ma\to\infty$.

\subsection{Measures of difference between two solutions}
\label{sec:problem:difference}

Two solutions are compared as follows. Both are shifted to $\nh=1/2$ at $x=0$. One of them, the reference, is given at the points $x_i$; the other is interpolated linearly to these points. The comparison uses the points with $|x_i|\le W$, where $W$ is the largest integer, not above 40, for which both solutions cover the interval. For a profile $\phi$ with reference $\phi^{\mathrm{ref}}$ the difference is measured by
\begin{equation}
E_\phi=\left[\frac{\sum_i\bigl(\phi_i-\phi_i^{\mathrm{ref}}\bigr)^2}{\sum_i\bigl(\phi_i^{\mathrm{ref}}-\phi_0\bigr)^2}\right]^{1/2},
\label{eq:problem:Ejump}
\end{equation}
where $\phi_0$ is the upstream value of the reference for $\phi\in\{\rho,u,T,T_{xx}\}$ and zero for $\phi\in\{\sigma,q,m,R,\Delta\}$. The first four quantities do not vanish outside the shock, and their difference is therefore referred to the norm of the rise of the reference above its upstream value and not to their magnitude. Besides these integral measures we compare $\delta_\rho$ and the extreme values of $T$, $T_{xx}$, $\sigma$, $q$, $m$, $R$ and $\Delta$.

\section{Numerical methods}
\label{sec:methods}
Four methods are used. FSM (Section~\ref{sec:fsm}) and DGFS (Section~\ref{sec:dgfs}) evaluate the collision integral with the fast spectral method and differ in the discretisation of $x$. The projection method (Section~\ref{sec:projection}) works on a discrete velocity grid and shares nothing with the first two beyond the equation. The fourth is DSMC (Section~\ref{sec:dsmc}). Each deterministic solver runs on one GPU. FSM was run at $\Ma=3$, 5, 8, 10, 15, 20, 30 and 50 and in the limit $\Ma\to\infty$, DGFS at $\Ma=3$, 5, 8, 10, 15 and 20, and the projection method at $\Ma=3$, 5, 8, 10, 15 and 20 and in the limit. The two deterministic solutions of the limit are therefore those of FSM and of the projection method.

\begin{figure}[t]
\centering
\includegraphics[width=\textwidth]{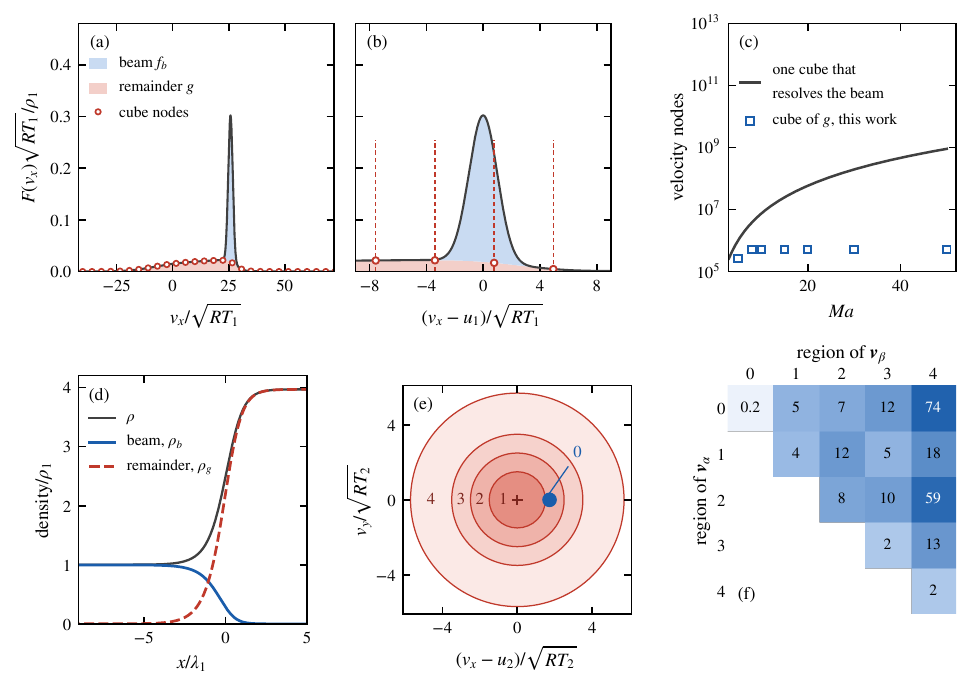}
\caption{The difficulty at large Mach number and its treatment, for $\Ma=20$. (a) Reduced distribution $F(v_x)=\int f\,\dd v_y\,\dd v_z$ of the FSM solution at $x=-\lamone$, as the sum of the beam $f_b$ and the remainder $g$; circles: nodes of the velocity cube of $80^3$ nodes. (b) The same near the beam velocity; dashed lines mark the nodes. (c) Number of nodes of one cube with a step of $0.75\sqrt{RT_1}$, which resolves the beam, and of the cube used here for $g$. (d) Density of the beam, of the remainder and of the gas through the shock. (e) Velocity regions of the stratified cubature of the projection method in the $(v_x,v_y)$ plane: region 0 is the ball of radius $4\sqrt{RT_1}$ about the beam velocity, regions 1 to 4 are bounded by the spheres of radii $1.5$, $2.5$, $3.5$ and $5.7\sqrt{RT_2}$ about the downstream velocity. (f) Number of lattice points drawn in one time step for each pair of regions, in units of $10^5$.}
\label{fig:schematic}
\end{figure}

All deterministic methods meet the same difficulty when the Mach number is large (Fig.~\ref{fig:schematic}a,b). Upstream, the gas is a cold beam: its velocities lie within a few units of $\sqrt{RT_1}$ around $u_1=\Ma\sqrt{5/3}$. Downstream, the thermal speed is $\sqrt{RT_2}\approx0.56\,\Ma$ in the same units, and the velocity domain must extend several thermal speeds to each side. At $\Ma=20$ the beam is centred at $25.8$ and the temperature ratio is $126$. Inside the shock both populations are present at the same position: molecules of the upstream gas that have not yet collided form a narrow peak on the broad distribution of the molecules that have. A uniform grid that resolves both needs a number of nodes that grows as $\Ma^3$ (Fig.~\ref{fig:schematic}c). The velocity cube of the spectral solvers (Section~\ref{sec:fsm}) with $80^3$ nodes has a step of $0.37\sqrt{RT_2}$, which is $2.1$ at $\Ma=10$ and $4.2$ at $\Ma=20$, so that the upstream Maxwellian falls between the nodes; a step of $0.75$, which resolves it, would require about $195^3$ nodes at $\Ma=10$ and $291^3$ at $\Ma=15$ for the cube \eqref{eq:fsm:grid} with $s_f=1$, and more with the factor $s_f=1.15$ that is used from $\Ma=8$. With a step that suits the hot gas, a spectral method produces oscillations and negative values, and a discrete-velocity method loses the positivity of its collision step.

The three deterministic solvers apply one principle: the cold upstream population is computed on its own velocity scale. In the two spectral solvers the beam is split from the distribution function,
\begin{equation}
f(x,\bv)=f_b(x,\bv)+g(x,\bv),
\label{eq:methods:split}
\end{equation}
where $f_b$ is the upstream Maxwellian multiplied by a polynomial of low degree whose coefficients depend on $x$, and $g$ is the remainder. Only $g$ is represented on the velocity cube. It is smooth on the scale of the cube step, because the molecules scattered out of the beam have a wide distribution (Fig.~\ref{fig:schematic}a). The beam is used up by collisions with these molecules: at $\Ma=20$ it carries more than $98\,\%$ of the density at $x=-4\,\lamone$, half of it at $x=-\lamone$ and less than $0.1\,\%$ at $x=2\,\lamone$ (Fig.~\ref{fig:schematic}d). The three kinds of collision are evaluated separately: those within $g$ by the fast spectral method, those between the beam and $g$ by a quadrature on the scale of the beam, and those within the beam from a table. In the projection method at finite Mach number the distribution function is not split and stays on one grid. Here the cubature of the collision integral is adapted to the two velocity scales: it is divided between a ball around the beam and spherical shells around the downstream velocity (Fig.~\ref{fig:schematic}e), so that the number of integration points of each pair of regions follows the size of the collision term there. Most points go to the collisions of the beam with the fast molecules of the outermost shell (Fig.~\ref{fig:schematic}f): there the distribution function differs by five orders of magnitude between the two partners. In the limit $\Ma\to\infty$ the beam is a delta function, and it is split from the distribution function both in FSM and in the projection method. DSMC needs no such step, because particles represent any velocity; its cost is set by the cell size and by the number of samples.

\begin{figure}[tp]
\centering
\includegraphics[width=\textwidth]{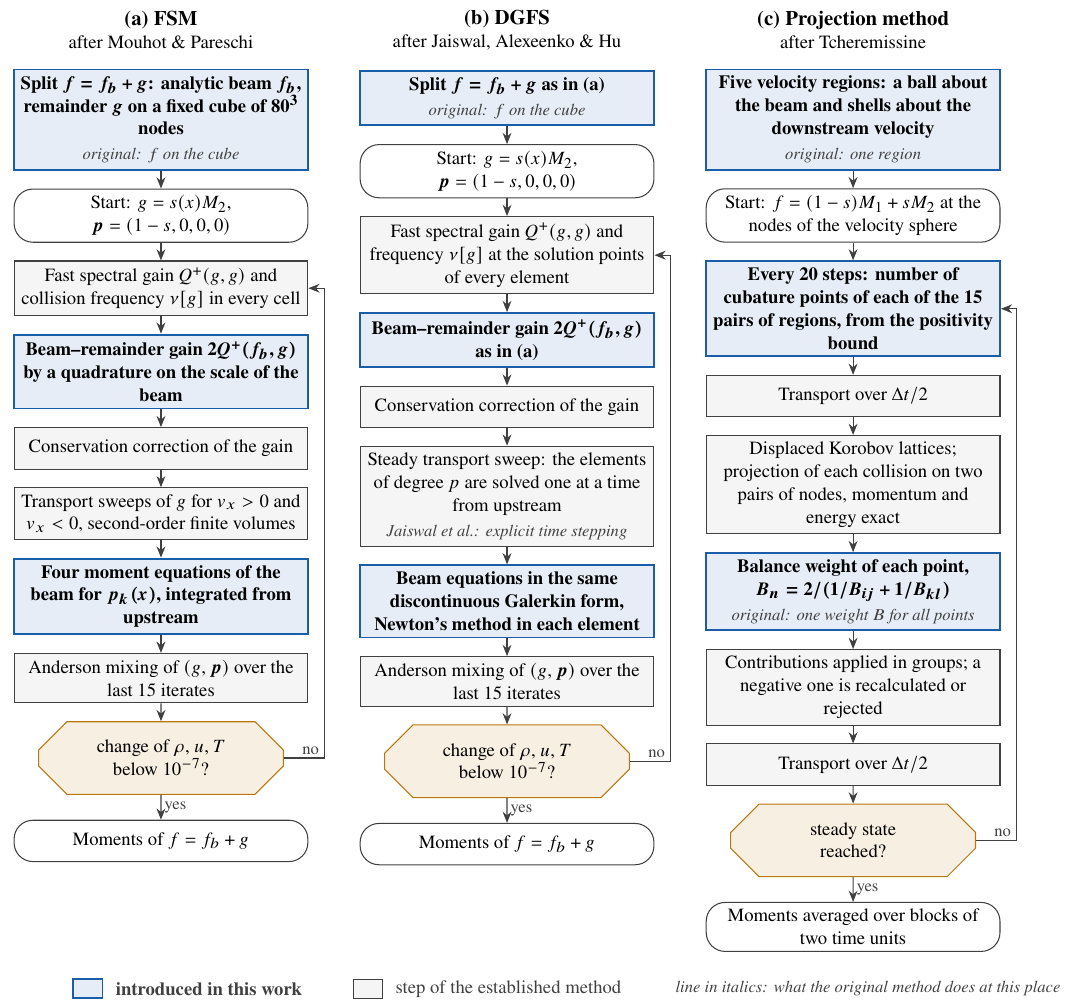}
\caption{Algorithms of the three deterministic solvers: (a) FSM, built on the fast spectral method of Mouhot and Pareschi \cite{MouhotPareschi2006}; (b) DGFS, built on the method of Jaiswal, Alexeenko and Hu \cite{JaiswalEtAl2019}; (c) the projection method of Tcheremissine \cite{Tcheremissine2006}. Grey boxes are steps of established methods. Blue boxes with bold text are the steps introduced in this work, and a line in italics states what the original method does at that place.}
\label{fig:flowcharts}
\end{figure}

Fig.~\ref{fig:flowcharts} shows the three algorithms and marks what is new in each. In FSM the spectral evaluation of $Q(g,g)$ is that of Mouhot and Pareschi \cite{MouhotPareschi2006}. Added to it are the split \eqref{eq:methods:split} at finite Mach number, in the form introduced in \cite{Roohi2026} and here with four beam coefficients that follow from moment equations, the quadrature for the collisions between the beam and the remainder, which has two forms, and the table for the collisions within the beam. DGFS differs from the method of Jaiswal, Alexeenko and Hu \cite{JaiswalEtAl2019}, which advances the solution in time by an explicit scheme, in that the steady equation is solved by upwind sweeps through the elements. Such sweeps are established in steady discontinuous Galerkin transport solvers and are not new. New in DGFS is the beam split inside the discontinuous Galerkin discretisation, in which the beam is a second discontinuous Galerkin field whose equations are solved by Newton's method in each element. In the projection method the conservative projection of each collision, the interpolation of the post-collision product, the Korobov lattices and the implementation on GPUs are prior work \cite{Tcheremissine2006,KlossEtAl2010,KlossEtAl2010b}. New are the five velocity regions with a lattice for each of their 15 pairs, the rule that fixes the number of points of each lattice, the balance weight of multiple importance sampling that makes the stratified sum consistent, and the collision operator for the delta-function beam of the limit.

\paragraph{Use of a generative AI tool in the codes}
The FSM, DGFS and projection codes and the DSMC code were written and tested with the assistance of a generative AI tool (Claude, Anthropic) under the direction of the author. Their correctness rests on the checks reported in Sections~\ref{sec:verification} and~\ref{sec:results}: the constancy of the fluxes of mass, momentum and energy across the shock, the exact relation between the mean velocity and the longitudinal temperature $T_{xx}$, the convergence with the cell size, the velocity step and the number of directions, the agreement between the independent methods, and the comparison with published solutions. The published solutions are the tables of Ohwada \cite{Ohwada1993} at $\Ma=3$ and of Dodulad and Tcheremissine \cite{DoduladTcheremissine2013} at $\Ma=3$ and 8, with which the DSMC solutions were compared, and a solution of the time-dependent solver of \cite{JaiswalEtAl2019} at $\Ma=1.59$, with which the steady DGFS solver was compared.

\subsection{Fast spectral method with finite volumes (FSM)}
\label{sec:fsm}

The collisions within the remainder, $Q(g,g)$, are evaluated with the fast spectral method of Mouhot and Pareschi \cite{MouhotPareschi2006}, which is described first and is used unchanged. Added to it are the split at finite Mach number, in the form introduced in \cite{Roohi2026} and here with four beam coefficients that follow from moment equations, the quadrature for the collisions between the beam and the remainder in its two forms, and the table for the collisions within the beam; they are described in the second paragraph below.

\paragraph{Collision integral on the velocity cube}
\label{sec:fsm:cube}
The collision integral \eqref{eq:problem:Q} is the difference of a gain and a loss,
\begin{equation}
Q(f,f)=Q^{+}(f,f)-\nu[f]\,f ,
\label{eq:fsm:Q}
\end{equation}
with the collision frequency $\nu[f]$. The fast spectral method starts from the Carleman form of the gain, in which the two post-collision velocities lie on a line through $\bv$ and on the plane through $\bv$ normal to that line. With both integrals truncated at a radius $R_c$,
\begin{equation}
Q^{+}(f,f)(\bv)=C_{\mathrm{HS}}\int_{S^2_+}\dd\boldsymbol{e}\;L_{\boldsymbol e}[f](\bv)\,P_{\boldsymbol e}[f](\bv),\qquad C_{\mathrm{HS}}=\frac{1}{\pi\sqrt2},
\label{eq:fsm:carleman}
\end{equation}
\begin{equation}
L_{\boldsymbol e}[f](\bv)=\int_{-R_c}^{R_c}|s|\,f(\bv+s\boldsymbol e)\,\dd s,\qquad
P_{\boldsymbol e}[f](\bv)=\int_{\boldsymbol y\cdot\boldsymbol e=0,\;|\boldsymbol y|\le R_c}f(\bv+\boldsymbol y)\,\dd^2y ,
\label{eq:fsm:lineplane}
\end{equation}
where $S^2_+$ is a half sphere and $C_{\mathrm{HS}}$ is the constant of \eqref{eq:problem:Q} for hard spheres in the units of Section~\ref{sec:problem}. Both factors are convolutions, so each is a multiplication of the Fourier transform of $f$ by a kernel mode; the modes are given in \SM{app:fsm}. The integral over $\boldsymbol e$ is replaced by a quadrature with directions $\boldsymbol e_m$ and weights $w_m$,
\begin{equation}
Q^{+}(f,f)\simeq C_{\mathrm{HS}}\sum_{m=1}^{M}w_m\,L_{\boldsymbol e_m}[f]\,P_{\boldsymbol e_m}[f],
\label{eq:fsm:discrete}
\end{equation}
and the collision frequency follows from one more convolution. The directions are
\[
\boldsymbol e=(\sin\vartheta\cos\varphi,\ \sin\vartheta\sin\varphi,\ \cos\vartheta),
\]
with $M_\vartheta$ Gauss--Legendre points in $\cos\vartheta\in(0,1)$ and $M_\varphi$ equally spaced azimuths. All solutions used in Section~\ref{sec:results}, for $\Ma=3$ to 50 and in the limit, use $M_\vartheta\times M_\varphi=12\times24$, that is $M=288$ directions. A rule with $16\times32$ directions was used as a test at $\Ma=3$ and 8, and a rule with $8\times16$, that is $M=128$ directions, at $\Ma=20$ and in the limit (Section~\ref{sec:ver:fsm}).

The velocity grid is a cube of $N^3$ cell-centred nodes with half-width $L$ and step $\Delta v=2L/N$, centred at $(v_c,0,0)$:
\begin{equation}
\begin{aligned}
v_c&=\tfrac12(u_1+u_2), & S&=s_f\left[\tfrac12(u_1-u_2)+5\sqrt{RT_2}\right],\\
R_c&=2S, & L&=\tfrac12\bigl(3+\sqrt2\bigr)S .
\end{aligned}
\label{eq:fsm:grid}
\end{equation}
Here $S$ is the radius of the ball that is taken to contain the distribution function. The ball covers both Rankine--Hugoniot states and five thermal speeds of the hot gas. The factor $s_f$ is 1 at $\Ma=3$ and 5, where $N=64$, and 1.15 from $\Ma=8$, where $N=80$; the step is then $0.39$ to $0.40\sqrt{RT_2}$ and $0.37\sqrt{RT_2}$. The relations $R_c=2S$ and $L=(3+\sqrt2)S/2$ are the support rule of the classical spectral method \cite{PareschiRusso2000}, which keeps the periodic images of the ball out of the collision integral. For the Carleman form Mouhot and Pareschi \cite{MouhotPareschi2006} give the stricter condition $R_c=2S$, $L\ge(1+3\sqrt2)S/2\approx2.62\,S$, because truncating both integrals at $R_c$ bounds the relative velocity only by $\sqrt2R_c$. The cube used here, with $L\approx2.21\,S$, does not meet this condition, so that collisions with periodic images are not excluded by construction. Such collisions do not conserve momentum and energy, and their effect is contained in the conservation defect defined below; it was not measured separately.

No filter is applied to the Fourier modes. The gain is kept only at nodes inside the ball of radius $1.05\,S$ about the centre; the rest of the cube is padding for the periodic convolution. Because the shock is symmetric about the $x$ axis, $f$ is stored only at the distinct pairs $(v_x,v_\perp^2)$ of the cube, $v_\perp^2=v_y^2+v_z^2$, which is about one tenth of $N^3$ values. One evaluation of \eqref{eq:fsm:discrete} needs one forward and $2M+1$ inverse real transforms, so its cost is of order $MN^3\log N$ per cell of $x$.

At $\Ma=3$ the cube with $N=64$ has $\Delta v=0.75$ and resolves the upstream gas; with $N=48$ ($\Delta v=1.0$) the iteration does not converge. At higher Mach number the upstream Maxwellian falls between the nodes (Section~\ref{sec:methods}), and the beam is separated.

\paragraph{Separation of the upstream beam}
\label{sec:fsm:split}
The distribution function is written as $f=f_b+g$. The beam is the upstream Maxwellian times a polynomial with four coefficients that depend on $x$ only,
\begin{equation}
f_b(x,\bv)=M_1(\boldsymbol w)\sum_{k=0}^{3}p_k(x)\,b_k(\boldsymbol w),
\label{eq:fsm:beam}
\end{equation}
where $\boldsymbol w=\bv-u_1\boldsymbol e_x$ is the velocity relative to the beam, $M_1=(2\pi)^{-3/2}\exp(-|\boldsymbol w|^2/2)$, and the basis is $(b_0,b_1,b_2,b_3)=(1,\,w_x,\,w_x^2,\,w_\perp^2)$ with $w_\perp^2=v_y^2+v_z^2$. The remainder $g$ is stored on the cube. Since $Q$ is bilinear, $Q(f,f)=Q(g,g)+2Q(f_b,g)+Q(f_b,f_b)$ exactly, and only $g$ passes through the transforms. The terms are distributed between two equations. The remainder receives all the gain of the collisions that involve $g$, and loses by collisions with $g$ and with the beam:
\begin{equation}
v_x\frac{\partial g}{\partial x}=G-\nu g,\qquad G=Q^{+}(g,g)+2Q^{+}(f_b,g),\qquad \nu=\nu[g]+\nu[f_b].
\label{eq:fsm:rest}
\end{equation}
The beam loses by collisions with $g$ and is redistributed by collisions within itself, $v_x\partial_xf_b=-f_b\,\nu[g]+Q(f_b,f_b)$. This equation is satisfied in its moments with $b_0,\dots,b_3$, which gives four ordinary differential equations for $\boldsymbol p=(p_0,\dots,p_3)$:
\begin{equation}
\frac{\dd}{\dd x}\sum_kA_{jk}\,p_k=-\sum_kN_{jk}[g]\,p_k+\sum_{k,l}C_{jkl}\,p_kp_l ,
\label{eq:fsm:beameq}
\end{equation}
\begin{equation}
\begin{aligned}
A_{jk}&=\int b_jb_k\,v_xM_1\,\dd\boldsymbol w,\qquad
N_{jk}[g]=\int b_jb_k\,\nu[g]\,M_1\,\dd\boldsymbol w,\\
C_{jkl}&=\int b_j\,Q(M_1b_k,M_1b_l)\,\dd\boldsymbol w .
\end{aligned}
\label{eq:fsm:beammat}
\end{equation}
The sum of \eqref{eq:fsm:rest} and the beam equation is the Boltzmann equation. The only approximation of the split is that the part of $-f_b\nu[g]+Q(f_b,f_b)-v_x\partial_xf_b$ outside the four moments is dropped. Because $1$, $v_x$ and $|\bv|^2$ are combinations of the $b_k$, the dropped part carries no mass, momentum or energy. Its size was not measured separately; the error of the split is known only from the comparison of solutions with and without it at $\Ma=3$ and from the comparison with the other methods (see the range of validity below). The split is the finite-Mach-number form of the one that Narasimha and Das \cite{NarasimhaDas1990} and Takata, Aoki and Cercignani \cite{TakataEtAl2000} used for the infinitely strong shock.

The integrals $A_{jk}$ and $N_{jk}$ are evaluated with a tensor Gauss--Hermite rule of $13^3$ points in $\boldsymbol w$. The rule is exact for $A_{jk}$. For $N_{jk}$ the frequency $\nu[g]$ is evaluated at the Gauss--Hermite points by trigonometric interpolation, that is by summing its Fourier series there. The coefficients $\boldsymbol p$ are integrated from upstream. The beam--beam coefficients $C_{jkl}$ do not depend on $x$ or on the Mach number and are computed once on a separate cube centred on the beam, and the frequency $\nu[f_b]$ is known in closed form (\SM{app:fsm}).

The gain of the beam--remainder collisions, $2Q^{+}(f_b,g)$, is evaluated with a quadrature on the scale of the beam, in two forms (\SM{app:fsm}). Within five upstream thermal speeds of the beam it is taken in the form \eqref{eq:fsm:discrete}, with the line integral of $g$, which comes from the transform that is already computed for $Q^{+}(g,g)$, and the plane integral of the beam, which is known in closed form. Far from the beam the plane integral of the beam differs from zero only in a band of directions of angular width of order $1/|\boldsymbol w|$, which a fixed set of directions does not resolve. There the roles are exchanged: the beam is integrated with a Gauss--Hermite rule of $9^3$ points, and each beam point contributes to the gain at $\bv$ the integral of $g$ over the plane through $\bv$ normal to the line that joins the two velocities, divided by their distance. These plane integrals of $g$ are taken from a table that is computed in every cell of $x$ from the transform of $g$. The two forms are blended between five and seven thermal speeds, and the narrow function $f_b$ never appears on the cube.

\paragraph{Range of validity of the split}
\label{sec:fsm:validity}
The split has a lower limit in the Mach number. The four characteristic speeds of \eqref{eq:fsm:beameq} lie between $u_1-\sqrt3$ and $u_1+\sqrt3$, in units of $\sqrt{RT_1}$. They are all positive, so that $\boldsymbol p$ can be integrated from upstream, only for $\Ma>1.34$. Above this bound the split is still inaccurate as long as the beam and the hot gas overlap in velocity space, because the part of the beam equation outside the four moments, which is dropped, is then not small. At $\Ma=1.59$, where the slowest characteristic speed is $u_1-\sqrt3=0.32$, the iteration with the split did not converge (Section~\ref{sec:ver:dgfs}). At $\Ma=3$ one cube of $64^3$ nodes still resolves both gases, and DGFS solutions with and without the split were compared: they differed by $0.02\,\%$ in $\rho$, $0.05\,\%$ in $T$, $0.18\,\%$ in $q$ and $0.17\,\%$ in the thickness, but by $0.6$ and $0.8\,\%$ in the fourth-order moments $R$ and $\Delta$, and the comparison with DSMC showed that the solution with the split is the one in error. From $\Ma=5$ the differences of the solutions with the split from DSMC lie within the ranges given in Section~\ref{sec:results:profiles}. The split was not tested between $\Ma=3$ and 5, so that the Mach number from which it is accurate is known only to lie in this interval. The rule followed here is one cube without the split ($f_b=0$) at $\Ma=3$ and the split from $\Ma=5$. It was followed in FSM; the DGFS solution at $\Ma=3$ was computed with the split, and its fourth-order moments carry the error given above.

\paragraph{Conservation correction}
\label{sec:fsm:cons}
The spectral evaluation does not conserve mass, momentum and energy exactly. In every cell of $x$ the gain is therefore multiplied by a polynomial with three coefficients,
\begin{equation}
G\;\leftarrow\;G\,\bigl(1+a_0+a_1\hat c_x+a_2\hat c^{\,2}\bigr),\qquad\hat{\boldsymbol c}=\frac{\bv-v_c\boldsymbol e_x}{\sqrt{RT_2}},
\label{eq:fsm:corr}
\end{equation}
and the $a_b$ are chosen so that the mass, momentum and energy of the discrete source of $g$ and of the beam source of \eqref{eq:fsm:beameq} together vanish (\SM{app:fsm}). The correction is not applied in a cell where a coefficient would exceed 0.3 in magnitude or where the loss rate is negligible, which happens only far upstream, where $g$ is smaller than the absolute error of the transforms. The relative conservation defect $\varepsilon$, the largest of the three moments of the uncorrected source divided by the corresponding moment of the loss, is recorded and is used in Section~\ref{sec:ver:fsm} as a measure of the accuracy of the collision term.

\paragraph{Boundary conditions and grid in $x$}
\label{sec:fsm:x}
At the upstream end the incoming distribution ($v_x>0$) is the upstream Maxwellian, that is $g=0$ and $\boldsymbol p=(1,0,0,0)$. At the downstream end the incoming distribution ($v_x<0$) is the Rankine--Hugoniot Maxwellian $M_2$. No condition is imposed on outgoing molecules, and the beam needs no downstream condition. The $x$ axis is divided into cells of width $\Delta x$ in the core $-5\le x/\lamone\le4$; outside the core the width grows by $5\,\%$ from cell to cell up to $\lamone$. The domain is $-30.7\le x/\lamone\le12.4$, with 177 cells for $\Delta x=0.1\,\lamone$ and 292 for $\Delta x=0.05\,\lamone$. At $\Ma=3$, where the shock is wider, the core is $-8\le x/\lamone\le6$ and the grid with $\Delta x=0.05\,\lamone$ has 384 cells. The upstream end must lie beyond the fastest molecules that the hot gas sends upstream. For hard spheres these do not travel far: when the thermal spread of the beam is neglected, a molecule with $v_x<0$ in a beam of density $\rho_b$ has a collision frequency of at least $\rho_b(u_1+|v_x|)/\sqrt2$, so its free path is shorter than $\sqrt2\,\lamone\rho_1/\rho_b$ whatever its speed. In the solutions the density of $g$ fell from about $3\times10^{-3}\rho_1$ at $x=-5\,\lamone$ to less than $10^{-5}\rho_1$ at $x=-10\,\lamone$ and less than $2\times10^{-7}\rho_1$ at $x=-15\,\lamone$ for $\Ma=5$ to 50.

\paragraph{Discretisation and iteration}
The scheme is a finite-volume scheme in flux form with second-order upwind values at the cell faces and an implicit loss, \eqref{S-eq:fsm:fv}. With the gain and the collision frequency given, it is solved for $g$ cell by cell in the direction of $v_x$. A node whose second-order face value would be negative uses the first-order value in that cell; the gain is not clipped. The beam equation \eqref{eq:fsm:beameq} is discretised with the same face values and solved in each cell by Newton's method, from upstream to downstream.

The steady state is found by source iteration. One iteration evaluates $G$, $\nu$ and $N_{jk}$ in all cells from the current $g$ and $\boldsymbol p$, applies \eqref{eq:fsm:corr}, and then makes one sweep for $v_x>0$, one for $v_x<0$ and one integration of the beam. Each iteration therefore costs one collision evaluation per cell. The map from the old to the new pair $(g,\boldsymbol p)$ is accelerated by Anderson mixing \cite{Anderson1965,WalkerNi2011} over the last 15 iterates (the last 6 in the two computations with 128 directions, at $\Ma=20$ and in the limit), which shortens the slow adjustment of the downstream plateau. A mixed iterate with a non-positive density or temperature anywhere is rejected in favour of the plain one. The iteration stops when the largest change of $\rho/\rho_2$, $u/u_1$ and $T/T_2$ in one iteration is below $10^{-7}$, or at a limit that was set between 400 and 800 iterations. The starting field is $g=s(x)M_2$ and $\boldsymbol p=(1-s,0,0,0)$ with $s=[1+\exp(-x/0.6\lamone)]^{-1}$, or a converged solution on a coarser grid in $x$ interpolated linearly. The position of the shock is not fixed during the iteration. It is determined by the starting field, and the density midpoint of the converged solutions lay within $0.11\,\lamone$ of the origin of the grid.

The source iteration converges slowly, and more slowly at large Mach number, for two reasons. Because the position of the shock is not fixed, a displacement of the whole profile is a nearly neutral mode of the iteration, and the downstream plateau, where the gas is close to equilibrium, adjusts slowly. With the Anderson mixing and the starting field given above, FSM met the tolerance in 337 and 344 iterations at $\Ma=10$ and 15 and in 393 at $\Ma=50$, did not meet it in 450 iterations at $\Ma=20$ and 30, and needed 1171 iterations in the limit of infinite Mach number (Section~\ref{sec:ver:fsm}). The four DGFS solutions used in Section~\ref{sec:results} needed between 354 and 827 iterations (Section~\ref{sec:ver:dgfs}). A synthetic acceleration, in which macroscopic equations are solved together with the kinetic equation \cite{SuEtAl2020,ZhuEtAl2021}, is a possible remedy; it was not tried, and neither was a condition that fixes the shock.

\paragraph{The limit of infinite Mach number}
\label{sec:fsm:delta}
For $\Ma\to\infty$ at fixed $u_1$ the beam is $f_b=\rho_b(x)\,\delta(\bv-u_1\boldsymbol e_x)$, as in \cite{NarasimhaDas1990,TakataEtAl2000}. Beam--beam collisions vanish and the split is exact. The beam has one unknown, with $u_1\,\dd\rho_b/\dd x=-\nu[g](u_1\boldsymbol e_x)\,\rho_b$, and its frequency is $\nu[f_b]=\rho_b|\boldsymbol w|/\sqrt2$. The gain in the form \eqref{S-eq:fsm:radon} has a single beam point and is used at all nodes without blending,
\begin{equation}
2Q^{+}(f_b,g)(\bv)=2C_{\mathrm{HS}}\rho_b\,\frac{\mathcal Rg(\boldsymbol w/|\boldsymbol w|,s)}{\max(|\boldsymbol w|,d_{\min})},\qquad d_{\min}=\frac23\left(\frac{3}{4\pi}\right)^{1/3}\Delta v .
\label{eq:fsm:delta}
\end{equation}
The gain, and with it $g$, behaves like $1/|\boldsymbol w|$ at the beam velocity \cite{TakataEtAl2000}. The Cartesian grid does not resolve this singularity; $d_{\min}$ replaces $1/|\boldsymbol w|$ at the nearest node by its mean over the ball that has the volume of one velocity cell. The same holds for the uniform grid of the projection method, and only the convergence of the moments is examined in this limit. The two methods respond to the singularity differently. A Fourier series on a uniform cube converges only algebraically for a function with such a singularity, and at finite Mach number the same structure is present with the width of the beam, which becomes small against the cube step as the Mach number grows. This is consistent with the growth of the conservation defect and of the negative part of $g$ with the Mach number (Fig.~\ref{fig:defect}, Section~\ref{sec:ver:fsm}): the defect is $1$ to $2\times10^{-5}$ for $\Ma=3$ to 8, $1.3\times10^{-3}$ at $\Ma=15$, $3$ to $6\times10^{-3}$ at $\Ma=20$ to 50 and $6.5\times10^{-3}$ in the limit, where the refinement of the cube from $80^3$ to $96^3$ nodes did not lower it, and the negative part of $g$ grows from $1.7\times10^{-6}$ of the local density at $\Ma=5$ to $1.5$ to $1.8\times10^{-4}$ from $\Ma=20$. The projection method keeps $g$ non-negative by construction; its error in the limit is of second order in the velocity step (Section~\ref{sec:ver:projection}). The downstream state is \eqref{eq:problem:rhinf} and the velocity scale is $u_1$. Because the upstream temperature is exactly zero, the test on the mixed iterate of the Anderson mixing admits temperatures above a small negative tolerance in this limit.

\subsection{Discontinuous Galerkin fast spectral method (DGFS)}
\label{sec:dgfs}

The method of Jaiswal, Alexeenko and Hu \cite{JaiswalEtAl2019} combines a nodal discontinuous Galerkin discretisation in space \cite{CockburnShu2001,HesthavenWarburton2008} with the fast spectral collision term and advances the solution in time; the published shock solutions with this method are at $\Ma=1.59$ and 3 for a simple gas \cite{JaiswalEtAl2019} and at $\Ma=1.5$ and 3 for binary mixtures \cite{JaiswalEtAl2019b}. Relative to that method the present solver is steady: the equation without the time derivative is solved by upwind transport sweeps with a source iteration, so that no time step is involved. Upwind sweeps are the established way of solving steady discontinuous Galerkin transport problems \cite{LesaintRaviart1974}, and a steady discontinuous Galerkin solution of the Boltzmann equation for shock waves by such sweeps, with a reduced evaluation of the collision term, has been published by Su et al.\ \cite{SuEtAl2020b} (Section~\ref{sec:intro}); the steady sweep is therefore not new. New is the beam split inside the discontinuous Galerkin discretisation: the beam is a second discontinuous Galerkin field, whose coefficients are found by Newton's method in each element. DGFS was run at $\Ma=3$, 5, 8, 10, 15 and 20. The collision operator, with $12\times24$ directions in all DGFS computations, the velocity cube, the equations \eqref{eq:fsm:rest} and \eqref{eq:fsm:beameq} of the split, the boundary data, the conservation correction and the Anderson mixing are those of Section~\ref{sec:fsm}. Without the split ($f_b=0$) the upstream condition is $g=M_1$; this is the steady form of the original method and is used in Section~\ref{sec:ver:dgfs}.

The domain is divided into elements of width $h_e$. In each element and for each velocity node, $g$ is a polynomial of degree $p$ in $x$, represented by its values $g_j$ at the $p+1$ Gauss--Legendre points $z_j\in(-1,1)$ of the element, with weights $w_j$ and Lagrange polynomials $\ell_j(z)$. Multiplying \eqref{eq:fsm:rest} by $\ell_i$, integrating over the element by parts, and replacing the face values by the upwind value gives, for $v_x>0$ and $i=0,\dots,p$,
\begin{multline}
 v_x\Bigl[-\sum_{j}w_j\,\ell_i'(z_j)\,g_j+\ell_i(1)\sum_j\ell_j(1)\,g_j-\ell_i(-1)\,g^{\rm up}\Bigr]\\
 =\frac{h_e}{2}\,w_i\,\bigl(G_i-\nu_i\,g_i\bigr),
 \label{eq:dgfs:weak}
\end{multline}
where $g^{\rm up}$ is the value at the right face of the element upstream, or the boundary value in the first element. For $v_x<0$ the two faces are exchanged. Because the upwind flux takes the face value from one side only, the unknowns of an element depend on those of the upstream element alone. For given $G$ and $\nu$ the discrete transport problem is therefore block triangular and is solved exactly in one pass, element by element, from the upstream end for $v_x>0$ and from the downstream end for $v_x<0$. No stability restriction is involved, and the element width can vary freely. The beam equation \eqref{eq:fsm:beameq} is discretised in the same way; its four coefficients at the solution points of an element satisfy $4(p+1)$ quadratic equations, which are solved by Newton's method with the exact Jacobian, element by element from upstream. The local systems and the details of the iteration are given in \SM{app:dgfs}.

The elements have a uniform width in the core $-8\le x/\lamone\le 6$; from here on $h_e$ denotes this core width, $0.3$ or $0.15\,\lamone$. Outside the core the width grows by the factor $1.08$ from one element to the next up to $2\,\lamone$, until the ends pass $x=-30\,\lamone$ and $x=20\,\lamone$. As in FSM, no condition was added to fix the shock; the point where $\nh=1/2$ settled within $0.1\,\lamone$ of the origin for $\Ma\ge3$. The absence of a fixing condition leaves a nearly neutral mode in the iteration, which slows its convergence: the solutions with $h_e=0.15\,\lamone$ needed 819, 742, 354 and 827 iterations at $\Ma=3$, 5, 8 and 10 (Section~\ref{sec:ver:dgfs}). The possible remedy named in Section~\ref{sec:fsm} applies here as well. The thickness \eqref{eq:problem:thickness} is taken from the derivative of the polynomial of $\rho$ in each element. This derivative is one order less accurate than the polynomial and is discontinuous at the faces, so that $\delta_\rho$ converges more slowly than the profiles.

\subsection{Conservative projection method}
\label{sec:projection}

The third method is the conservative projection method of Tcheremissine \cite{Tcheremissine2006,KlossEtAl2010,DoduladTcheremissine2013,Tcheremissine2023}. The distribution function is stored at the nodes of a fixed velocity grid, the collision integral is a cubature sum over pairs of nodes, and every term of the sum conserves mass, momentum and energy to rounding error. The conservative projection, the interpolation \eqref{eq:projection:pim} of the post-collision product and the Korobov lattices are those of Tcheremissine, and the method has been implemented on GPUs before \cite{KlossEtAl2010b}; the present code is an implementation for one GPU. At finite Mach number the distribution function is not split and stays on one grid. New are four things: the five velocity regions with a lattice for each of their 15 pairs, the rule \eqref{eq:projection:size} for the number of points of each lattice, the balance weight \eqref{eq:projection:balance} of multiple importance sampling, which combines the two pairs of regions from which the same collision can be sampled, and the collision operator \eqref{eq:projection:beam} for the delta-function beam of the limit of infinite Mach number. The method was run at $\Ma=3$, 5, 8, 10, 15 and 20 and in the limit.

\paragraph{Velocity grid and cubature}
The time-dependent equation is solved,
\begin{equation}
\frac{\partial f}{\partial t}+v_x\frac{\partial f}{\partial x}=Q(f,f)=\frac{1}{\sqrt2\,\pi}\int\!\!\int_0^{2\pi}\!\!\int_0^1\left(f'f'_*-ff_*\right)v_r\,b\,\dd b\,\dd\varphi\,\dd\bv_* ,
\label{eq:projection:boltzmann}
\end{equation}
where the collision integral \eqref{eq:problem:Q} is written with the impact parameter $b$, measured in molecular diameters, and the azimuth $\varphi$; the time unit is $\lamone/\sqrt{RT_1}$. The velocity nodes are the centres of cubes of edge $\Delta v$,
\begin{equation}
\bv_\gamma=\Delta v\left(\boldsymbol{i}_\gamma+\tfrac12\right),\qquad \boldsymbol{i}_\gamma\in\mathbb{Z}^3,
\label{eq:projection:nodes}
\end{equation}
that lie inside the sphere $\Omega$ of radius $5.7\sqrt{RT_2}$ centred at $(u_2,0,0)$, the domain used in \cite{DoduladTcheremissine2013}. There are $N_0$ nodes and the volume of the domain is $V=N_0\Delta v^3$. With the half-integer offset the vector $\bv_\alpha+\bv_\beta-\bv_\lambda$ is a node for any three nodes, which the projection below requires, and the planes $v_y=0$ and $v_z=0$ lie midway between nodes. The shock solution is even in $v_y$ and $v_z$, so only the $N_q=N_0/4$ nodes with $v_y>0$ and $v_z>0$ are stored; a node index that falls outside this quarter is replaced by that of its mirror image, and the quadrature weight of a stored node is $4\Delta v^3$.

The collision integral at node $\gamma$ is written in the symmetrised weak form, as an integral over the eight variables $(\bv_\alpha,\bv_\beta,b^2,\varphi)$ in $\Omega\times\Omega\times[0,1)\times[0,2\pi)$. It is evaluated on Korobov lattices \cite{Korobov1963,SloanJoe1994} with random displacements that are drawn anew at every time step \cite{KlossEtAl2010,Tcheremissine2023} (\SM{app:projection}). Points with a node outside $\Omega$ are dropped, and $N_c$ denotes the number that remain. The same points are used in all spatial cells, so the geometry of the collisions is computed once per time step.

\paragraph{Projection}
For a cubature point $n$ the post-collision velocities $\bv'_\alpha$ and $\bv'_\beta$ follow from \eqref{eq:problem:post} with $v_r=|\bv_\alpha-\bv_\beta|$ and the direction obtained by turning $\bv_\alpha-\bv_\beta$ through the scattering angle $\chi$, $\cos\chi=2b^2-1$, with azimuth $\varphi$. They are not nodes in general. The pair is replaced by two pairs of nodes with the same momentum: the node $\bv_\lambda$ nearest to $\bv'_\alpha$ with $\bv_\mu=\bv_\alpha+\bv_\beta-\bv_\lambda$, and a neighbouring pair $\bv_{\lambda+s}$, $\bv_{\mu-s}$, displaced by one step $\Delta v\boldsymbol s$ in opposite directions. The two pairs receive the weights $1-r$ and $r$, with $0\le r<1$ chosen so that the energy of the colliding pair is reproduced (\SM{app:projection}). A point is dropped if one of the four nodes lies outside $\Omega$ or if no neighbouring pair brackets the energy, which happens only when $v_r$ is of the order of $\Delta v$. The product of the distribution function at the post-collision velocities is interpolated as \cite{Tcheremissine2006}
\begin{equation}
f'_\alpha f'_\beta=\left(f_\lambda f_\mu\right)^{1-r}\left(f_{\lambda+s}f_{\mu-s}\right)^{r}.
\label{eq:projection:pim}
\end{equation}
For a Maxwellian $\ln f$ is a linear combination of $1$, $\bv$ and $|\bv|^2$, so the right-hand side equals $f_\alpha f_\beta$ exactly and the discrete collision integral of a Maxwellian vanishes at any $\Delta v$. With the contribution of the point,
\begin{equation}
\Omega_n=\left[f_\alpha f_\beta-\left(f_\lambda f_\mu\right)^{1-r}\left(f_{\lambda+s}f_{\mu-s}\right)^{r}\right]v_r ,
\label{eq:projection:delta}
\end{equation}
the collision integral is
\begin{equation}
\begin{aligned}
Q_\gamma&=B\sum_{n=1}^{N_c}\bigl[-(\delta_{\gamma\alpha}+\delta_{\gamma\beta})+(1-r)(\delta_{\gamma\lambda}+\delta_{\gamma\mu})+r(\delta_{\gamma,\lambda+s}+\delta_{\gamma,\mu-s})\bigr]\Omega_n,\\
B&=\frac{N_0V}{4\sqrt2\,N_c},
\end{aligned}
\label{eq:projection:sum}
\end{equation}
where the indices on the right are those of point $n$. The constant $B$ contains the factor $1/(\sqrt2\,\pi)$ of \eqref{eq:projection:boltzmann}, the area $\pi$ of the disc of impact parameters and the factor $1/4$ of the symmetrised form. On the quarter grid $B$ is divided by four, because every point stands for its four mirror images. Since each term of \eqref{eq:projection:sum} conserves the five invariants by itself, any subset of the points, taken in any order, is conservative, and so is the rejection of single points.

\paragraph{Relaxation and transport}
The equation is advanced by the symmetric splitting \cite{Strang1968,Tcheremissine2006}: transport over $\Delta t/2$, collisions over $\Delta t$, transport over $\Delta t/2$. In the collision step the points are applied as a sequence of contributions: point $n$ removes $\Delta t\,B\,\Omega_n$ from the nodes $\alpha$ and $\beta$ and adds the fractions $1-r$ and $r$ of this amount to the two pairs of nodes, each contribution being computed from the distribution already changed by the previous ones \cite{Tcheremissine2006}. The solution remains positive if no contribution removes more than the content of a node, which holds when \cite{Tcheremissine2023}
\begin{equation}
\Delta t\,B\,v_{r,\max}\,f_{\max}\le1 .
\label{eq:projection:positivity}
\end{equation}
A contribution that makes a node negative is recalculated in the symmetric form \eqref{S-eq:app:projection:spm} \cite{Tcheremissine2006,Tcheremissine2023}, and one that still gives a negative value is rejected. The sum of $|\Delta t\,B\,\Omega_n|$ over the points is called the weighted collision amount below. Its rejected share, that is the share of the weighted collision amount that had to be rejected to keep the solution positive, and its recalculated share are recorded. On the GPU the points are applied in groups (\SM{app:projection}); the cost of a step is proportional to $N_cN_x$, with $N_x$ the number of cells, and the memory to $N_qN_x$.

Transport is explicit, conservative and of second order, with the limited upwind scheme \eqref{S-eq:projection:transport}. Tcheremissine used the flux-corrected scheme of Boris and Book \cite{BorisBook1973} in \cite{Tcheremissine2006,Tcheremissine2023}; Kloss et al.\ \cite{KlossEtAl2010} name only a second-order total-variation-diminishing scheme. Of six schemes compared at $\Ma=3$ the van Leer limiter \cite{vanLeer1974} gave the most uniform fluxes and is used here. The time step is $\Delta t=\Delta x/\max|v_x|$, so that the Courant number of the half step is at most $1/2$; at $\Ma=3$ it was fixed at $0.0085$. The cells have the width $\Delta x=0.1\,\lamone$ on the domain $[-12,12]\,\lamone$ at $\Ma=3$, $[-14,12]\,\lamone$ at $\Ma=5$, 8 and 10 and $[-12,10]\,\lamone$ at $\Ma=15$ and 20 and in the limit of infinite Mach number, and ghost cells hold the upstream and downstream Maxwellians. The computation starts from the mixture $(1-s)M_1+sM_2$ with $s=\tfrac12[1+\tanh(x/2\lamone)]$ and is marched to the steady state. The moments are then summed at every step over a time interval and stored in blocks of two time units, whose scatter gives the statistical error.

\paragraph{Stratified cubature for a cold beam}
\label{sec:projection:strata}
With a single lattice over $\Omega\times\Omega$ every point has the same weight $B$. Upstream, the cold gas occupies a few hundred nodes with $f\approx(2\pi)^{-3/2}=0.063$, while the hot gas fills the rest of the sphere with values that are $25$ to $10^4$ times smaller at $\Ma=8$ and up to $10^5$ times smaller at $\Ma=20$. A collision of a hot node with a beam node removes $\Delta t\,Bv_rf_\alpha$ of the hot node's content, and by \eqref{eq:projection:positivity} this must not exceed one. At $\Ma=8$ and $\Delta v=0.5$ the condition asks for about $2\times10^{10}$ points per unit time, that is about $7\times10^{7}$ per step. With $9\times10^5$ points per step the rejected share of the weighted collision amount was $30\,\%$, and with twice as many it was still $6\,\%$. The stratified cubature described next used $1.5\times10^{6}$ points per step at the same Mach number and velocity step. At $\Ma=3$ the rejected share with the uniform cubature was $5\times10^{-11}$, so the uniform cubature is adequate there.

The points are needed only where the beam is involved. The nodes were therefore divided into five regions: a ball of radius $4\sqrt{RT_1}$ around $(u_1,0,0)$, which holds the beam, and outside it the shells bounded by the spheres of radii $1.5$, $2.5$ and $3.5\sqrt{RT_2}$ around $(u_2,0,0)$. Each of the $15$ pairs of regions $(i,j)$, $i\le j$, has its own displaced Korobov lattice with $\bv_\alpha$ in region $i$ and $\bv_\beta$ in region $j$, and its own weight
\begin{equation}
B_{ij}=\frac{\mu_{ij}N_iV_j}{4\sqrt2\,N_{c,ij}},\qquad \mu_{ij}=1\ (i=j)\ \text{or}\ 2\ (i<j),
\label{eq:projection:Bij}
\end{equation}
where $N_i$ is the number of nodes of region $i$, $V_j=N_j\Delta v^3$ and $N_{c,ij}$ is the number of points of the pair. The projection, the interpolation and the conservation by every point are unchanged, and one region gives back \eqref{eq:projection:sum}. The size of each lattice follows from \eqref{eq:projection:positivity} applied to the pair,
\begin{equation}
N_{c,ij}\ge\frac{\Delta t\,\mu_{ij}N_iV_j\,\kappa\,v_{ij}\max(f_i^{\max},f_j^{\max})}{4\sqrt2\,\eta},
\label{eq:projection:size}
\end{equation}
where $f_i^{\max}$ is the largest value of $f$ in region $i$ over all cells, $v_{ij}$ is the root-mean-square relative speed between nodes of the two regions, $\kappa=1.5$ allows for the faster pairs and $\eta=0.3$ is a safety factor. In addition $N_{\mathrm{rate}}=10^6$ points per step ($3\times10^6$ at $\Ma=5$ and at $\Ma=8$ with $\Delta v=0.35$) are shared among the pairs in proportion to their collision rates $\mu_{ij}N_iN_jv_{ij}\bar f_i\bar f_j$, with $\bar f_i$ the mean of $f$ over the region; this is the allocation that minimises the scatter of the moments. A pair receives the larger of the two numbers. The sizes are computed again from the current solution every $20$ steps. At $\Ma=15$ and $\Delta v=0.5$ the result is $4.1\times10^{6}$ points per step, of which the largest set, $78$ copies of the base lattice, belongs to the pair formed by the beam and the outermost region.

The weight $B_{ij}$ alone is not sufficient. Every collision is reached from two ends, as the pair $(\alpha,\beta)$ of one pair of regions and, reversed, as the pair $(\lambda,\mu)$ of another, and the two may be sampled with very different densities. A sparse lattice of hot pairs then delivers the gain of the beam in a few very large contributions. In a homogeneous mixture of the beam with $1\,\%$ of hot gas, the rejected share of the weighted collision amount was $22\,\%$, and $T-T_1$ ahead of the shock at $\Ma=8$ was up to five times the DSMC value. The remedy is the balance weight of multiple importance sampling \cite{VeachGuibas1995},
\begin{equation}
\Delta t\,B\,\Omega_n\;\rightarrow\;\Delta t\,B_n\,\Omega_n,\qquad B_n=\frac{2}{1/B_{ij}+1/B_{kl}},
\label{eq:projection:balance}
\end{equation}
where $(i,j)$ are the regions of $(\alpha,\beta)$ and $(k,l)$ those of $(\lambda,\mu)$. It reduces to $B_{ij}$ when both ends are sampled equally. With \eqref{eq:projection:balance} the same homogeneous test delivered $97$ to $100\,\%$ of the collision integral with no rejection, and the ratio of $T-T_1$ to the DSMC value at $x=-4$, $-6$ and $-8\,\lamone$ became $1.03$, $1.055$ and $1.085$ at $\Ma=8$, $\Delta v=0.5$; at $\Ma=15$ and $20$ it lies between $0.996$ and $1.004$ from $x=-8$ to $-1\,\lamone$. Conservation and the stationarity of a Maxwellian are not affected. In all shock computations with the balance weights the rejected share of the weighted collision amount stayed below $10^{-7}$ and the recalculated share below $10^{-6}$. The weight is not exactly consistent at finite $\Delta v$, because the projected collision is not exactly reversible and the second pair $(\lambda+s,\mu-s)$ may lie in other regions: on a homogeneous mixture of beam and hot gas the rates of change of the moments differed from those of the uniform cubature by $3.4\,\%$ at $\Delta v=0.5$ and $1.4\,\%$ at $\Delta v=0.3$. This error is part of the discretisation error examined in Section~\ref{sec:ver:projection}; its dependence on the layout of the regions was not tested.

\paragraph{The limit of infinite Mach number}
\label{sec:projection:inf}
At infinite Mach number the distribution is split as in \cite{NarasimhaDas1990,TakataEtAl2000},
\begin{equation}
f(x,\bv)=\rho_b(x)\,\delta(\bv-\bv_b)+g(x,\bv),
\label{eq:projection:split}
\end{equation}
in units $\rho_1=u_1=1$, with $x$ in $\lamone$ and the time in $\lamone/u_1$. Collisions within $g$ are computed as above, with the ball of the stratified cubature of radius $0.15\,u_1$ around $\bv_b$. A collision of a beam molecule with a node $\beta$ of $g$ is a direct collision of two exactly known velocities, so no interpolation is needed. Each point $(\bv_\beta,b^2,\varphi)$ of a separate lattice of $10^6$ points per step removes the amount
\begin{equation}
c_n=\Delta t\,B_b\,|\bv_b-\bv_\beta|\,\frac{\rho_b}{4\Delta v^3}\,g_\beta,\qquad B_b=\frac{N_0\Delta v^3}{\sqrt2\,N_c},
\label{eq:projection:beam}
\end{equation}
from the beam and from node $\beta$, and gives $(1-r)c_n$ to the nodes $\lambda$ and $\mu$ and $rc_n$ to $\lambda+s$ and $\mu-s$ of the projection. Every point conserves mass, momentum and energy. The inverse collisions, in which two molecules of $g$ produce exactly the beam velocity, have measure zero and are absent. A group of points is halved until it cannot remove more than half of the content of a node. In the collision step the collisions within $g$ come first. The beam density is transported with the same scheme at speed $u_1$; the upstream boundary values are $\rho_b=1$, $g=0$.

The projection requires the beam velocity to be a node. On the quarter grid the node nearest to the axis is $(u_1,\Delta v/2,\Delta v/2)$, which stands for its four mirror images, and the velocity step is set to $\Delta v=u_1/(k+\tfrac12)$ with integer $k$. The four images are $\Delta v$ and $\sqrt2\,\Delta v$ apart; collisions among them are left out, which is exact in the limit $\Delta v\to0$. The discrete beam thus has the transverse energy $e=v_y^2+v_z^2=\Delta v^2/2$, that is an upstream temperature $\theta_1=\Delta v^2/6$ in units of $u_1^2$, and no stress along $x$. The downstream state is taken from the conservation laws of this discrete upstream state,
\begin{equation}
u_2=\frac{5-\sqrt{9-16e}}{8},\qquad \rho_2=\frac1{u_2},\qquad \theta_2=u_2(1-u_2),
\label{eq:projection:rhdisc}
\end{equation}
which tends to \eqref{eq:problem:rhinf} as $\Delta v\to0$. The discrete $\theta_2$ exceeds the exact value $3/16$ by an amount of second order in $\Delta v$, for example by the factor $0.187551/0.1875$ at $\Delta v=0.0247\,u_1$. The results of Section~\ref{sec:results} are normalised with the exact value.

\subsection{Direct simulation Monte Carlo (DSMC)}
\label{sec:dsmc}

The DSMC solutions were computed with a one-dimensional code written for this problem. The domain is $-30\le x\le20$ ($25$ at $\Ma=3$), divided into collision cells of width $\Delta x=0.00625$, which is one fortieth of the downstream mean free path at the highest Mach numbers. Each simulated molecule represents $1/N_\lambda$ of the upstream number of molecules per unit length $\lamone$ and unit cross-section; with $N_\lambda=16\,000$ there are 100 simulated molecules in an upstream cell and about $1.7\times10^6$ in the domain. Collisions follow the no-time-counter scheme of Bird \cite{Bird1994}, with the relative velocity after a collision distributed uniformly over the sphere as in \eqref{eq:problem:post}. Outside the domain the gas is in the equilibrium states $M_1$ and $M_2$; molecules that leave are removed, and the number that enter in one time step is drawn from a Poisson distribution. The time step $\Delta t$ is about $0.07$ or less of the downstream mean collision time (Table~\ref{S-tab:dsmc:param}).

\paragraph{Holding the shock in place}
A shock between two reservoirs performs a random walk, because the number of molecules in the domain fluctuates. We remove this motion by a small shift of the frame of reference in every time step. The position of the shock is estimated from the number $N_W$ of simulated molecules in the window $|x|<X_W$,
\begin{equation}
x_s=\frac{N_\lambda X_W\,(\rho_1+\rho_2)-N_W}{N_\lambda\,(\rho_2-\rho_1)},
\label{eq:dsmc:xs}
\end{equation}
which is exact for a density step at $x_s$. All molecules are then displaced by $-k_s\,(x_s-x_a)$, with $X_W=5$ ($6$ at $\Ma=3$), $k_s=5\,\Delta t$ and a constant $x_a$ that compensates the difference between $x_s$ and the point $\nh=1/2$. Molecules that are moved out of the domain are removed, and the strip that is vacated at the other end is filled with molecules of the adjacent equilibrium state. Velocities are not touched. The mean velocity of the frame over the sampling time is below $10^{-4}$ and does not differ from zero within its standard error. The remaining slow displacement is removed in the evaluation: the profiles are averaged over consecutive intervals of two to three time units, and each interval average is shifted to $\nh=1/2$ at $x=0$ before the intervals are combined (\SM{app:dsmc}).

\paragraph{Sampling and statistical errors}
The moments are accumulated in sampling bins of width $0.05$ at every second time step, both immediately before and immediately after the collision step, and the two samples are averaged. Sampling only after the collisions, which is the usual practice, gives the non-conserved moments at the end of the collision step and biases them towards equilibrium by an amount of first order in $\Delta t$; the average of the two samples corresponds to the middle of the collision step of a symmetric splitting and has no error of first order. Each computation for $\Ma=3$ to 20 consists of 48 independent ensembles, of which about the first 60 time units are discarded. The standard error of a profile value is the standard deviation of the ensemble averages divided by the square root of their number; for the thickness and for the extreme values it is obtained by the jackknife method, leaving out one ensemble at a time.

Two further computations, at $\Ma=50$ and 100, connect the range of the comparison with the limit of infinite Mach number. They use the same domain, the same cells and the same $N_\lambda$, time steps of $0.0004$ and $0.0002$, and 24 ensembles each, with a sampling time of 120 per ensemble after the first 40 time units are discarded; they took 167 and 313 core-hours.

For the limit $\Ma\to\infty$ the upstream temperature is exactly zero, so that the upstream gas is a beam of velocity $u_1$. This computation used 6 independent ensembles on the domain $-14\le x\le12$, with the same cell width and the same $N_\lambda$, and the time step $\Delta t=0.026\,\lamone/u_1$, which is the step of $\Ma=20$ in these units. Each ensemble ran for $8\times10^5$ time steps, of which the first $2\times10^5$ were discarded, so that the sampling time of one ensemble is $1.55\times10^4\,\lamone/u_1$; the six ensembles together took 27 core-hours. The median standard errors of the profiles are $1.7\times10^{-5}$ and $2.5\times10^{-5}$ of the jumps of $\rho$ and $T$, and between $5\times10^{-5}$ and $1.9\times10^{-4}$ of the largest magnitudes of $\sigma$, $q$, $m$, $R$ and $\Delta$. The standard errors of the thickness and of the largest temperature are $9\times10^{-4}\,\lamone$ and $3\times10^{-5}\,T_2$.

\section{Verification of the individual methods}
\label{sec:verification}
\begin{figure}[t]
\centering
\includegraphics[width=\textwidth]{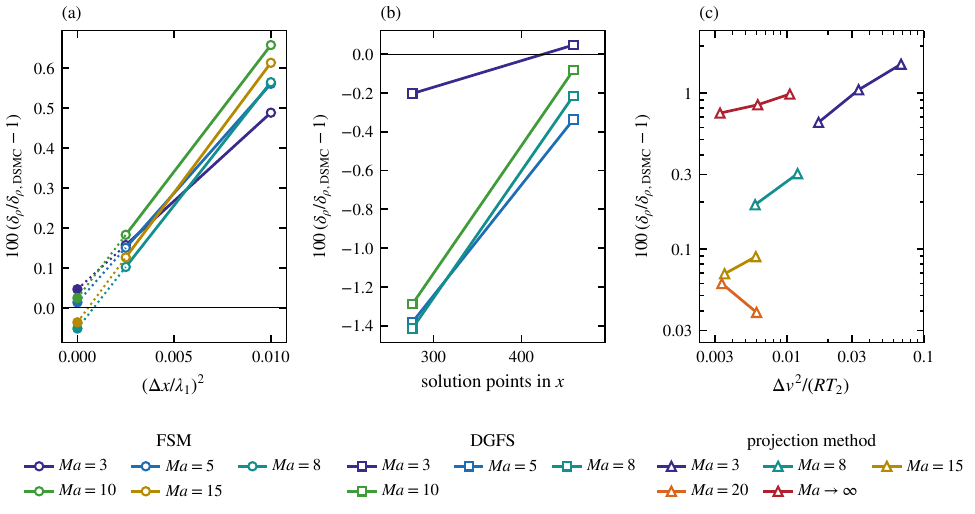}
\caption{Convergence of the density thickness, as its difference from the DSMC value in per cent. The key under each panel gives its Mach numbers. (a) FSM against the square of the cell size; the filled symbols at zero are the Richardson extrapolations. (b) DGFS with $p=2$ against the number of solution points in $x$ (276 for $h_e=0.3\,\lamone$, 459 for $h_e=0.15\,\lamone$). (c) Projection method against the square of the velocity step in units of $RT_2$, on logarithmic axes; the solutions at $\Ma=5$ and 10 were computed with one velocity step and are not shown.}
\label{fig:convergence}
\end{figure}

Before the methods are compared with each other, each is tested on its own. Tests that need no reference solution are the constancy of the fluxes of mass, momentum and energy across the shock, the size of the negative part of the distribution function, and the convergence of the solution as the velocity grid, the grid in $x$ and, where it applies, the cubature are refined. Tests against known solutions are the transport coefficients of the discrete collision operator, published shock profiles at low Mach number and, for DGFS, a solution of the time-dependent solver of \cite{JaiswalEtAl2019}. In this section the thickness of a deterministic solution is evaluated with the finite differences of its own solver, so that its values differ by up to $0.3\,\%$ from those of Section~\ref{sec:results} (Section~\ref{sec:problem:moments}). A dagger in the tables marks a computation that was stopped at its iteration limit before the tolerance of $10^{-7}$ was met. This applies to the FSM computations at $\Ma=20$ with $\Delta x=0.1\,\lamone$ and at $\Ma=30$, and to the three FSM computations of the test of the velocity cube at infinite Mach number, and to the DGFS solution at $\Ma=20$, stopped at 1200 iterations; all other FSM and DGFS solutions in the tables met the tolerance. Fig.~\ref{fig:convergence} collects the convergence of the thickness for the three deterministic methods, here with the estimator of Section~\ref{sec:results} and relative to DSMC. The parameters of the single tests, the sequences in which the solutions were started and continued, and further convergence tables are given in \SM{app:verification}.

\begin{figure}[t]
\centering
\includegraphics[width=\textwidth]{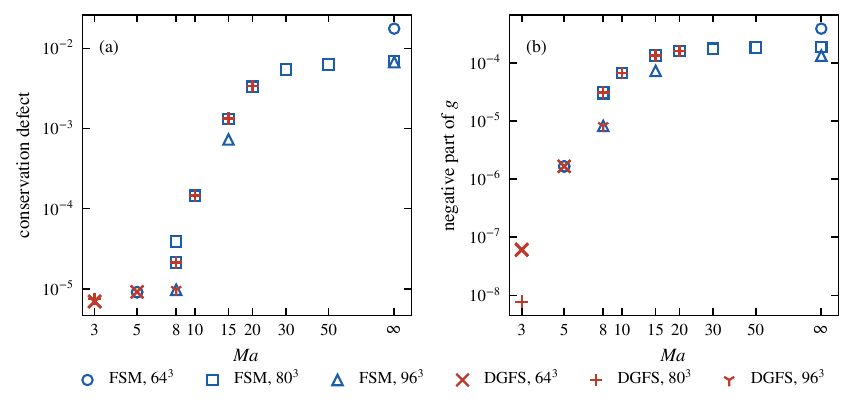}
\caption{FSM and DGFS against the Mach number: (a) largest relative conservation defect of the discrete collision integral before the correction \eqref{eq:fsm:corr}; (b) largest negative part of the remainder $g$, relative to the density. $\infty$: delta-function beam.}
\label{fig:defect}
\end{figure}

Fig.~\ref{fig:defect} shows the two errors that are specific to the spectral solvers. The conservation defect of the discrete collision integral before the correction is $10^{-5}$ for $\Ma\le8$ and grows to $10^{-3}$ at $\Ma=15$ and to $7\times10^{-3}$ at infinite Mach number. It grows because the remainder $g$ develops a narrow structure at the beam velocity, which the cube resolves less well as the beam becomes narrower relative to the cube step; a finer cube lowers it at $\Ma=15$ ($96^3$) but not in the limit. The defect is removed by the correction \eqref{eq:fsm:corr}, whose coefficients are at most $10^{-2}$ at finite Mach number in FSM and $3.4\times10^{-4}$ in DGFS. The negative part of $g$ comes from the Fourier representation and from the second-order face values and is not clipped. It follows the same trend, stays below $2\times10^{-4}$ of the local density at every Mach number for $N\ge80$, and is largest inside the shock, about one $\lamone$ upstream of the density midpoint.

\subsection{Fast spectral method with finite volumes (FSM)}
\label{sec:ver:fsm}

Table~\ref{tab:ver:fsm:cons} lists the FSM solutions. The conservation defect $\varepsilon$ (Section~\ref{sec:fsm:cons}) is taken over the cells in which the collision rate exceeds $10^{-3}$ of its maximum, and the flux error over all cell faces. The computations at $\Ma=30$ and 50 were made as tests of the split between $\Ma=20$ and the limit.

\begin{table}
\centering
\caption{FSM: number of directions $M$, conservation defect $\varepsilon$ of the collision term before correction, flux error, and largest negative part of $g$ relative to the local density. The line with $M=128$ at $\Ma=20$ is the test of the number of directions; the solution used in Section~\ref{sec:results} is the one above it. The line with $M=128$ in the limit was continued with $M=288$ to the solution in the last line; its iterations include 450 iterations with $M=288$. A dagger marks an iteration stopped at its limit of 450 iterations; the last change was then $1.3\times10^{-6}$ ($\Ma=20$) and $7.1\times10^{-5}$ ($\Ma=30$). The solutions from which the computations were started are given in \SM{app:verification}.}
\label{tab:ver:fsm:cons}
\small
\begin{tabular}{rrrrrrrr}
\toprule
$\Ma$ & $N$ & $M$ & $\Delta x/\lamone$ & iterations & $\varepsilon$ & flux error & negative part\\
\midrule
3 & 64 & 288 & 0.05 & 79 & $2.2\times10^{-5}$ & $7.6\times10^{-5}$ & $8.9\times10^{-6}$\\
5 & 64 & 288 & 0.05 & 76 & $9.1\times10^{-6}$ & $9.9\times10^{-6}$ & $1.7\times10^{-6}$\\
8 & 80 & 288 & 0.05 & 114 & $2.1\times10^{-5}$ & $5.5\times10^{-6}$ & $3.1\times10^{-5}$\\
10 & 80 & 288 & 0.05 & 59 & $1.4\times10^{-4}$ & $1.6\times10^{-6}$ & $6.6\times10^{-5}$\\
15 & 80 & 288 & 0.05 & 54 & $1.3\times10^{-3}$ & $2.2\times10^{-6}$ & $1.3\times10^{-4}$\\
20 & 80 & 288 & 0.1 & 450$^\dagger$ & $3.3\times10^{-3}$ & $1.2\times10^{-5}$ & $1.6\times10^{-4}$\\
20 & 80 & 288 & 0.05 & 202 & $3.4\times10^{-3}$ & $1.1\times10^{-5}$ & $1.6\times10^{-4}$\\
20 & 80 & 128 & 0.05 & 184 & $3.3\times10^{-3}$ & $1.3\times10^{-5}$ & $1.8\times10^{-4}$\\
30 & 80 & 288 & 0.1 & 450$^\dagger$ & $5.5\times10^{-3}$ & $1.3\times10^{-4}$ & $1.7\times10^{-4}$\\
50 & 80 & 288 & 0.1 & 393 & $6.3\times10^{-3}$ & $1.9\times10^{-5}$ & $1.8\times10^{-4}$\\
$\infty$ & 96 & 128 & 0.1 & 1171 & $6.5\times10^{-3}$ & $2.4\times10^{-5}$ & $1.5\times10^{-4}$\\
$\infty$ & 96 & 288 & 0.1 & 207 & $6.7\times10^{-3}$ & $9.8\times10^{-6}$ & $1.3\times10^{-4}$\\
\bottomrule
\end{tabular}
\end{table}

\paragraph{Conservation and fluxes}
The fluxes are constant to $2.4\times10^{-5}$ or better in all converged computations with the beam separated, and to $8\times10^{-5}$ at $\Ma=3$ on the single cube. Since the scheme is in flux form and the gain is corrected in every cell, this measures the convergence of the iteration; the accuracy of the collision term is measured by $\varepsilon$. On the cube of $80^3$ nodes $\varepsilon$ grows with the Mach number (Fig.~\ref{fig:defect}a).

\paragraph{Convergence}
The scheme is of second order in $x$, and the thickness is the quantity most sensitive to the cell size. From $\Delta x=0.10$ to $0.05\,\lamone$ it falls by $0.5$ to $0.7\,\%$ at every Mach number from 3 to 15 (Table~\ref{S-tab:app:fsm:conv}); the error of about $0.2\,\%$ that remains at $\Delta x=0.05\,\lamone$ is removed by Richardson extrapolation (Fig.~\ref{fig:convergence}a), and the peak values change by $0.12\,\%$ or less. The cube of $80^3$ nodes is sufficient to about $0.1\,\%$ up to $\Ma=15$, and raising the number of directions from 288 to $16\times32$ changes no quantity by more than $0.06\,\%$ at $\Ma=3$ and 8 (Table~\ref{S-tab:app:fsm:cube}). The thickness at $\Ma=20$, 30 and 50 approaches the value of the delta-function beam in proportion to $1/\Ma^2$, so that the two treatments of the beam are consistent.

In the limit itself the peaks do not converge monotonically with the cube, an effect of the singular part of $g$ at the beam velocity (Table~\ref{S-tab:app:fsm:inf}). The effects of the cube, of the number of directions and of the incomplete iteration of the test computations are of the same size and were not separated; together they leave an uncertainty of about $0.2\,\%$ in the thickness, $0.3\,\%$ in the peaks of $q$ and $\sigma$ and $0.06$ percentage points in the temperature overshoot.

\paragraph{Limitations}
The computations at $\Ma=30$ and 50 and in the limit $\Ma\to\infty$ exist only for $\Delta x=0.10\,\lamone$. Their thickness is expected to be too large by $0.5$ to $0.7\,\%$, the excess over the DSMC value that this cell size gives at $\Ma=3$ to 20 ($0.7$ to $1.0\,\%$ with the central differences of the solver). The iteration at $\Ma=30$ was stopped with a change of $7\times10^{-5}$ per iteration, and its solution is marked with a dagger wherever it appears.

All solutions used in Section~\ref{sec:results} have 288 directions. The effect of the number of directions was tested at $\Ma=20$ with $\Delta x=0.05\,\lamone$, where the solution was converged with 128 and with 288 directions on the same cells and the same cube (Table~\ref{tab:ver:fsm:cons}). From 128 to 288 directions the thickness, with the estimator of Section~\ref{sec:results}, rose from $2.2003$ to $2.2039\,\lamone$ (DSMC: $2.2024\,\lamone$), the temperature overshoot rose from $1.140$ to $1.187\,\%$ of $T_2$ (DSMC: $1.188\,\%$), and the largest stress fell from $0.15417$ to $0.15400\,\rho_1u_1^2$ (DSMC: $0.15384\,\rho_1u_1^2$). The relative $L_2$ differences of the nine moments from DSMC were $0.019$ to $0.88\,\%$ with 128 directions and are $0.017$ to $0.46\,\%$ with 288 (Table~\ref{tab:l2}). The conservation defect is the same in both solutions. The larger differences of the solution with 128 directions therefore came from the quadrature of the directions. In the limit the change from 128 to 288 directions raised the overshoot from $1.24$ to $1.30\,\%$ and lowered the largest $L_2$ difference from DSMC from $1.5\,\%$ ($\Delta$) to $0.85\,\%$ ($m$).

From $\Ma=20$ the conservation defect before correction is $0.3$ to $0.7\,\%$. A velocity grid refined about the beam velocity, such as the polar grid of \cite{TakataEtAl2000}, is a way to reduce it that was not tried.

\subsection{Discontinuous Galerkin fast spectral method (DGFS)}
\label{sec:ver:dgfs}

\paragraph{Weak shock against the time-dependent solver}
The steady solver without the split was compared with a solution of the time-dependent solver of \cite{JaiswalEtAl2019} for hard spheres at $\Ma=1.59$. With 60 elements of $0.3\,\lamone$ the profiles of $\rho$, $u$ and $T$ differed by $0.2$ to $0.3\,\%$ of the jump, and the peak temperatures agreed to $0.02\,\%$ (\SM{app:verification}). With the split the iteration does not converge at this Mach number. A likely reason is that the slowest characteristic speed of the beam equation, $u_1-\sqrt{3}=0.32$, lies inside the downstream distribution, so that the beam and $g$ occupy the same velocities and their separation is poorly conditioned. The split is used for $\Ma\ge3$ only.

\paragraph{Convergence in $x$}
The degree was varied from $p=1$ to $3$ at $h_e=0.3\,\lamone$ and the element was halved at $p=2$, for $\Ma=3$ to 10 (Tables~\ref{S-tab:app:dgfs:runs} and~\ref{S-tab:app:dgfs:conv}). Halving the element changed $\rho$, $T$ and $T_{xx}$ by $0.01$ to $0.03\,\%$, $q$ and $\sigma$ by $0.07$ to $0.11\,\%$ and $m$, $R$ and $\Delta$ by $0.13$ to $0.28\,\%$, at all four Mach numbers, so that the profiles are converged in $x$ to a few tenths of a per cent or better.

The thickness is less well converged, as expected from its definition through the derivative of the polynomial (Section~\ref{sec:dgfs}). At $p=2$ it rose by $0.25\,\%$ at $\Ma=3$ and by $1.1$ to $1.2\,\%$ at $\Ma=5$, $8$ and $10$ when the element was halved, and degree $3$ on the coarse elements gave a thickness $0.15$ to $0.17\,\%$ above that of degree $2$ on the fine elements. The thickness used in Section~\ref{sec:results} (Table~\ref{tab:ver:dgfs:runs}) is thus uncertain by a few tenths of a per cent and is probably too small; the present computations do not give a closer bound.

\begin{table}
\centering
\caption{DGFS solutions used in Section~\ref{sec:results}: degree $p=2$, $h_e=0.15\,\lamone$, 459 solution points in $x$. $\varepsilon$: conservation defect of the collision term before the correction. All iterations met the tolerance except that at $\Ma=20$ (dagger), stopped at its limit of 1200 iterations with a last change of $1.6\times10^{-5}$ and a residual of $6\times10^{-8}$; the last change is the largest change of $\rho/\rho_2$, $u/u_1$ and $T/T_2$ in one iteration, the quantity of the tolerance, and the residual is the $L_2$ norm, with the quadrature weights of the velocity cube and summed over the solution points, of the change of $g$ in one sweep before the mixing, not divided by the norm of $g$. The solution at $\Ma=20$ is therefore not converged to the tolerance, and its differences from DSMC are of the size of those of FSM at this Mach number (Section~\ref{sec:results}).}
\label{tab:ver:dgfs:runs}
\small
\begin{tabular}{rrrrrr}
\toprule
$\Ma$ & $N$ & $\delta_\rho/\lamone$ & iterations & flux error & $\varepsilon$\\
\midrule
3  & 64 & 2.8058 & 819 & $1.1\times10^{-5}$ & $7\times10^{-6}$\\
5  & 64 & 2.3775 & 742 & $1.9\times10^{-5}$ & $9\times10^{-6}$\\
8  & 80 & 2.2594 & 354 & $8.0\times10^{-5}$ & $2\times10^{-5}$\\
10 & 80 & 2.2341 & 827 & $3.0\times10^{-5}$ & $1.5\times10^{-4}$\\
15 & 80 & 2.2099 & 860 & $2.0\times10^{-5}$ & $1.3\times10^{-3}$\\
20 & 80 & 2.2005 & 1200$^\dagger$ & $2.2\times10^{-5}$ & $3.4\times10^{-3}$\\
\bottomrule
\end{tabular}
\end{table}

\paragraph{Velocity cube and the split}
Refining the cube from $64^3$ to $80^3$ nodes at $\Ma=3$ and from $80^3$ to $96^3$ nodes at $\Ma=8$, on the coarse elements, changed the profiles of all nine moments by at most $0.08\,\%$ and the thickness by $0.12$ and $0.01\,\%$ (\SM{app:verification}), less than the differences of the DGFS solutions from DSMC. At $\Ma=10$ the cube is that of FSM, and its tests (Section~\ref{sec:ver:fsm}) apply, since the collision operator is the same.

The split was checked at $\Ma=3$, where one cube of $64^3$ nodes still resolves both gases. The solutions with and without the split differed by at most $0.18\,\%$ in $\rho$, $T$, $q$ and the thickness, and by $0.6$ and $0.8\,\%$ in $R$ and $\Delta$. The solution with the split is the one in error: its fourth-order moments lie further from DSMC than those of FSM, which was computed without the split at this Mach number (Table~\ref{tab:l2}). From $\Ma=5$ the differences of the split solutions from DSMC lie within the bounds of Section~\ref{sec:results:profiles}, so that $\Ma=5$ is the lowest Mach number at which the split was found accurate to that level.

\paragraph{Conservation, negative part and iteration}
The conservation defect before the correction did not depend on $p$ or $h_e$, and the negative part of $g$ was at most $6.6\times10^{-5}$ of the density, so that no limiter was needed. The iteration converges slowly because the position of the shock is not fixed (Section~\ref{sec:dgfs}). As in FSM, the flux error measures the iteration error and not the discretisation. The solutions of Table~\ref{tab:ver:dgfs:runs} needed 350 to 860 iterations, and the one at $\Ma=20$ was stopped at 1200 (dagger), and have flux errors of $1$ to $8\times10^{-5}$.

\subsection{Conservative projection method}
\label{sec:ver:projection}

\paragraph{Homogeneous gas}
The collision operator was tested on a homogeneous gas at $\rho=\theta=1$ with $\Delta v=0.5$, $0.35$ and $0.25$ (Table~\ref{S-tab:app:projection:homog}). The conservation of mass, momentum and energy and the vanishing of the collision integral of a Maxwellian hold to rounding error at any $\Delta v$, and the collision frequency of the Maxwellian was within $0.4\,\%$ of the exact value. The decay rate of the stress of a small thirteen-moment perturbation was below the first Chapman--Enskog approximation by $3.8$, $2.0$ and $0.9\,\%$ at the three steps, that is in proportion to $\Delta v^2$, and that of the heat flux by $1.1$ to $2.3\,\%$. In a shock the relevant ratio is $\Delta v/\sqrt{RT_2}$, which is $0.26$ at $\Ma=3$ with $\Delta v=0.5$ but only $0.06$ to $0.08$ in the computations at $\Ma=15$ and $20$.

\paragraph{Transport scheme and cubature size}
The transport scheme, the time step, the domain and the cubature size were tested at $\Ma=3$ with $\Delta v=0.5$ and $\Delta x=0.1\,\lamone$ (\SM{app:verification}). Two computations that differed only in the random displacements and in the averaging interval gave thicknesses of $2.847$ and $2.851\,\lamone$; this is the statistical level. With the van Leer limiter, chosen from six schemes, the fluxes of the time-averaged solution are constant to $7\times10^{-5}$. The cubature size has a systematic effect: with the uniform cubature the thickness rose from $2.820$ to $2.864\,\lamone$ between $7\times10^{4}$ and $2.3\times10^{6}$ points per step and changed by less than $0.1\,\%$ beyond $1.1\times10^{6}$. The cause of this dependence was not identified. The stratified cubature with $1.05\times10^{6}$ points gave $2.848\,\lamone$, which is $0.6\,\%$ below the converged uniform value; we attribute this to the balance weights at $\Delta v=0.5$ (Section~\ref{sec:projection:strata}).

\paragraph{Velocity step}
Table~\ref{tab:ver:projection:shock} lists the computations. At $\Ma=3$ the largest difference from the DSMC density falls in the ratio of $\Delta v^2$, as does that of every moment up to the fourth order, and the thickness extrapolates linearly in $\Delta v^2$ to $2.811\,\lamone$. At $\Ma=8$ the differences fall a little more slowly than $\Delta v^2$ between $\Delta v=0.5$ and $0.35$, and what remains is of the size of the DSMC noise; the extrapolated thickness is $2.2661\,\lamone$. At $\Ma=15$ and $20$ the two steps give thicknesses that differ by $0.02\,\%$, and the differences from DSMC are at the noise level at both steps. The solutions at $\Ma=5$ and 10 were computed with one step, $0.12$ and $0.09$ of $\sqrt{RT_2}$. Their largest differences from the DSMC density are close to those at $\Ma=3$ and 8 with steps of $0.13$ and $0.08\sqrt{RT_2}$, so that the differences follow the step measured in the downstream thermal speed; the convergence in $\Delta v$ was not tested at these two Mach numbers. At $\Ma=5$ to 20 the fluxes are constant to $1.5\times10^{-4}$ or better.

\begin{table}
\centering
\caption{Projection method, shock computations with $\Delta x=0.1\,\lamone$. $N_q$: stored velocity nodes; $N_c$: cubature points per step (at $\Ma\to\infty$ including $10^6$ beam points). The last two columns give the largest difference from DSMC in per cent of the jump. The moments are averaged over $35\le t\le60$, $22\le t\le40$, $18\le t\le32$, $20\le t\le28$ and $12\le t\le20$ at $\Ma=3$, $5$, $8$, $10$ and $15$ to $20$, in units of $\lamone/\sqrt{RT_1}$, and over $300\le t\le500$ in units of $\lamone/u_1$ at $\Ma\to\infty$. At $\Ma\to\infty$, $\Delta v$ is in units of $u_1$ and $T_2$ is the exact value of \eqref{eq:problem:rhinf}.}
\label{tab:ver:projection:shock}
\small
\begin{tabular}{llrrcccc}
\toprule
$\Ma$ & $\Delta v$ & $N_q$ & $N_c$ & $\delta_\rho/\lamone$ & $T_{xx,\max}/T_2$ & $\rho$ & $T$ \\
\midrule
3 & 0.5 & 10\,897 & $5.7\times10^5$ & 2.858 & 1.1636 & 0.42 & 0.99 \\
3 & 0.35 & 31\,748 & $9.8\times10^5$ & 2.834 & 1.1636 & 0.22 & 0.52 \\
3 & 0.25 & 87\,114 & $2.6\times10^6$ & 2.823 & 1.1636 & 0.12 & 0.29 \\
5 & 0.35 & 115\,675 & $3.3\times10^6$ & 2.3989 & 1.2582 & 0.11 & 0.33 \\
8 & 0.5 & 147\,929 & $1.5\times10^6$ & 2.2712 & 1.3009 & 0.072 & 0.239 \\
8 & 0.35 & 431\,266 & $4.3\times10^6$ & 2.2686 & 1.3009 & 0.045 & 0.136 \\
10 & 0.5 & 282\,440 & $1.9\times10^6$ & 2.2416 & 1.3117 & 0.039 & 0.107 \\
15 & 0.65 & 424\,156 & $2.5\times10^6$ & 2.2132 & 1.3230 & 0.024 & 0.014 \\
15 & 0.5 & 931\,858 & $4.1\times10^6$ & 2.2128 & 1.3230 & 0.020 & 0.011 \\
20 & 0.87 & 415\,902 & $2.4\times10^6$ & 2.2033 & 1.3271 & 0.020 & 0.034 \\
20 & 0.65 & 997\,276 & $4.5\times10^6$ & 2.2036 & 1.3271 & 0.024 & 0.024 \\
$\infty$ & 0.0444 & 179\,590 & $2.3\times10^6$ & 2.2080 & 1.3325 & & \\
$\infty$ & 0.0339 & 404\,543 & $2.7\times10^6$ & 2.2064 & 1.3325 & & \\
$\infty$ & 0.0247 & 1\,046\,458 & $3.8\times10^6$ & 2.2054 & 1.3325 & & \\
\bottomrule
\end{tabular}
\end{table}

\paragraph{The limit of infinite Mach number}
The beam operator \eqref{eq:projection:beam}, tested alone on a homogeneous state, gave a loss rate within $0.7\,\%$ of the exact collision frequency (\SM{app:verification}). In the three shock computations the fluxes are constant to $1.7\times10^{-4}$, the rejected part of the collision amount is below $3\times10^{-8}$, $g$ stayed non-negative, and all quantities vary monotonically with $\Delta v$. The temperature overshoot depends on the normalisation: with the $\theta_2$ of the discrete upstream state \eqref{eq:projection:rhdisc} it is $1.269$ and $1.272\,\%$ at the two finest steps, and with the exact $T_2$, used in the rest of this paper, $1.321$ and $1.300\,\%$. Linear extrapolation in $\Delta v^2$ from the two finest steps gives $\delta_\rho=2.2042\,\lamone$ and an overshoot of $1.276\,\%$. It also removes the finite upstream temperature of the discrete beam, which corresponds to Mach numbers of $43$, $56$ and $77$ at the three steps.

\paragraph{Limitations}
The spatial step is the largest remaining error in the thickness. Halving $\Delta x$ to $0.05\,\lamone$ raised the thickness by $0.18\,\%$ at $\Ma=3$ and lowered it by $0.35\,\%$ at infinite Mach number with the coarsest velocity step, while the overshoot, $T_{xx,\max}$, $q_{\min}$ and $\sigma_{\max}$ changed by at most $0.05\,\%$. The spatial step was not varied at $\Ma=5$ to 20, so the thickness at these Mach numbers may carry an error of this size. The velocity step was not varied at $\Ma=5$ and 10, and the cubature size was varied only at $\Ma=3$. At $\Ma=20$ with $\Delta v=0.87$ the upstream Maxwellian, of thermal width one, is sampled coarsely; the agreement of the two steps shows that the moments do not depend on it, but the distribution function inside the beam is not resolved.

\subsection{Direct simulation Monte Carlo (DSMC)}
\label{sec:ver:dsmc}

The three fluxes \eqref{eq:problem:fluxes}, evaluated from the sampled moments in every bin, are constant across the domain to within $8\times10^{-5}$ of their values at $\Ma=3$ and to within $6\times10^{-5}$ at the higher Mach numbers, which is the size of the standard error of the flux in a single bin. Downstream averages of $\rho$, $u$ and $T$ agree with the Rankine--Hugoniot values to within $4\times10^{-5}$. If the moments are sampled only after the collision step, the peaks of the non-conserved moments are lower by $0.3$ to $1.5\,\%$ and the momentum flux deviates by up to $2\times10^{-3}$; all results use the average of the samples before and after the collisions, with which the momentum flux is constant to the statistical error.

For $\Ma\ge8$ the median standard error of the profiles is $2\times10^{-5}$ of the jump for $\rho$ and $T$ and $2.5\times10^{-4}$ of the peak or less for the other moments (Table~\ref{S-tab:dsmc:errors}); that of the thickness is $0.07\,\%$ at $\Ma=3$ and $0.02$ to $0.04\,\%$ at the higher Mach numbers.

At $\Ma=10$ the computation was repeated with the cell width and the time step both halved. The two solutions differ by at most $1.3\times10^{-4}$ of the jump in $\rho$ and $9.1\times10^{-4}$ in $T_{xx}$; the largest differences amount to seven to nine standard errors, so that they are a resolved effect of the discretisation and not noise. The thickness changed by less than its standard error and the extreme values of the moments by less than $0.06\,\%$ (\SM{app:verification}). A test at $\Ma=5$, with halved cell width and time step and separately with twice the number of simulated molecules, gave differences of the same size. We take $10^{-3}$ of the scale of each quantity as the uncertainty of the DSMC solutions in the comparisons below. The dependence on the number of molecules per cell and on the length of the domain was not tested at $\Ma=10$ and above. The computation for $\Ma\to\infty$ has 6 ensembles in place of 48, each with four times as many time steps, and the standard errors of its thickness and of its largest temperature are $1.5$ and $1.3$ times those at $\Ma=20$.

The DSMC profiles at $\Ma=3$ agree with the table of Ohwada \cite{Ohwada1993} to $6\times10^{-4}$ of the jumps in $\rho$ and $T$, which is close to the rounding of the table. They differ from the tables of Dodulad and Tcheremissine \cite{DoduladTcheremissine2013} at $\Ma=3$ and 8 by at most $0.4\,\%$ of the downstream values, which is within the error stated by these authors (\SM{app:dsmc}). Their table does not extend above $\Ma=8$; there the four methods of this paper are the only check on each other.

\section{Comparison of the methods}
\label{sec:results}

\subsection{Structure of the distribution function}
\label{sec:results:vdf}

\begin{figure}[t]
\centering
\includegraphics[width=\textwidth]{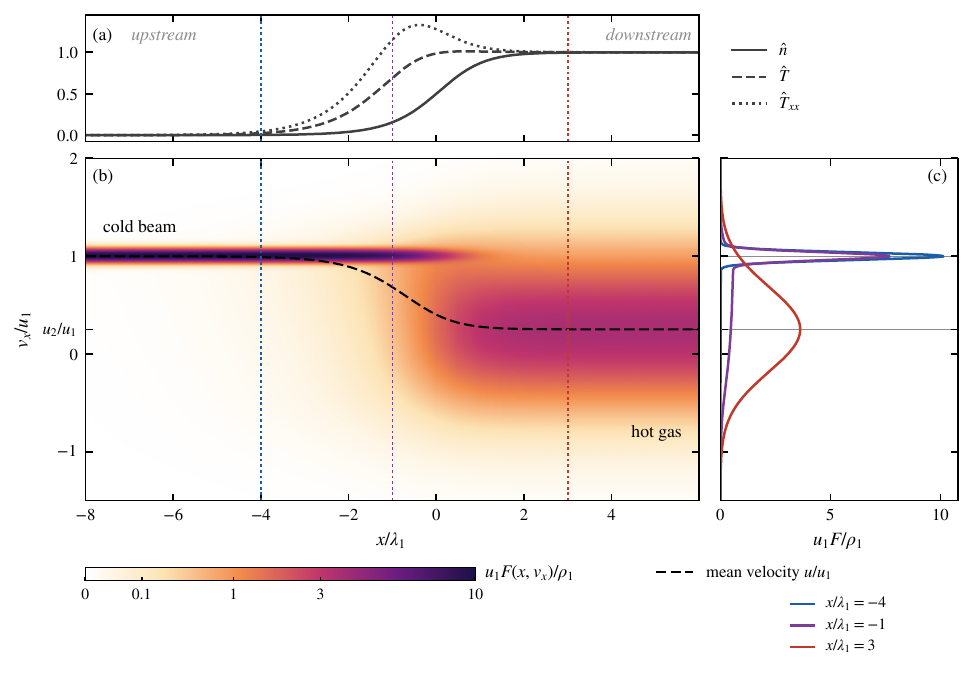}
\caption{The shock at $\Ma=20$ in the $(x,v_x)$ plane, from the DSMC solution. (a) Normalised rises of the density, the temperature and the longitudinal temperature. (b) Reduced distribution $u_1F(x,v_x)/\rho_1$; the colour scale is compressed at large values so that the beam and the hot gas are both visible, and the values are interpolated between sampling positions $0.5\,\lamone$ apart. Dashed line: mean velocity. (c) $F$ at the three positions marked by dotted lines in (a) and (b); the horizontal lines mark $u_1$ and $u_2$.}
\label{fig:phase}
\end{figure}

Fig.~\ref{fig:phase} shows the shock at $\Ma=20$ in the plane of the position $x$ and the velocity component $v_x$. The colour in Fig.~\ref{fig:phase}(b) is the reduced distribution $F(x,v_x)=\int f\,\dd v_y\,\dd v_z$ of the DSMC solution, that is the number of molecules at $x$ that move with $v_x$; the profiles of Fig.~\ref{fig:phase}(a) show where the shock lies, and Fig.~\ref{fig:phase}(c) gives $F$ at three positions. Ahead of the shock all molecules lie in the narrow band at $v_x=u_1$: this is the cold beam, with a thermal width of $1/u_1$ in the scaled velocity. Behind the shock they fill the broad band centred at $u_2\approx u_1/4$, the downstream Maxwellian. The shock is the region where the first band empties and the second fills. The band of the beam does not bend towards $u_2$: the beam keeps its velocity and its width while collisions remove molecules from it, and the mean velocity (dashed line) falls only because the share of the hot gas grows. In the FSM solution the beam carries $81\,\%$ of the density at $x=-2\,\lamone$, $48\,\%$ at $x=-\lamone$ and $12\,\%$ at $x=0$. The hot gas spreads over the range $-u_1\lesssim v_x\lesssim1.5\,u_1$, and its molecules with $v_x<0$ travel upstream against the beam. At $x=-4\,\lamone$ these molecules form a tail two to three orders of magnitude below the beam (Fig.~\ref{S-fig:vdf} of the Supplementary Material). This picture is the reason for the treatment of the beam in Section~\ref{sec:methods}: one uniform velocity grid would have to resolve a width of $1/u_1$ and a range of about $3\,u_1$ at the same position.

\begin{figure}[t]
\centering
\includegraphics[width=\textwidth]{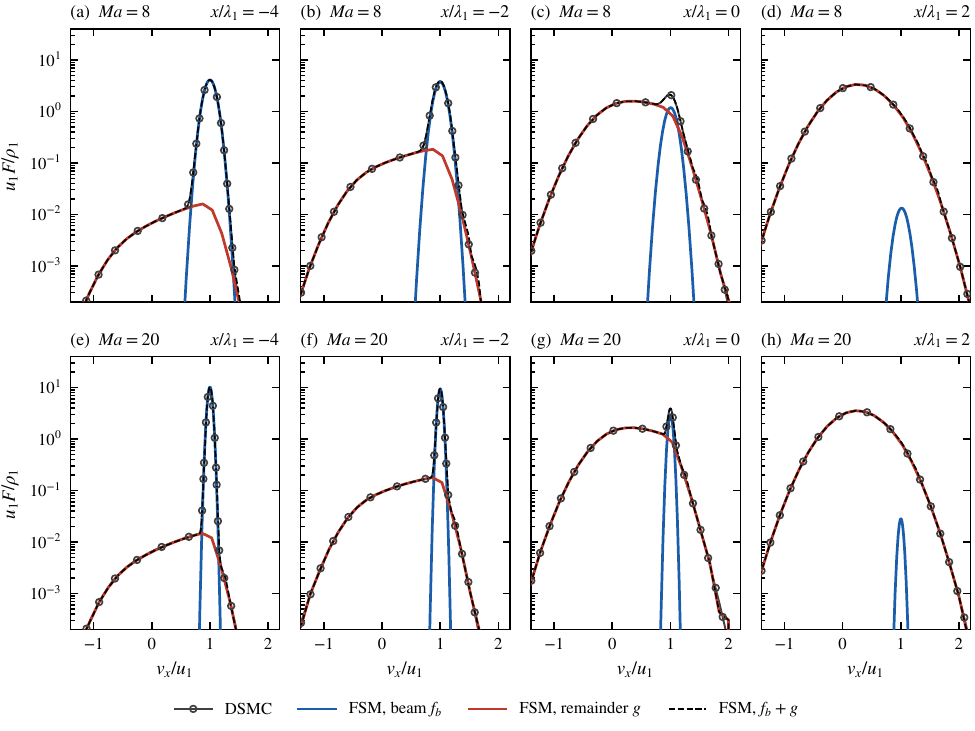}
\caption{Reduced distribution at $x/\lamone=-4$, $-2$, $0$ and $2$ for (a--d) $\Ma=8$ and (e--h) $\Ma=20$: beam $f_b$ and remainder $g$ of the FSM solution, their sum, and DSMC.}
\label{fig:split}
\end{figure}

Fig.~\ref{fig:split} shows how FSM represents this distribution. Ahead of the shock the beam $f_b$ carries the gas, and the remainder $g$ is the broad population of scattered molecules, two to three orders of magnitude below the peak of the beam at $x=-4\,\lamone$. Through the shock the beam is depleted, and at $x=2\,\lamone$ it is two orders of magnitude below the remainder. The remainder has no narrow peak at the beam velocity, which is why a cube of $80^3$ nodes represents it from $\Ma=8$ to 50; $96^3$ nodes were used in the limit of infinite Mach number. The sum $f_b+g$ coincides with the DSMC distribution over the four decades shown, at both Mach numbers; the largest visible difference is at the peak of the beam at $x=0$ and $\Ma=8$, where the polynomial of the beam is least able to follow the broadened beam.

\subsection{Profiles for Mach numbers from 3 to 20}
\label{sec:results:profiles}

\begin{figure}[t]
\centering
\includegraphics[width=\textwidth]{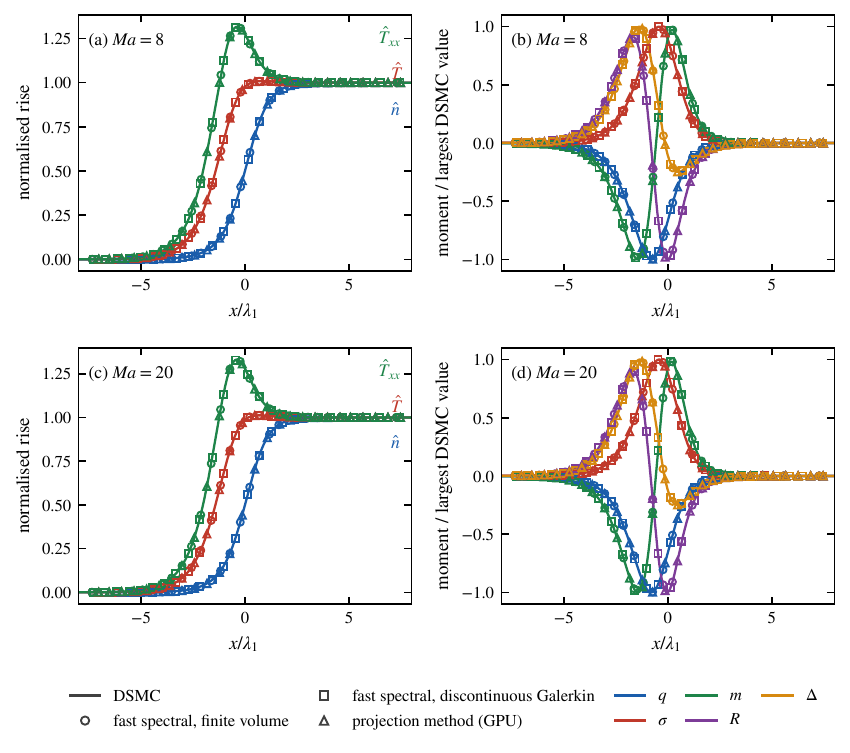}
\caption{Profiles through the shock at (a,b) $\Ma=8$ and (c,d) $\Ma=20$ for every method. (a,c) Normalised rises of the density, the temperature and the longitudinal temperature. (b,d) Stress $\sigma$, heat flux $q$ and the moments $m$, $R$ and $\Delta$, each divided by the largest magnitude of its DSMC profile. Lines: DSMC; symbols: the deterministic solutions at a subset of their points. The DGFS solution at $\Ma=20$ was stopped at its limit of 1200 iterations before the tolerance was met (Section~\ref{sec:ver:dgfs}).}
\label{fig:profiles}
\end{figure}

\begin{figure}[t]
\centering
\includegraphics[width=\textwidth]{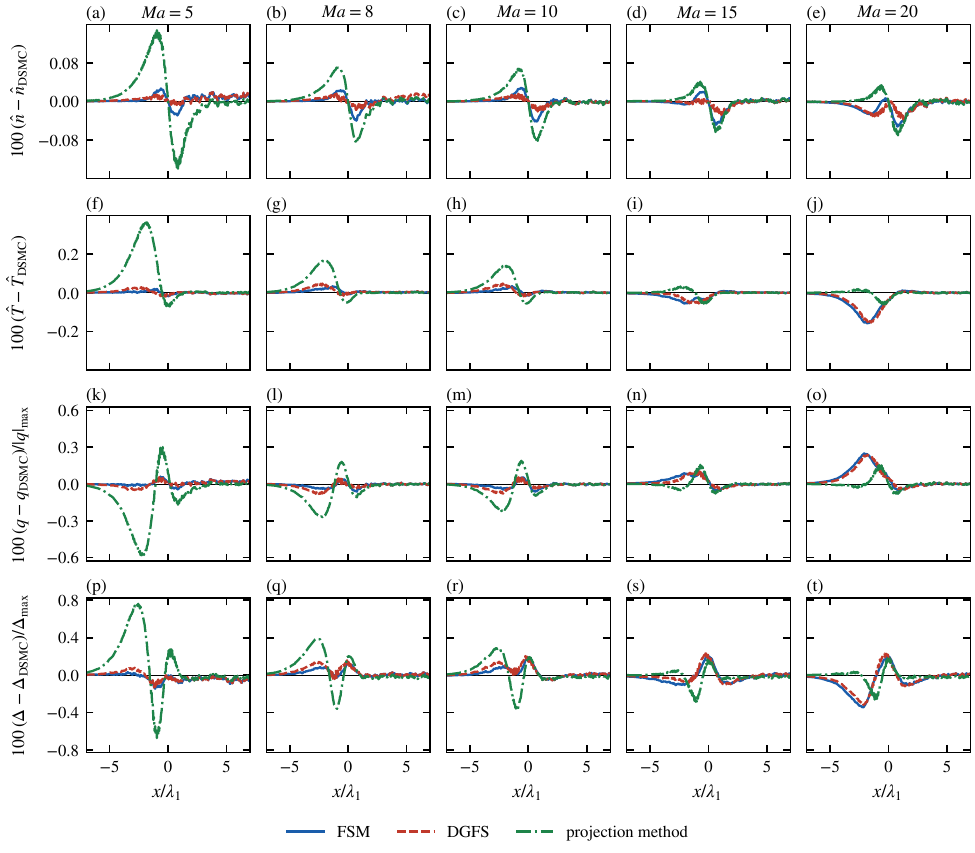}
\caption{Difference between each deterministic solution and DSMC across the shock, in per cent. Rows: density and temperature relative to their jumps, heat flux and $\Delta$ relative to the largest magnitude of the DSMC profile. Columns: $\Ma=5$, 8, 10, 15 and 20. Each row has its own vertical scale.}
\label{fig:differences}
\end{figure}

Fig.~\ref{fig:profiles} shows the profiles of the nine moments at $\Ma=8$ and 20; the profiles of each moment at $\Ma=3$, 8, 15 and 20 are given in Figs~\ref{S-fig:bulk} and~\ref{S-fig:moments} of the Supplementary Material. On the scale of these figures the solutions coincide, in the density and the temperatures as well as in the stress, the heat flux and the moments $m$, $R$ and $\Delta$. The longitudinal temperature overshoots $T_2$ by $16\,\%$ at $\Ma=3$ and by $33\,\%$ at $\Ma=20$, ahead of the density rise; at $\Ma=20$ the temperature reaches half its rise $1.4\,\lamone$ ahead of the density. The moments $m$, $R$ and $\Delta$ change sign inside the shock, and their extremes lie upstream of the density midpoint, where the fast molecules of Fig.~\ref{fig:phase} dominate. The differences from DSMC are plotted separately in Fig.~\ref{fig:differences}, and their norms $E_\phi$ of Section~\ref{sec:problem:difference} are given in Table~\ref{tab:l2}.

\begin{table}[t]
\centering
\caption{Difference $E_\phi$ from DSMC in per cent (Section~\ref{sec:problem:difference}), and difference of the density thickness in per cent (last column). All FSM and DGFS solutions have 288 directions; the FSM solutions at $\Ma=50$ and $\Ma\to\infty$ have $\Delta x=0.1\,\lamone$, the others $0.05\,\lamone$.}
\label{tab:l2}
\footnotesize
\setlength{\tabcolsep}{3.5pt}
\begin{tabular}{llrrrrrrrrrr}
\toprule
$\Ma$ & method & $\rho$ & $u$ & $T$ & $T_{xx}$ & $q$ & $\sigma$ & $m$ & $R$ & $\Delta$ & $\delta_\rho$ \\
\midrule
3 & FSM & 0.0093 & 0.0069 & 0.011 & 0.012 & 0.072 & 0.051 & 0.17 & 0.14 & 0.32 & $+0.16$ \\
 & DGFS & 0.020 & 0.025 & 0.036 & 0.053 & 0.20 & 0.17 & 0.37 & 0.63 & 0.81 & $+0.05$ \\
 & projection & 0.076 & 0.10 & 0.13 & 0.22 & 0.55 & 0.59 & 1.1 & 1.1 & 0.86 & $+0.65$ \\
\addlinespace
5 & FSM & 0.014 & 0.0083 & 0.0065 & 0.0096 & 0.063 & 0.058 & 0.16 & 0.13 & 0.17 & $+0.15$ \\
 & DGFS & 0.011 & 0.0064 & 0.0093 & 0.016 & 0.079 & 0.059 & 0.18 & 0.14 & 0.20 & $-0.34$ \\
 & projection & 0.067 & 0.10 & 0.14 & 0.23 & 0.59 & 0.55 & 1.0 & 1.1 & 0.89 & $+0.56$ \\
\addlinespace
8 & FSM & 0.012 & 0.0097 & 0.011 & 0.016 & 0.059 & 0.059 & 0.12 & 0.12 & 0.12 & $+0.10$ \\
 & DGFS & 0.014 & 0.0090 & 0.014 & 0.023 & 0.084 & 0.067 & 0.16 & 0.19 & 0.18 & $-0.21$ \\
 & projection & 0.035 & 0.046 & 0.065 & 0.11 & 0.29 & 0.25 & 0.49 & 0.53 & 0.48 & $+0.19$ \\
\addlinespace
10 & FSM & 0.013 & 0.011 & 0.010 & 0.015 & 0.063 & 0.059 & 0.12 & 0.15 & 0.16 & $+0.18$ \\
 & DGFS & 0.0066 & 0.0082 & 0.013 & 0.022 & 0.081 & 0.062 & 0.14 & 0.22 & 0.21 & $-0.08$ \\
 & projection & 0.033 & 0.040 & 0.053 & 0.088 & 0.24 & 0.22 & 0.43 & 0.46 & 0.39 & $+0.25$ \\
\addlinespace
15 & FSM & 0.014 & 0.0099 & 0.021 & 0.026 & 0.11 & 0.080 & 0.11 & 0.28 & 0.21 & $+0.13$ \\
 & DGFS & 0.0074 & 0.0060 & 0.017 & 0.016 & 0.098 & 0.052 & 0.12 & 0.32 & 0.21 & $-0.06$ \\
 & projection & 0.023 & 0.017 & 0.019 & 0.032 & 0.11 & 0.11 & 0.30 & 0.26 & 0.22 & $+0.07$ \\
\addlinespace
20 & FSM & 0.017 & 0.028 & 0.058 & 0.078 & 0.26 & 0.14 & 0.26 & 0.46 & 0.40 & $+0.07$ \\
 & DGFS$^\dagger$ & 0.012 & 0.022 & 0.046 & 0.058 & 0.24 & 0.12 & 0.26 & 0.50 & 0.37 & $-0.09$ \\
 & projection & 0.023 & 0.014 & 0.018 & 0.031 & 0.11 & 0.11 & 0.30 & 0.25 & 0.21 & $+0.06$ \\
\addlinespace
50 & FSM & 0.040 & 0.069 & 0.14 & 0.20 & 0.61 & 0.39 & 0.65 & 0.85 & 0.94 & $+0.52$ \\
\addlinespace
$\infty$ & FSM & 0.035 & 0.065 & 0.098 & 0.18 & 0.40 & 0.43 & 0.84 & 0.72 & 0.60 & $+0.35$ \\
 & projection & 0.11 & 0.10 & 0.17 & 0.20 & 0.47 & 0.40 & 0.98 & 0.79 & 0.69 & $+0.74$ \\
 
\bottomrule
\end{tabular}
\end{table}

For the two spectral solvers at $\Ma=5$ to 15 the relative $L_2$ differences from DSMC are at most $0.03\,\%$ in density, velocity and the two temperatures, $0.11\,\%$ in stress and heat flux and $0.32\,\%$ in the moments $m$, $R$ and $\Delta$ (Table~\ref{tab:l2}); the largest, $0.32\,\%$, is that of DGFS in $R$ at $\Ma=15$. The differences are of the size of the discretisation error of DSMC, about $0.1\,\%$ (Section~\ref{sec:ver:dsmc}), and do not show which of the solutions is in error. At $\Ma=3$ the FSM solution, computed without the split, stays within the same bounds except in $\Delta$ ($0.3\,\%$), while the DGFS solution with the split differs more in every group of moments, by up to $0.8\,\%$ in $\Delta$, which is the error of the split at this Mach number (Section~\ref{sec:ver:dgfs}). For the projection method at $\Ma=8$ to 20 the differences are at most $0.07\,\%$ in density, velocity and temperature ($0.11\,\%$ in $T_{xx}$), $0.3\,\%$ in stress and heat flux and $0.5\,\%$ in $m$, $R$ and $\Delta$; where they exceed those of the spectral solvers they are errors of the projection solution, and they are discussed below.

The FSM solution at $\Ma=20$, computed with 288 directions as those at the lower Mach numbers, differs somewhat more than they do: by $0.02$ to $0.08\,\%$ in density, velocity and the two temperatures, $0.26$ and $0.14\,\%$ in heat flux and stress and $0.26$ to $0.46\,\%$ in $m$, $R$ and $\Delta$ ($0.46\,\%$ in $R$), and the DGFS solution, stopped at its limit of 1200 iterations with a last change of $1.6\times10^{-5}$, by $0.01$ to $0.06\,\%$, $0.24$ and $0.12\,\%$ and $0.26$ to $0.50\,\%$. Its temperature overshoot of $1.187\,\%$ lies between those of DSMC ($1.188\,\%$) and of the projection method ($1.186\,\%$), and its largest stress is $0.10\,\%$ above that of DSMC (Tables~\ref{tab:peaks:a} and~\ref{tab:peaks:b}). The conservation defect of the collision integral before the correction is $3\times10^{-3}$ at this Mach number, two orders of magnitude larger than at $\Ma=8$ (Fig.~\ref{fig:defect}). The number of directions matters here: a solution with 128 directions on the same cells differed from DSMC about twice as much in the higher moments (Section~\ref{sec:ver:fsm}). At $\Ma=50$, with 288 directions and $\Delta x=0.1\,\lamone$, the FSM solution differs from DSMC by up to $0.2\,\%$ in density, velocity and the two temperatures, $0.6\,\%$ in stress and heat flux and $0.9\,\%$ in $m$, $R$ and $\Delta$. Its thickness is $0.5\,\%$ larger, which is the excess that this cell size gives at the lower Mach numbers ($0.5$ to $0.7\,\%$).

\begin{figure}[t]
\centering
\includegraphics[width=\textwidth]{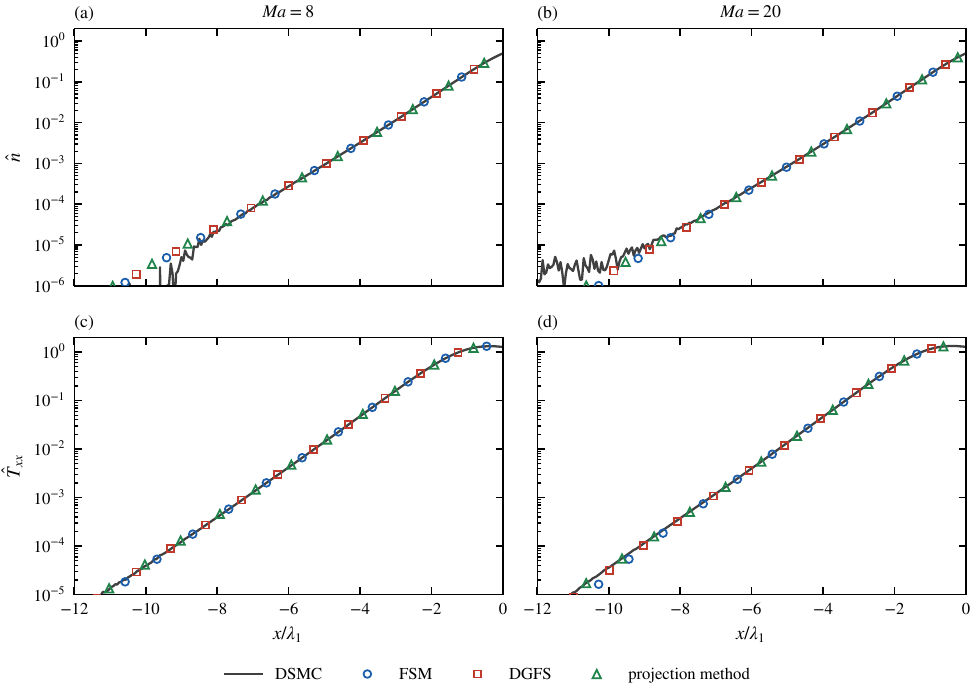}
\caption{Rise of (a,b) the density and (c,d) the longitudinal temperature ahead of the shock at $\Ma=8$ and $20$, on a logarithmic scale. DGFS is shown at both Mach numbers; at $\Ma=20$ it was stopped at its limit of 1200 iterations before the tolerance was met.}
\label{fig:tail}
\end{figure}

The moments $m$, $R$ and $\Delta$ weight the tails of the distribution function with the third and fourth powers of the peculiar velocity. Their agreement shows that the solvers reproduce the few fast molecules that carry these moments ahead of the shock. Fig.~\ref{fig:tail} shows this precursor on a logarithmic scale. At $\Ma=8$ the deterministic solutions follow DSMC down to about $10^{-5}$ of the jump, in the density and in the longitudinal temperature; below that the DSMC density scatters. At $\Ma=20$ FSM, DGFS and the projection method follow DSMC over the same range. At $\Ma=3$ the temperature overshoot is only $0.05\,\%$ of $T_2$, and the methods differ in it by up to $0.01$ percentage points.

The two spectral solvers use the same collision operator and differ only in the treatment of $x$. Their differences from DSMC are of the same size between $\Ma=5$ and $10$, and at $\Ma=10$ they have the same shape (Fig.~\ref{fig:differences}, column $\Ma=10$), which points to the velocity discretisation or to DSMC itself and not to the discretisation in $x$. The thickness is the one quantity in which the two differ measurably: for $\Ma=5$ to 20 the FSM value is above the DSMC value, and for $\Ma=5$ to 10 the DGFS value is below it, both within $0.4\,\%$. The FSM thickness extrapolated in the cell size agrees with DSMC to $0.05\,\%$ or better for $\Ma=3$ to 15 (Fig.~\ref{fig:convergence}a).

At $\Ma=20$ the FSM thickness with $\Delta x=0.05\,\lamone$ is $0.07\,\%$ above the DSMC value ($2.2039$ against $2.2024\,\lamone$), close to the $0.10$ to $0.18\,\%$ above DSMC that the same cell size gives at $\Ma=3$ to 15. With $\Delta x=0.1\,\lamone$ the FSM thickness at $\Ma=20$ is $0.56\,\%$ above DSMC, as at the lower Mach numbers ($0.49$ to $0.66\,\%$). The fall of about $0.5\,\%$ between the two cell sizes at $\Ma=20$, both with 288 directions, is thus of the size of the fall of $0.33$ to $0.48\,\%$ that the cell size produces at $\Ma=3$ to 15; the solution with $\Delta x=0.1\,\lamone$ at $\Ma=20$ did not meet the tolerance (Section~\ref{sec:ver:fsm}), so that no extrapolation in the cell size is given at this Mach number.

At $\Ma=8$ the discrete-velocity solution of Theofilis \cite{Theofilis2026} gives a thickness of $2.28\,\lamone$ (inverse $0.439$) and a temperature overshoot of $0.86\,\%$ of the jump $T_2-T_1$, which is $0.82\,\%$ of $T_2$. The present solutions give $2.259$ to $2.269\,\lamone$ and $0.82$ to $0.83\,\%$ of $T_2$ (Tables~\ref{tab:peaks:a} and~\ref{tab:peaks:b}), so that the overshoots agree and the thicknesses differ by about $0.6\,\%$.

The error of the projection method is of second order in the velocity step, and the cubature adds statistical noise. Its differences from DSMC are largest at $\Ma=3$ and 5, where they reach $0.14\,\%$ in density, velocity and temperature ($0.23\,\%$ in $T_{xx}$), $0.6\,\%$ in stress and heat flux, $1.1\,\%$ in $m$, $R$ and $\Delta$ and $0.65\,\%$ in the thickness. At these Mach numbers the velocity step is $0.13$ and $0.12$ of the downstream thermal speed, against $0.06$ to $0.09$ at the higher Mach numbers. At $\Ma=8$ and 10 the differences are two to six times those of the spectral solvers, mainly ahead of the shock (Fig.~\ref{fig:differences}, columns $\Ma=8$ and 10); the solution at $\Ma=10$ was computed with one velocity step. At $\Ma=15$ and $20$ they are at the level of the spectral solvers at $\Ma\le15$.

\subsection{Dependence on the Mach number}
\label{sec:results:mach}

Tables~\ref{tab:peaks:a} and~\ref{tab:peaks:b} list, for every method, the density thickness, the overshoot of the temperature and the extreme values of the other moments. The full profiles of all moments are provided as supplementary data files. When the moments are scaled with $\rho_1$ and $u_1$, all of them approach finite limits as the Mach number grows (Fig.~\ref{fig:mach}). The temperature overshoot grows from $0.4\,\%$ of $T_2$ at $\Ma=5$ to $1.19\,\%$ at $\Ma=20$, and the largest longitudinal temperature from $1.26\,T_2$ to $1.33\,T_2$. The thickness falls from $2.39$ to $2.20\,\lamone$. A hard-sphere shock thus keeps a finite thickness on the scale of the upstream mean free path, because the cross-section of hard spheres does not depend on the relative speed \cite{Bird1970,CercignaniEtAl1999}.

The upstream temperature enters the scaled problem only through $RT_1/u_1^2=3/(5\Ma^2)$. For $\Ma\ge8$ the moments scaled with $\rho_1$ and $u_1$ vary close to linearly in $1/\Ma^2$ and approach the values at infinite Mach number. Values at intermediate Mach numbers can therefore be interpolated in $1/\Ma^2$ between the tabulated ones, and at $\Ma=20$ the peak values of $\sigma$, $q$, $m$, $R$ and $\Delta$ are within $1\,\%$ of their values in the limit.

The DSMC computations at $\Ma=50$ and 100 fill the interval between $\Ma=20$ and the limit. Their peak values of $\sigma$, $q$, $m$, $R$ and $\Delta$ are within $0.12\,\%$ and $0.04\,\%$ of those at infinite Mach number, and the temperature overshoot and the largest longitudinal temperature rise towards their values in the limit (Fig.~\ref{fig:mach}). The thicknesses at $\Ma=50$ and 100 and in the limit differ by at most $8\times10^{-4}\,\lamone$, which is of the size of their standard errors, $3$ to $9\times10^{-4}\,\lamone$. The straight line in $1/\Ma^2$ through the DSMC thicknesses at $\Ma=15$ and 20 gives values at $\Ma=50$, 100 and in the limit that are $0.03$ to $0.08\,\%$ above the computed ones, which is within the statistical error of the extrapolation, $1.5\times10^{-3}\,\lamone$. The FSM solutions at $\Ma=30$ and 50 were computed with $\Delta x=0.1\,\lamone$, and the one at $\Ma=30$ is not converged. At $\Ma=50$ the FSM peak values of $\sigma$, $q$, $m$, $R$ and $\Delta$ differ from those of DSMC by $0.1$ to $0.5\,\%$, and the overshoot is $0.01$ percentage points lower.

The linear law in $1/\Ma^2$ can be tested as a prediction. Straight lines were fitted to the DSMC values at $\Ma=8$, 10, 15 and 20 only, and extended to $\Ma=50$, 100 and the limit, which were not used in the fit (Fig.~\ref{fig:limit}; the fitted lines and the values are given in the supplementary data files). For the extreme values of $\sigma$, $q$, $m$, $R$ and $\Delta$ the extrapolated values at infinite Mach number differ from the computed ones by between $0.003$ and $0.08\,\%$, and the extrapolated thickness is $2.1902\,\lamone$ against $2.1904\,\lamone$. These differences are of the size of the scatter of the fitted points about their lines, so that the solution in the limit is predicted by the solutions at $\Ma\le20$ to the accuracy with which these are known. The overshoot of the temperature is the exception: the line gives $1.254\,\%$ in the limit, and the computed value is $1.268\,\%$, with $1.256$ and $1.263\,\%$ at $\Ma=50$ and 100 also above the line. The overshoot is the difference between the largest temperature and $T_2$, both of which depend on the Mach number, and it is two orders of magnitude smaller than either; a dependence on $1/\Ma^2$ that is not linear is therefore seen in it first.

\begin{figure}[t]
\centering
\includegraphics[width=\textwidth]{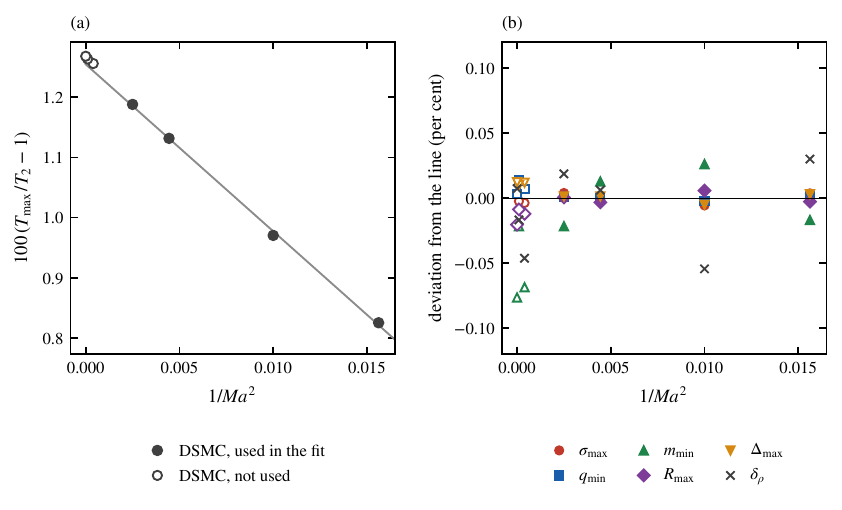}
\caption{Test of the linear dependence on $1/\Ma^2$ with the DSMC solutions. Straight lines are fitted by unweighted least squares to the unrounded values at $\Ma=8$, 10, 15 and 20 (filled symbols) and extended to $\Ma=50$, 100 and $\infty$ (open symbols), which are not used in the fit. (a) Overshoot of the temperature and its line. (b) Deviation of the extreme values of $\sigma$, $q$, $m$, $R$ and $\Delta$ and of the thickness from their lines, in per cent.}
\label{fig:limit}
\end{figure}

\begin{figure}[t]
\centering
\includegraphics[width=\textwidth]{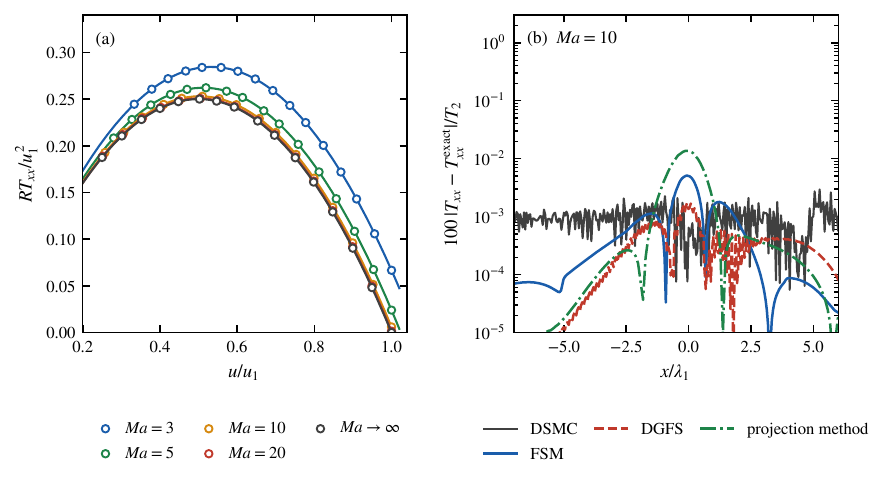}
\caption{The relation \eqref{eq:results:txx} between the mean velocity and the longitudinal temperature, which follows from the fluxes of mass and momentum. (a) DSMC solutions at $\Ma=3$, 5, 10, 20 and $\infty$ (symbols, a subset of the points) and the exact parabolas (lines). (b) Magnitude of the deviation from the relation through the shock at $\Ma=10$, in per cent of $T_2$, for every method.}
\label{fig:exact}
\end{figure}

\begin{figure}[tp]
\centering
\includegraphics[width=\textwidth]{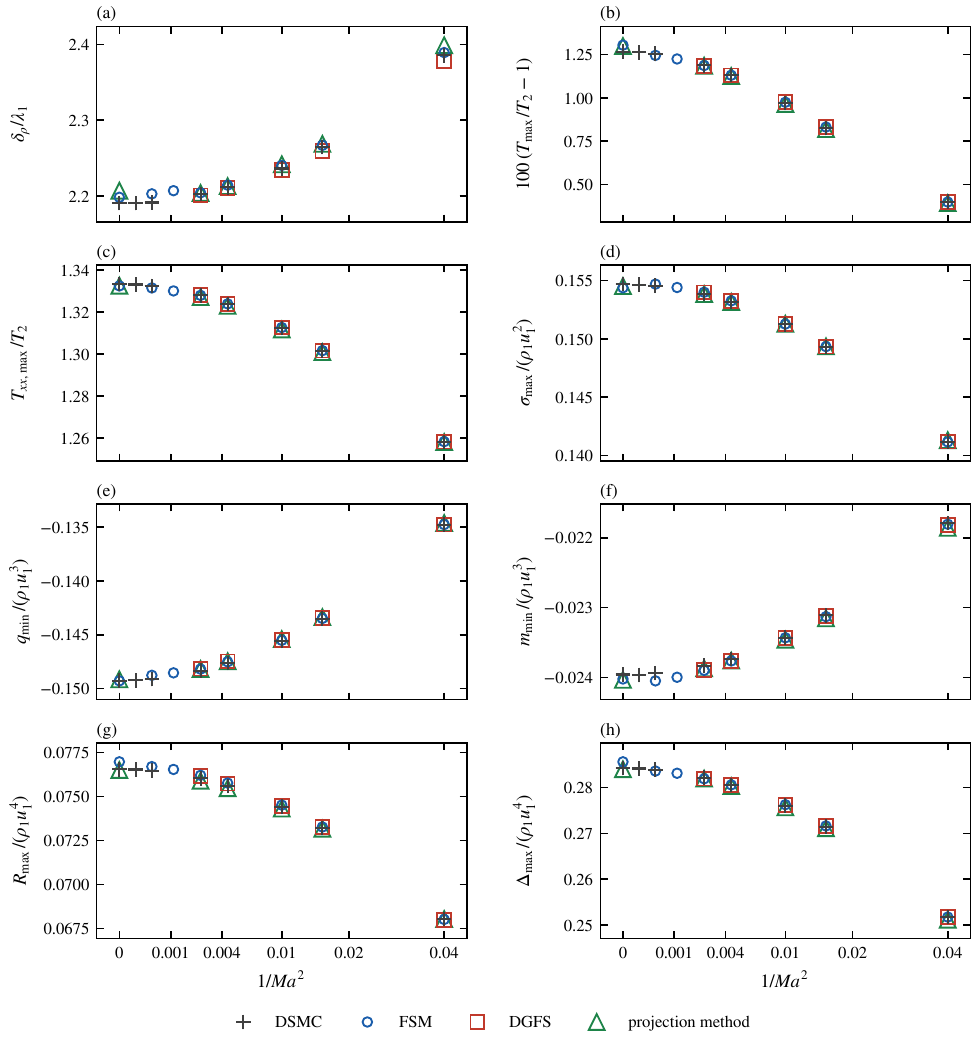}
\caption{Shock quantities against $1/\Ma^2$ for $\Ma\geq5$, on a square-root axis; the points at zero are the solutions for $\Ma\to\infty$. (a) Density thickness, (b) overshoot of the temperature, (c) largest longitudinal temperature, (d) largest stress, (e) smallest heat flux, (f--h) extreme values of $m$, $R$ and $\Delta$. DSMC: $\Ma=5$ to 20, 50, 100 and $\infty$; FSM: $\Ma=5$ to 20, 30, 50 and $\infty$ (at 30 and 50 with $\Delta x=0.1\,\lamone$); DGFS: $\Ma=5$ to 20; projection method: $\Ma=5$ to 20 and $\infty$.}
\label{fig:mach}
\end{figure}

The largest longitudinal temperature is known exactly at every Mach number. The first two relations of \eqref{eq:problem:fluxes} give
\begin{equation}
RT_{xx}=u\left(u_1+\frac{RT_1}{u_1}-u\right),
\label{eq:results:txx}
\end{equation}
so that the largest value is $(u_1+RT_1/u_1)^2/4$, reached where $u=(u_1+RT_1/u_1)/2$; in the limit it is $4/3$ of $RT_2$. Table~\ref{tab:peaks:a} gives the values in the lines marked `exact'. The relation follows from the conservation laws alone, so that the largest $T_{xx}$ of a numerical solution measures its discretisation error directly, without reference to another method. DSMC, DGFS and the FSM solutions with $\Delta x=0.05\,\lamone$ reproduce the exact value to $0.02\,\%$ or better. The projection method is $0.06$ to $0.08\,\%$ low from $\Ma=8$ to the limit, at every velocity step (Table~\ref{tab:ver:projection:shock}); the FSM solutions with $\Delta x=0.1\,\lamone$, at $\Ma=30$ and 50 and in the limit, are $0.07\,\%$ low. All solutions that are low by more than $0.02\,\%$ have $\Delta x\ge0.1\,\lamone$, but the projection solutions at $\Ma=3$ and 5, with the same $\Delta x$, are within $0.02\,\%$; the origin of the deficit was not examined. Fig.~\ref{fig:exact} shows the relation through the whole shock. The DSMC solutions of all Mach numbers lie on their parabolas \eqref{eq:results:txx} in the plane of $u$ and $T_{xx}$ (Fig.~\ref{fig:exact}a), and at $\Ma=10$ the deviation of DSMC, FSM, DGFS and the projection method from the relation stays below $0.014\,\%$ of $T_2$ at every position (Fig.~\ref{fig:exact}b).

\begin{table}[t]
\centering
\caption{Density thickness in upstream mean free paths, overshoot of the temperature in per cent, and largest longitudinal temperature, for every method. The thickness is evaluated as described in Section~\ref{sec:problem:moments}. The lines marked `exact' give the largest longitudinal temperature that follows from \eqref{eq:results:txx}. The FSM solutions at $\Ma=30$, 50 and $\Ma\to\infty$ were computed with $\Delta x=0.1\,\lamone$ (Section~\ref{sec:fsm}). $\dagger$: iteration stopped at its limit before the tolerance was met.}
\label{tab:peaks:a}
\small
\begin{tabular}{llrrr}
\toprule
$\Ma$ & method & $\delta_\rho/\lamone$ & $100\,(T_{\max}/T_2-1)$ & $T_{xx,\max}/T_2$ \\
\midrule
3 & DSMC & 2.8045 & 0.056 & 1.1636 \\
 & FSM & 2.8089 & 0.046 & 1.1636 \\
 & DGFS & 2.8058 & 0.047 & 1.1636 \\
 & projection & 2.8226 & 0.051 & 1.1636 \\
 & exact &  &  & 1.1636 \\
\addlinespace
5 & DSMC & 2.3856 & 0.400 & 1.2582 \\
 & FSM & 2.3892 & 0.398 & 1.2583 \\
 & DGFS & 2.3775 & 0.397 & 1.2584 \\
 & projection & 2.3989 & 0.392 & 1.2582 \\
 & exact &  &  & 1.2584 \\
\addlinespace
8 & DSMC & 2.2643 & 0.825 & 1.3016 \\
 & FSM & 2.2666 & 0.831 & 1.3016 \\
 & DGFS & 2.2594 & 0.831 & 1.3017 \\
 & projection & 2.2686 & 0.819 & 1.3009 \\
 & exact &  &  & 1.3017 \\
\addlinespace
10 & DSMC & 2.2360 & 0.970 & 1.3125 \\
 & FSM & 2.2401 & 0.974 & 1.3126 \\
 & DGFS & 2.2341 & 0.975 & 1.3127 \\
 & projection & 2.2416 & 0.965 & 1.3117 \\
 & exact &  &  & 1.3127 \\
\addlinespace
15 & DSMC & 2.2112 & 1.132 & 1.3239 \\
 & FSM & 2.2140 & 1.131 & 1.3239 \\
 & DGFS & 2.2099 & 1.130 & 1.3239 \\
 & projection & 2.2128 & 1.126 & 1.3230 \\
 & exact &  &  & 1.3240 \\
\addlinespace
20 & DSMC & 2.2024 & 1.188 & 1.3280 \\
 & FSM & 2.2039 & 1.187 & 1.3279 \\
 & DGFS$^\dagger$ & 2.2005 & 1.186 & 1.3280 \\
 & projection & 2.2037 & 1.186 & 1.3271 \\
 & exact &  &  & 1.3280 \\
\addlinespace
30 & FSM$^\dagger$ & 2.2067 & 1.225 & 1.3300 \\
 & exact &  &  & 1.3310 \\
\addlinespace
50 & DSMC & 2.1911 & 1.256 & 1.3324 \\
 & FSM & 2.2025 & 1.246 & 1.3315 \\
 & exact &  &  & 1.3325 \\
\addlinespace
100 & DSMC & 2.1903 & 1.263 & 1.3331 \\
 & exact &  &  & 1.3331 \\
\addlinespace
$\infty$ & DSMC & 2.1904 & 1.268 & 1.3333 \\
 & FSM & 2.1980 & 1.305 & 1.3324 \\
 & projection & 2.2066 & 1.300 & 1.3325 \\
 & exact &  &  & 1.3333 \\
 
\bottomrule
\end{tabular}
\end{table}

\begin{table}[t]
\centering
\caption{Extreme values of the moments for every method, divided by $\rho_1u_1^{k}$ with $k=3$ ($q$, $m$), $2$ ($\sigma$) and $4$ ($R$, $\Delta$). $\dagger$ as in Table~\ref{tab:peaks:a}.}
\label{tab:peaks:b}
\small
\begin{tabular}{llrrrrr}
\toprule
$\Ma$ & method & $q_{\min}$ & $\sigma_{\max}$ & $m_{\min}$ & $R_{\max}$ & $\Delta_{\max}$ \\
\midrule
3 & DSMC & $-$0.11133 & 0.11886 & $-$0.01800 & 0.05347 & 0.19801 \\
 & FSM & $-$0.11132 & 0.11890 & $-$0.01801 & 0.05347 & 0.19803 \\
 & DGFS & $-$0.11138 & 0.11879 & $-$0.01799 & 0.05322 & 0.19692 \\
 & projection & $-$0.11116 & 0.11904 & $-$0.01808 & 0.05341 & 0.19720 \\
\addlinespace
5 & DSMC & $-$0.13476 & 0.14118 & $-$0.02179 & 0.06804 & 0.25177 \\
 & FSM & $-$0.13476 & 0.14115 & $-$0.02181 & 0.06802 & 0.25175 \\
 & DGFS & $-$0.13476 & 0.14118 & $-$0.02181 & 0.06800 & 0.25174 \\
 & projection & $-$0.13461 & 0.14130 & $-$0.02186 & 0.06804 & 0.25117 \\
\addlinespace
8 & DSMC & $-$0.14351 & 0.14931 & $-$0.02311 & 0.07320 & 0.27148 \\
 & FSM & $-$0.14349 & 0.14933 & $-$0.02313 & 0.07327 & 0.27161 \\
 & DGFS & $-$0.14348 & 0.14933 & $-$0.02312 & 0.07325 & 0.27158 \\
 & projection & $-$0.14336 & 0.14935 & $-$0.02315 & 0.07317 & 0.27112 \\
\addlinespace
10 & DSMC & $-$0.14557 & 0.15124 & $-$0.02343 & 0.07441 & 0.27604 \\
 & FSM & $-$0.14552 & 0.15126 & $-$0.02343 & 0.07451 & 0.27624 \\
 & DGFS & $-$0.14552 & 0.15126 & $-$0.02343 & 0.07447 & 0.27624 \\
 & projection & $-$0.14541 & 0.15129 & $-$0.02346 & 0.07431 & 0.27566 \\
\addlinespace
15 & DSMC & $-$0.14762 & 0.15316 & $-$0.02373 & 0.07560 & 0.28058 \\
 & FSM & $-$0.14752 & 0.15326 & $-$0.02376 & 0.07576 & 0.28056 \\
 & DGFS & $-$0.14748 & 0.15325 & $-$0.02376 & 0.07573 & 0.28058 \\
 & projection & $-$0.14747 & 0.15317 & $-$0.02376 & 0.07547 & 0.28030 \\
\addlinespace
20 & DSMC & $-$0.14834 & 0.15384 & $-$0.02383 & 0.07602 & 0.28216 \\
 & FSM & $-$0.14820 & 0.15400 & $-$0.02390 & 0.07620 & 0.28189 \\
 & DGFS$^\dagger$ & $-$0.14816 & 0.15399 & $-$0.02390 & 0.07618 & 0.28193 \\
 & projection & $-$0.14818 & 0.15384 & $-$0.02387 & 0.07589 & 0.28193 \\
\addlinespace
30 & FSM$^\dagger$ & $-$0.14855 & 0.15440 & $-$0.02400 & 0.07653 & 0.28310 \\
\addlinespace
50 & DSMC & $-$0.14912 & 0.15455 & $-$0.02394 & 0.07646 & 0.28390 \\
 & FSM & $-$0.14878 & 0.15469 & $-$0.02405 & 0.07669 & 0.28358 \\
\addlinespace
100 & DSMC & $-$0.14924 & 0.15466 & $-$0.02397 & 0.07653 & 0.28414 \\
\addlinespace
$\infty$ & DSMC & $-$0.14927 & 0.15470 & $-$0.02396 & 0.07654 & 0.28423 \\
 & FSM & $-$0.14929 & 0.15438 & $-$0.02402 & 0.07697 & 0.28559 \\
 & projection & $-$0.14915 & 0.15453 & $-$0.02404 & 0.07650 & 0.28397 \\
 
\bottomrule
\end{tabular}
\end{table}

\subsection{The limit of infinite Mach number}
\label{sec:results:minf}

For $\Ma\to\infty$ three solutions were computed with a beam of zero temperature upstream: DSMC, FSM and the projection method (the last lines of Tables~\ref{tab:peaks:a} and~\ref{tab:peaks:b}; their profiles are shown in Fig.~\ref{S-fig:minf} of the Supplementary Material). All are normalised with the exact downstream temperature $RT_2=3u_1^2/16$. In this limit \eqref{eq:results:txx} becomes $RT_{xx}=u\,(u_1-u)$, whose largest value $u_1^2/4$ is $4/3$ of $RT_2$; DSMC reproduces it, and FSM and the projection method are $0.07$ and $0.06\,\%$ low. The temperature overshoot is $1.268\,\%$ of $T_2$ with DSMC, $1.305\,\%$ with FSM and $1.300\,\%$ with the projection method. The two deterministic values agree to $0.005$ percentage points and both lie about $0.035$ points above the DSMC value, whose standard error is $0.003$ points; the difference is not explained by the statistical scatter of DSMC. The refinement tests of the projection method identify a substantial contribution from the discrete representation of the cold beam: at the finest velocity step the overshoot is $1.300\,\%$ of the exact downstream temperature and $1.272\,\%$ of the downstream temperature of the discrete upstream state, and extrapolation in $\Delta v^2$ gives $1.276\,\%$ (Section~\ref{sec:ver:projection}). The overshoot in this limit is therefore sensitive to the velocity discretisation and to the downstream normalisation; the remaining difference of the projection method, that of FSM and the discretisation error of DSMC in the limit require further assessment. The values in the tables are all normalised with the exact $T_2$. The three solutions agree to $0.1\,\%$ in the smallest heat flux, to $0.2\,\%$ in the largest stress, to $0.3\,\%$ in $m_{\min}$, to $0.6\,\%$ in $\Delta_{\max}$ and to $0.6\,\%$ in $R_{\max}$, where the FSM values are the largest. The profiles differ more than the peaks. The $L_2$ differences of the two deterministic solutions from DSMC are $0.05$ to $0.2\,\%$ in density, velocity and temperature ($0.2\,\%$ in $T_{xx}$), $0.4$ to $0.5\,\%$ in stress and heat flux and $0.6$ to $1.0\,\%$ in $m$, $R$ and $\Delta$ (Table~\ref{tab:l2}); the largest, $0.98\,\%$, is that of the projection method in $m$, and these are among the largest entries of that table. Both deterministic solutions have $\Delta x=0.1\,\lamone$, and neither velocity grid resolves the singular part of the remainder at the beam velocity (Section~\ref{sec:fsm}).

\begin{figure}[t]
\centering
\includegraphics[width=\textwidth]{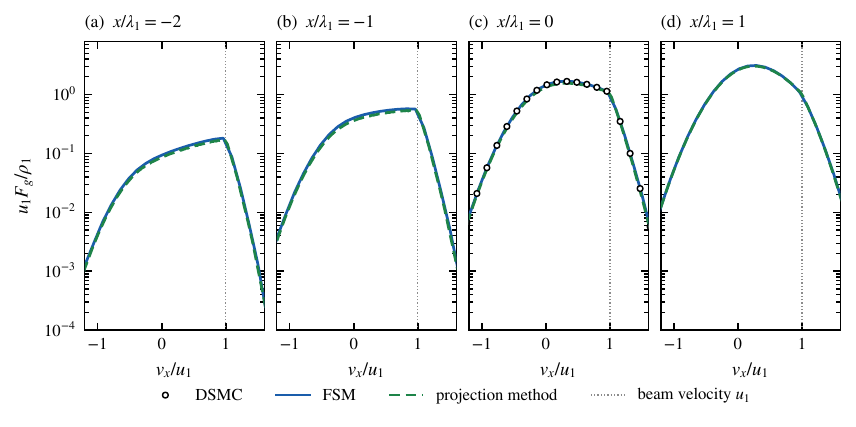}
\caption{Reduced distribution $F_g=\int g\,\dd v_y\,\dd v_z$ of the molecules outside the beam at infinite Mach number, at $x/\lamone=-2$, $-1$, $0$ and $1$: FSM (remainder $g$ of the tabulated solution with 288 directions), projection method ($g$) and, at $x=0$, DSMC without the bin that contains the beam. Dotted line: beam velocity $u_1$.}
\label{fig:vdf_minf}
\end{figure}

The distribution function in this limit is compared in Fig.~\ref{fig:vdf_minf}. Both deterministic solvers carry the beam as a delta function at $v_x=u_1$ and the rest on their grids, so that the figure shows the reduced distribution of the rest. It rises steeply towards $v_x=u_1$ from below and falls behind it, with a kink at the beam velocity; FSM and the projection method agree on this shape at every position, and at $x=0$, where DSMC samples the distribution, all three coincide to within the line width outside a bin of $\pm0.02\,u_1$ about the beam. The kink is the singular behaviour of the collided molecules near the beam velocity that neither velocity grid resolves. It is one source of the remaining differences between the deterministic solutions and DSMC, together with the cell size and, in FSM, the number of directions.

The thickness is the least certain quantity. The three values are $2.1904\,\lamone$ (DSMC), $2.1980\,\lamone$ (FSM) and $2.2066\,\lamone$ (projection method), so that they span $2.19$ to $2.21\,\lamone$. The two deterministic values still carry discretisation errors. Both were obtained with $\Delta x=0.1\,\lamone$; halving the cell lowered the projection value by $0.35\,\%$ (Section~\ref{sec:ver:projection}), and the FSM values at $\Ma=3$ to 15 fall by $0.3$ to $0.5\,\%$ under the same change (Fig.~\ref{fig:convergence}a). The FSM value, now $0.35\,\%$ above the DSMC value, is therefore expected to come close to it when the cell is halved, and the distance of $0.35\,\%$ is not a measure of its error. The FSM value also depends on the number of directions: with 128 directions it was $0.2\,\%$ smaller (\SM{app:verification}). Both deterministic values depend on the velocity step, through the singular part of $g$ at the beam velocity. With the finite differences of the solver the projection values at the two finest velocity steps are $2.2064$ and $2.2054\,\lamone$, and their extrapolation in $\Delta v^2$ is $2.2042\,\lamone$. The DSMC value is supported by the DSMC computations at $\Ma=50$ and 100, which give the same thickness to within $8\times10^{-4}\,\lamone$ (Section~\ref{sec:results:mach}).

Two earlier solutions of this limit give the temperature overshoot. Cercignani, Frezzotti and Grosfils \cite{CercignaniEtAl1999} found about $1\,\%$ with DSMC; the present DSMC value is $1.27\,\%$, with a standard error of $0.003$ percentage points, and the two deterministic values are $1.305\,\%$ (FSM) and $1.300\,\%$ (projection method). Takata, Aoki and Cercignani \cite{TakataEtAl2000} found $0.28\,\%$, close to their estimated error; in their solution the collisions of the remainder with itself are replaced by the BGK model, so that it is not a solution of the full Boltzmann equation. Neither paper gives a value of the density thickness.

\subsection{Computing time and accuracy}
\label{sec:cost}

Table~\ref{tab:cost} gives the grids, the numbers of steps and the computing times of the solutions of this section. All deterministic solutions were obtained on one GPU in double precision (\SM{app:figures}). DSMC ran on CPU cores and took 47 to 146 core-hours per Mach number for $\Ma=3$ to 20, about 600 core-hours in all; the computations at $\Ma=50$ and 100 took 167 and 313 core-hours, and the one at infinite Mach number 27. The times are not a benchmark under equal conditions: the methods were stopped by different criteria, and some solutions were started from a coarser one.

\begin{table}[t]
\centering
\caption{Computing time on one GPU. For the spectral solvers, nodes are the nodes of the velocity cube, points are cells (FSM) or solution points (DGFS) in $x$, and steps are iterations. For the projection method, nodes are the stored velocity nodes (one quarter of the sphere), points are cells and steps are time steps; the time is the number of steps times the measured time per step. $^*$: started from the solution in the line above, whose time is given there (the solution with $\Delta x=0.1\,\lamone$ or, for the last line at $\Ma=20$, the test solution with 128 directions on the same cells); $^\ddagger$: started from an earlier solution on the same velocity grid, whose time is not included; $^\dagger$: iteration stopped at its limit; $^\S$: 128 directions, where all other FSM and DGFS solutions have 288. At infinite Mach number the first 450 iterations were made with 288 directions, at 44~s each, and the next 721 with 128 directions, at 22~s each (line marked $\S$); the solution used was continued from it with 288 directions for 207 iterations at 48~s each (next line). For the spectral solvers the hours are the total time of the iterations recorded in the log. The FSM computation in the last line was restarted from a saved state after a failure of the job, and its 3.4~hours include about 0.6~hours of iterations repeated after the restart.}
\label{tab:cost}
\small
\begin{tabular}{lrlrrrr}
\toprule
method & $\Ma$ & nodes & points & steps & s per step & hours \\
\midrule
FSM & 3 & $64^3$ & 384 & 79 & 22 & 0.5 \\
 & 5 & $64^3$ & 177 & 88 & 17 & 0.4$^\ddagger$ \\
 & 5 & $64^3$ & 292 & 76 & 28 & 0.6$^\ddagger$ \\
 & 8 & $80^3$ & 177 & 100 & 35 & 1.0$^\ddagger$ \\
 & 8 & $80^3$ & 292 & 114 & 58 & 1.8$^\ddagger$ \\
 & 10 & $80^3$ & 177 & 337 & 35 & 3.3 \\
 & 10 & $80^3$ & 292 & 59 & 59 & 1.0$^{*}$ \\
 & 15 & $80^3$ & 177 & 344 & 35 & 3.4 \\
 & 15 & $80^3$ & 292 & 54 & 59 & 0.9$^{*}$ \\
 & 20 & $80^3$ & 177 & 450 & 35 & 4.4$^\dagger$ \\
 & 20 & $80^3$ & 292 & 184 & 28 & 1.4$^{*\S}$ \\
 & 20 & $80^3$ & 292 & 202 & 58 & 3.3$^{*}$ \\
 & 30 & $80^3$ & 177 & 450 & 35 & 4.4$^\dagger$ \\
 & 50 & $80^3$ & 177 & 393 & 35 & 3.9 \\
 & $\infty$ & $96^3$ & 177 & 1171 & 44, 22 & 9.9$^\S$ \\
 & $\infty$ & $96^3$ & 177 & 207 & 48 & 3.4$^{*}$ \\
\addlinespace
DGFS & 3 & $64^3$ & 459 & 819 & 44 & 9.6 \\
 & 5 & $64^3$ & 459 & 742 & 42 & 8.6 \\
 & 8 & $80^3$ & 459 & 354 & 91 & 9.0 \\
 & 10 & $80^3$ & 459 & 827 & 91 & 20.9 \\
 & 15 & $80^3$ & 459 & 860 & 91 & 21.8 \\
 & 20 & $80^3$ & 459 & 1200 & 94 & 31.4$^\dagger$ \\
\addlinespace
projection & 3 & $8.7\times10^4$ & 240 & 7059 & 1.0 & 2.0 \\
 & 5 & $1.2\times10^5$ & 260 & 7350 & 1.7 & 3.4 \\
 & 8 & $4.3\times10^5$ & 260 & 9129 & 4.3 & 10.8 \\
 & 10 & $2.8\times10^5$ & 260 & 9870 & 1.9 & 5.1 \\
 & 15 & $9.3\times10^5$ & 220 & 10551 & 6.8 & 20 \\
 & 20 & $1.0\times10^6$ & 220 & 13976 & 7.7 & 30 \\
 & $\infty$ & $1.0\times10^6$ & 220 & 13519 & 5.3 & 20 \\
\bottomrule
\end{tabular}
\end{table}

Since the same cube of $80^3$ nodes is used from $\Ma=8$ to 50, the time of one iteration of the spectral solvers depends on the grid in $x$ and on the number of directions, and not on the Mach number. One iteration takes $0.09$ to $0.10$~s per cell or solution point with $64^3$ nodes and $0.20$~s with $80^3$ nodes, in FSM and in DGFS alike, since the collision term dominates in both. With 128 directions it takes $0.10$~s with $80^3$ nodes, and without the split $0.06$~s with $64^3$ nodes.

The number of iterations grows with the Mach number. From the same starting field FSM needed 337 and 344 iterations at $\Ma=10$ and 15 and 393 at $\Ma=50$, did not meet the tolerance in 450 iterations at $\Ma=20$ and 30, and needed 1171 in the limit of infinite Mach number with 128 directions, and 207 more with 288. An FSM solution took half an hour at $\Ma=3$, four hours at $\Ma=10$ and 15 for the two grids together, nine hours at $\Ma=20$ for the three computations of Table~\ref{tab:cost}, and 13 hours in the limit; a DGFS solution took 9 to 31 hours. The difference between the two is the number of iterations, 350 to 1200 in DGFS, and the start of the FSM solutions with $\Delta x=0.05\,\lamone$ from those with $0.1\,\lamone$.

The time of the projection method grows with the Mach number, from two to five hours at $\Ma=3$, 5 and 10 to 20 to 30 hours at $\Ma=15$ and 20 on the fine velocity grids. A step costs in proportion to the number of cubature points times the number of cells; the measured rate was $5$ to $7\times10^{8}$ point-cells per second for $N_q\le1.2\times10^5$ stored nodes, $2.6\times10^8$ for $N_q=2.8\times10^5$, $2.4\times10^8$ for $N_q=4.2\times10^5$ and $1.3\times10^8$ for $10^6$ nodes, against $2.3\times10^7$ on sixteen CPU cores. On the coarser velocity grids of Table~\ref{tab:ver:projection:shock} a solution took 2 hours at $\Ma=8$, $6.5$ hours at $\Ma=15$ and $8.6$ hours at $\Ma=20$. The velocity grid is uniform, so the number of nodes grows as $(\sqrt{RT_2}/\Delta v)^3$, and $\Delta v$ cannot grow in proportion to $\Ma$ because the beam must still be represented. The stratified cubature removes the rejection of collisions but not this growth.

The three solvers thus offer different balances of time and accuracy. Up to $\Ma=15$ FSM is the cheapest of the three, its differences from DSMC are among the smallest, and its thickness can be extrapolated in the cell size. DGFS reached differences of the same size at $\Ma=5$ to 20 in several times the time of FSM. The projection method took up to five times the time of FSM at $\Ma=15$ and 20; in return it conserves mass, momentum and energy to rounding error and keeps the distribution function positive, whereas the spectral solvers conserve only through the correction \eqref{eq:fsm:corr} and leave a negative part of up to $2\times10^{-4}$ of the density (Fig.~\ref{fig:defect}b). At $\Ma=20$ its differences from DSMC in the temperatures, the stress, the heat flux and the moments $R$ and $\Delta$ are also smaller than those of FSM, by factors of up to three, while those in the density and in $m$ are slightly larger (Table~\ref{tab:l2}).
\FloatBarrier
\section{Conclusions}
\label{sec:conclusions}

The structure of a shock wave in a hard-sphere gas has been computed from the Boltzmann equation by three deterministic methods and by DSMC, for $\Ma=3$ to 20 and in the limit of infinite Mach number. Because the cold upstream beam and the hot gas behind the shock cannot be resolved on one uniform velocity grid of affordable size, each deterministic method was given a separate treatment of the beam. In the two fast spectral solvers the beam is split off as a Maxwellian multiplied by a polynomial with four coefficients that obey moment equations, and the remainder is represented on a cube of $80^3$ nodes from $\Ma=8$ to 50. In the conservative projection method the cubature of the collision integral is stratified into a ball around the beam and shells about the downstream velocity, with one Korobov lattice for each pair of regions and balance weights that combine the two ends of each collision; at $\Ma=8$ this lowered the part of the collision term that is rejected to keep the solution positive from $30\,\%$, with a uniform lattice of $9\times10^5$ points per step, to below $10^{-7}$. In the limit of infinite Mach number the beam is a delta function in FSM and in the projection method, and the collisions of the remainder with itself are computed with the full collision integral.

For the two spectral solvers at $\Ma=5$ to 15 the relative $L_2$ differences from DSMC are at most $0.03\,\%$ in density, velocity and the two temperatures, $0.11\,\%$ in stress and heat flux and $0.32\,\%$ in the moments $m$, $R$ and $\Delta$. For the projection method at $\Ma=8$ to 20 they are at most $0.11\,\%$, $0.3\,\%$ and $0.5\,\%$. At $\Ma=20$ the FSM and DGFS solutions differ from DSMC by at most $0.08\,\%$, $0.26\,\%$ and $0.50\,\%$ in the same three groups, and in the limit the FSM solution by at most $0.18\,\%$, $0.43\,\%$ and $0.85\,\%$; a test at $\Ma=20$ showed that 128 directions in place of 288 about double the differences in the higher moments. The spectral and the projection methods share neither the representation of the distribution function nor the approximation of the collision integral, and DSMC shares nothing with either, so that their agreement is the main evidence for the accuracy of the profiles. Each deterministic solution was obtained on one GPU in half an hour to 31 hours.

The following results can be used in other work. The tabulated extreme values of $\sigma$, $q$, $m$, $R$ and $\Delta$ and the profiles in the supplementary data files, are reference values for model equations, moment closures and new solvers; the spread between the methods is evidence of their agreement, and an estimate of the uncertainty also needs the resolution tests of Section~\ref{sec:verification}. For $\Ma\ge8$ these moments, scaled with the upstream density and velocity, vary close to linearly in $1/\Ma^2$, so that values at other Mach numbers follow by interpolation between the tabulated ones and those of the limit. The largest longitudinal temperature is fixed by the conservation laws at every Mach number and tests a solver without a reference solution; FSM, DGFS, the projection method and DSMC reproduce it to $0.08\,\%$ or better. In the limit of infinite Mach number the temperature overshoot is $1.27\,\%$ of the downstream temperature with DSMC and $1.305$ and $1.300\,\%$ with FSM and the projection method. The density thickness is $2.19\,\lamone$ with DSMC in the limit; the three methods span $2.19$ to $2.21\,\lamone$, and the deterministic values still carry discretisation errors.

\paragraph{Scope and future work}
DGFS shares the collision operator of FSM, differs from it in the treatment of $x$ alone, and took several times its computing time; at $\Ma=20$ it was stopped at its limit of 1200 iterations. The deterministic solutions of the limit have cells of $0.1\,\lamone$ only. In the projection method the velocity step was not varied at $\Ma=5$ and 10, and the spatial step was not varied at $\Ma=5$ to 20. The split of the spectral solvers is not accurate when the beam overlaps the hot gas: the iteration fails at $\Ma=1.59$, and at $\Ma=3$ the fourth-order moments carry an error of $0.6$ to $0.8\,\%$. Extensions that remain to be examined are other molecular models, gas mixtures, and flows around bodies, where the free-stream beam has one direction in the whole upstream field. The source iteration of the spectral solvers converges slowly at high Mach number; synthetic iterative schemes, which couple the kinetic equation with macroscopic equations and have reduced the number of iterations for steady rarefied flows \cite{SuEtAl2020,ZhuEtAl2021}, were not tried.

\FloatBarrier

\section*{CRediT authorship contribution statement}
\textbf{Ehsan Roohi:} Conceptualization, Methodology, Software, Validation, Formal analysis, Writing -- original draft.

\section*{Declaration of competing interest}
The author declares that he has no known competing financial interests or personal relationships that could have appeared to influence the work reported in this paper.

\section*{Data availability}
The profiles of all moments of the DSMC, FSM, DGFS and projection solutions at every Mach number are provided as supplementary data files, together with the Supplementary Material. The codes of the deterministic solvers will be deposited in a public repository with a DOI on acceptance.

\section*{Declaration of generative AI and AI-assisted technologies in the manuscript preparation process}
During the preparation of this work the author used Claude (Anthropic) for language editing of the manuscript and, as described in Section~\ref{sec:methods}, in the development and testing of the computer codes. After using this tool, the author reviewed and edited the content as needed and takes full responsibility for the content of the published article.

\bibliographystyle{elsarticle-num}
\bibliography{refs}

\clearpage


\section*{Supplementary material}

# Supplementary material for: Cold-beam treatment of strong shock waves in the hard-sphere Boltzmann equation


Ehsan Roohi


Equations, tables, figures and sections of this document are numbered with the prefix S; numbers without the prefix refer to the main paper. Sections S1, S2 and S3 give formulas of FSM, of DGFS and of the projection method, Section S4 details of the DSMC computations, Section S5 the details of the verification and the convergence tables, Section S6 the computing times per iteration, and Section S7 further figures.

## S1 Formulas of the fast spectral method

*Kernel modes.* With the Fourier variable $\boldsymbol{\xi}$, which takes the values $\xi_k = \pi k/L$, $k = -N/2, \ldots, N/2 - 1$, in each direction, the line and plane integrals of (18) are

$$L_{\boldsymbol{e}}[f] = \mathcal{F}^{-1}\left[\Phi_L(\boldsymbol{\xi} \cdot \boldsymbol{e})\, \hat{f}\,\right], \qquad \Phi_L(s) = 2\left[\frac{R_c \sin R_c s}{s} + \frac{\cos R_c s - 1}{s^2}\right], \tag{S1}$$

$$P_{\boldsymbol{e}}[f] = \mathcal{F}^{-1}\left[\Phi_P(|\boldsymbol{\xi}_\perp|)\, \hat{f}\,\right], \qquad \Phi_P(q) = \frac{2\pi R_c\, J_1(R_c q)}{q}, \tag{S2}$$

where $\boldsymbol{\xi}_\perp = \boldsymbol{\xi} - (\boldsymbol{\xi} \cdot \boldsymbol{e})\boldsymbol{e}$, $\Phi_L(0) = R_c^2$ and $\Phi_P(0) = \pi R_c^2$ [1]. The collision frequency is

$$\nu[f] = C_{\mathrm{HS}}\, \mathcal{F}^{-1}\left[K \hat{f}\,\right], \qquad K(\boldsymbol{\xi}) = \sum_{m=1}^{M} w_m\, \Phi_L(\boldsymbol{\xi} \cdot \boldsymbol{e}_m)\, \Phi_P(|\boldsymbol{\xi}_\perp|), \tag{S3}$$

with the weights $w_m = 2\pi w^{\mathrm{GL}}/M_\varphi$ of the directions, $w^{\mathrm{GL}}$ being the Gauss–Legendre weight. The distinct pairs $(v_x, v_\perp^2)$ at which $f$ is stored number $N \times N_\perp$, with $N_\perp = 398$, 603 and 854 for $N = 64$, 80 and 96. The values are copied to the cube before the transforms and read back afterwards. The kernel modes are stored; they take $16MN^2(N/2 + 1)$ bytes in double precision, which is 1.2 GB at $N = 80$.

*Beam–beam coefficients.* The coefficients $C_{jkl}$ of (24) are computed by the method of Section 3.1 on a cube centred on the beam, with support radius 6.5, half-width 14.35 and $96^3$ nodes (step 0.30), and the same directions. Before use, $C_{j00}$ is set to zero because $Q(M_1, M_1) = 0$, the rows that give the mass and momentum of $Q(f_b, f_b)$ are set to zero, and half of $C_{2kl} + C_{3kl}$ is subtracted from each of $C_{2kl}$ and $C_{3kl}$ so that the energy vanishes. The sizes of these three corrections, relative to the largest coefficient, were $1.5 \times 10^{-14}$, $2.5 \times 10^{-9}$ and $6.1 \times 10^{-5}$.

*Frequency and plane integral of the beam.* With $w = |\boldsymbol{w}|$ and

$$I(\boldsymbol{w}) = \int |\boldsymbol{w} - \boldsymbol{w}'| M_1(\boldsymbol{w}')\, \mathrm{d}\boldsymbol{w}' = \sqrt{2/\pi}\, \mathrm{e}^{-w^2/2} + (w + 1/w)\, \mathrm{erf}(w/\sqrt{2}), \tag{S4}$$

the collision frequency of the beam (21) is

$$\nu[f_b] = \frac{1}{\sqrt{2}}\left[p_0 I - p_1 \frac{\partial I}{\partial w_x} + p_2\left(\frac{\partial^2 I}{\partial w_x^2} + I\right) + p_3\left(\frac{\partial^2 I}{\partial w_y^2} + \frac{\partial^2 I}{\partial w_z^2} + 2I\right)\right], \tag{S5}$$

and its plane integral, with $\alpha = \boldsymbol{w} \cdot \boldsymbol{e}$, is

$$\begin{aligned} P_{\boldsymbol{e}}[f_b] = \frac{\mathrm{e}^{-\alpha^2/2}}{\sqrt{2\pi}}\Big[ & p_0 + p_1 \alpha e_x + p_2\left(\alpha^2 e_x^2 + 1 - e_x^2\right) \\ & + p_3\left(\alpha^2(1 - e_x^2) + 1 + e_x^2\right)\Big]. \end{aligned} \tag{S6}$$

*Gain of the beam–remainder collisions.* Near the beam the gain $2Q^+(f_b, g)$ is taken in the form (19) with the line integral of $g$ and the plane integral (S6) of the beam,

$$2Q^+(f_b, g) \simeq 2C_{\mathrm{HS}} \sum_m w_m\, L_{\boldsymbol{e}_m}[g]\, P_{\boldsymbol{e}_m}[f_b]. \tag{S7}$$

Far from the beam this form fails: $P_{\boldsymbol{e}}[f_b](\boldsymbol{v})$ differs from zero only for directions within an angle of order $1/|\boldsymbol{w}|$ of the plane normal to $\boldsymbol{w}$, and a fixed set of directions does not resolve such a band. There the roles are exchanged. A beam molecule of velocity $\boldsymbol{o}$ contributes to the gain at $\boldsymbol{v}$ the integral of $g$ over the plane through $\boldsymbol{v}$ normal to $\boldsymbol{v} - \boldsymbol{o}$, divided by the distance, and the beam is integrated with a Gauss–Hermite rule of $9^3$ points $\boldsymbol{\zeta}_j$ and weights $W_j$:

$$2Q^+(f_b, g)(\boldsymbol{v}) \simeq 2C_{\mathrm{HS}} \sum_{k=0}^{3} p_k \sum_j W_j\, b_k(\boldsymbol{\zeta}_j)\, \frac{\mathcal{R}g(\boldsymbol{n}_j, s_j)}{|\boldsymbol{v} - \boldsymbol{o}_j|}. \tag{S8}$$

Here $\boldsymbol{o}_j = u_1 \boldsymbol{e}_x + \boldsymbol{\zeta}_j$, $\boldsymbol{n}_j$ is the unit vector along $\boldsymbol{v} - \boldsymbol{o}_j$, $\mathcal{R}g(\boldsymbol{n}, s)$ is the integral of $g$ over the plane $(\boldsymbol{v}' - u_2 \boldsymbol{e}_x) \cdot \boldsymbol{n} = s$, and $s_j = (\boldsymbol{v} - u_2 \boldsymbol{e}_x) \cdot \boldsymbol{n}_j$. By the axial symmetry $\mathcal{R}g$ depends on $\boldsymbol{n}$ only through $n_x$, and it is taken from a table in $n_x$ and $s$. A table is used and not a global fit, because ahead of the shock $g$ is a narrow group of fast molecules moving upstream. The two forms are blended with the smooth step $H(t) = t^2(3 - 2t)$ on $0 \le t \le 1$:

$$2Q^+(f_b, g) = (1 - \beta_b) \times (\mathrm{S7}) + \beta_b \times (\mathrm{S8}), \qquad \beta_b = H\!\left(\frac{|\boldsymbol{w}| - 5}{2}\right), \tag{S9}$$

so that (S7) is used within five upstream thermal speeds of the beam and (S8) beyond seven.

*Conservation correction.* At every cell of $x$ the three moments of the discrete source, including the beam source of (23), are

$$D_a = \sum_{\boldsymbol{v}} \Delta v^3\, \psi_a\, (G - \nu g) + \sum_j \Psi_{aj} \Bigl( -\sum_k N_{jk} p_k + \sum_{k,l} C_{jkl} p_k p_l \Bigr), \qquad a = 0, 1, 2, \tag{S10}$$

where $(\psi_0, \psi_1, \psi_2) = (1,\, v_x,\, \frac{1}{2}|\boldsymbol{v}|^2)$, the first sum runs over the nodes of the cube and $\Psi_{aj}$ expresses $\psi_a$ in the $b_j$. The coefficients $a_b$ of the correction (25) solve the $3 \times 3$ system that makes $D_a = 0$ afterwards. The relative conservation defect is $\varepsilon_a = |D_a|/\Lambda_a$, with $\Lambda_a$ the corresponding moment of the loss, $\sum_{\boldsymbol{v}} \Delta v^3 |\psi_a| \nu |g| + |\sum_{j,k} \Psi_{aj} N_{jk} p_k|$; $\varepsilon$ denotes the largest of the three.

*Finite-volume scheme and Anderson mixing.* For $v_x > 0$ the value at the downstream face of cell $i$ is extrapolated from the two upwind cell values,

$$g_{i+1/2} = (1 + \gamma_i)\, g_i - \gamma_i\, g_{i-1}, \qquad \gamma_i = \frac{\Delta x_i}{2\,(x_i - x_{i-1})}, \tag{S11}$$

and the loss is implicit:

$$|v_x|\, \frac{g_{i+1/2} - g_{i-1/2}}{\Delta x_i} = G_i - \nu_i\, g_i. \tag{S12}$$

With $G_i$ and $\nu_i$ given, (S12) is solved for $g_i$ cell by cell in the direction of $v_x$; for $v_x < 0$ the sweep runs from the downstream end. In the first cell $g_{i-1}$ and $x_{i-1}$ are the boundary value and the position of the boundary. If the face value (S11) is negative at a node, that node uses the first-order value $g_{i+1/2} = g_i$ in that cell. The scheme stays in flux form, so the sums of the fluxes of $1$, $v_x$ and $\frac{1}{2}|\boldsymbol{v}|^2$ over the nodes telescope. A negative collision frequency is set to zero. The Anderson mixing starts after 10 plain iterations, uses the inner product weighted by the node weights, and is restarted when the residual grows by more than a factor of 3.

*Table of plane integrals of the remainder.* The function $\mathcal{R}g(\boldsymbol{n}, s)$ of (S8) is tabulated at every cell of $x$ for 48 angles $\beta_i = (i + \frac{1}{2})\pi/48$, with $n_x = \cos\beta$, and for offsets $s$ with step $\Delta v/4$ that cover the ball (179 offsets at $N = 80$). The table entries are values of the plane-integral field (S2) of $g$ for the direction $(\cos\beta_i, \sin\beta_i, 0)$, evaluated on the line through $u_2 \boldsymbol{e}_x$ along that direction by trigonometric interpolation, which is exact for the discrete field. Between table entries $\mathcal{R}g$ is interpolated with cubic Lagrange polynomials in $\beta$ and in $s$. Since the nodes, the Gauss–Hermite points and the table are fixed, (S8) is a fixed matrix for each $k$ applied to the table.

## S2 Details of the DGFS solver

*Local systems.* With $D_{ij} = \ell_j'(z_i)$, $\mathbf{W} = \mathrm{diag}(w_i)$, $\boldsymbol{e}_L = (\ell_j(-1))$ and $\boldsymbol{e}_R = (\ell_j(1))$, the weak form (27) of an element reads

$$\left[\, |v_x|\, \mathbf{B}^{\pm} + \frac{h_e}{2}\, \mathbf{W}\, \mathrm{diag}(\nu_i) \right] \boldsymbol{g} = \frac{h_e}{2}\, \mathbf{W}\, \boldsymbol{G} + |v_x|\, \boldsymbol{e}_{\mathrm{in}}\, g^{\mathrm{up}}, \tag{S13}$$

with $\mathbf{B}^+ = -\mathbf{D}^{\mathrm{T}}\mathbf{W} + \boldsymbol{e}_R \boldsymbol{e}_R^{\mathrm{T}}$, $\boldsymbol{e}_{\mathrm{in}} = \boldsymbol{e}_L$ for $v_x > 0$ and $\mathbf{B}^- = \mathbf{D}^{\mathrm{T}}\mathbf{W} + \boldsymbol{e}_L \boldsymbol{e}_L^{\mathrm{T}}$, $\boldsymbol{e}_{\mathrm{in}} = \boldsymbol{e}_R$ for $v_x < 0$. The matrices $\mathbf{B}^\pm$ do not depend on the element. The Gauss–Legendre rule is exact for the volume term, which is of degree $2p - 1$, and makes the mass matrix diagonal; the source is collocated. In each element (S13) is a $(p+1) \times (p+1)$ system for every velocity node; all velocity nodes of one sign are solved together, and the outflow trace $\sum_j \ell_j(\pm 1) g_j$ is passed to the next element. The implicit loss adds a positive diagonal, which keeps the local systems well conditioned for molecules with small $|v_x|$.

Summing (27) over $i$ removes the volume term, since $\sum_i \ell_i = 1$. The difference of the upwind fluxes at the two faces of an element then equals the quadrature of the source over the element. When the collision source has no mass, momentum or energy at every solution point, which the correction (25) ensures, the fluxes of these three quantities are the same at all faces once the iteration has converged.

*Beam equation.* The beam equation (23) is discretised in the same way, with the four coefficients $\boldsymbol{p}_j$ at each solution point. Writing $\mathbf{A}$ and $\mathbf{N}$ for the matrices of (24) and $\boldsymbol{C}(\boldsymbol{p}, \boldsymbol{p})$ for the vector with components $\sum_{k,l} C_{jkl} p_k p_l$,

$$\sum_j B_{ij}^+ \, \mathbf{A} \, \boldsymbol{p}_j - \ell_i(-1) \, \mathbf{A} \, \boldsymbol{p}^{\mathrm{up}} + \frac{h_e}{2} \, w_i \Big[ \mathbf{N}_i \, \boldsymbol{p}_i - \boldsymbol{C}(\boldsymbol{p}_i, \boldsymbol{p}_i) \Big] = 0. \tag{S14}$$

This is a system of $4(p+1)$ quadratic equations per element. It is solved by Newton iteration with the exact Jacobian, starting from the solution of the upstream element, until the largest correction is below $10^{-14} \max(1, |\boldsymbol{p}|)$. The elements are visited once from upstream to downstream.

*Iteration.* One iteration evaluates $G$, $\nu$ and $\mathbf{N}$ from the current $g$ and $\boldsymbol{p}$ at all solution points, corrects the gain by (25) at every solution point, solves (S13) in the two sweeps and then (S14). The correction is skipped at points where the loss is below $10^{-12}$ of its maximum. The gain and the boundary Maxwellians are set to zero outside the ball of radius $1.05\,S$, and a negative collision frequency is set to zero. No positivity limiter was applied. In the Anderson mixing the norm sums the squares over all solution points, with the velocity quadrature weights for $g$ and unit weights for $\boldsymbol{p}$, and the normal equations are regularised by adding $10^{-12}$ of their diagonal. The limit was set between 600 and 1200 iterations; some computations were continued beyond their first limit, and all computations of Table S6 met the tolerance.

*Elements and moments.* With $h_e = 0.3\,\lambda_1$ in the core the grid has 92 elements on $[-31.6, 20.9]\,\lambda_1$ and with $h_e = 0.15\,\lambda_1$ it has 153 elements on $[-31.6, 20.1]\,\lambda_1$. The moments are computed at each solution point as the sum of the cube quadrature of $g$ and the Gauss–Hermite quadrature of the beam. In each element the nodal values of $\rho$ define a polynomial of degree $p$, $\rho(x) = \sum_j \rho_j \, \ell_j(z)$, with derivative $(2/h_e) \sum_j \rho_j \, \ell_j'(z)$. Both are evaluated at twelve equally spaced points per element, the end points included. The position of $\hat{n} = 1/2$ is found by linear interpolation between these points, and the thickness is taken with the maximum of the derivative over them.

## S3 Formulas of the projection method

*Korobov lattice.* The cubature points in the eight variables $(\boldsymbol{v}_\alpha, \boldsymbol{v}_\beta, b^2, \varphi)$ are [2]

$$\boldsymbol{y}_k = \left( \left\{ \frac{k z_1}{N_K} \right\}, \ldots, \left\{ \frac{k z_8}{N_K} \right\} \right), \qquad z_j = a_K^{j-1} \bmod N_K, \qquad k = 0, \ldots, N_K - 1, \tag{S15}$$

where the braces denote the fractional part and $N_K$ is a prime. We used $N_K = 100\,003$ with $a_K = 89\,491$, the best of 300 random candidates by Korobov's criterion; a second lattice with $N_K = 10\,007$ and $a_K = 8213$ serves the small sets of the stratified cubature. As in [3], a larger cubature is a superposition of copies of the base lattice, each displaced periodically by its own random vector, and new displacements are drawn at every time step [4]. The first three coordinates are mapped to the integer coordinates of $\boldsymbol{v}_\alpha$ in the bounding box of the stored nodes, the next three to those of $\boldsymbol{v}_\beta$ in the bounding box of $\Omega$, the seventh is $b^2$ and the eighth is $\varphi/2\pi$.

*Projection weights.* The second pair of nodes is $\boldsymbol{v}_{\lambda+s} = \boldsymbol{v}_\lambda + \Delta v \, \boldsymbol{s}$ and $\boldsymbol{v}_{\mu-s} = \boldsymbol{v}_\mu - \Delta v \, \boldsymbol{s}$, where $\boldsymbol{s}$ has components 0 or $\pm 1$ and points to one of the other seven vertices of the cube of nodes that contains $\boldsymbol{v}_\alpha'$. With

$$E_0 = |\boldsymbol{v}_\alpha|^2 + |\boldsymbol{v}_\beta|^2, \qquad E_1 = |\boldsymbol{v}_\lambda|^2 + |\boldsymbol{v}_\mu|^2, \qquad E_2 = |\boldsymbol{v}_{\lambda+s}|^2 + |\boldsymbol{v}_{\mu-s}|^2, \tag{S16}$$

the shift $\boldsymbol{s}$ is chosen among those for which $E_0$ lies strictly between $E_1$ and $E_2$, that is, for which one pair of nodes lies inside the energy sphere $|\boldsymbol{v}|^2 + |\boldsymbol{v}_*|^2 = E_0$ of the collision and the other outside it, as the one with the smallest $|E_2 - E_0|$, and

$$r = \frac{E_0 - E_1}{E_2 - E_1}, \qquad 0 \le r < 1. \tag{S17}$$

Mass is conserved because the weights $1 - r$ and $r$ add up to one, momentum because of the symmetric position of the nodes, and energy by (S17). In units of $\Delta v^2$ the energies are sums of squares of half-integers, so the comparison of energies is free of rounding error; if $E_1 = E_0$ then $r = 0$.

*Contributions and their symmetric form.* In the collision step the cubature points are applied in sequence. With $\Omega_n$ of (31), point $n$ changes the six nodes by

$$
\begin{aligned}
f_\alpha, f_\beta &\leftarrow f - \Delta t\, B\, \Omega_n, \\
f_\lambda, f_\mu &\leftarrow f + (1 - r)\, \Delta t\, B\, \Omega_n, \\
f_{\lambda+s}, f_{\mu-s} &\leftarrow f + r\, \Delta t\, B\, \Omega_n.
\end{aligned}
\tag{S18}
$$

With $D_0 = f_\alpha f_\beta v_r$, $D_1 = f_\lambda f_\mu v_r$, $D_2 = f_{\lambda+s} f_{\mu-s} v_r$ and

$$
r^* = \frac{r D_1}{r D_1 + (1 - r) D_2}, \tag{S19}
$$

the symmetric form of the contribution reads [4, 5]

$$
\begin{aligned}
f_\alpha, f_\beta &\leftarrow f + \Delta t\, B \left[ (1 - r^*) D_1 + r^* D_2 - D_0 \right], \\
f_\lambda, f_\mu &\leftarrow f + \Delta t\, B \left[ (1 - r) D_0 - (1 - r^*) D_1 \right], \\
f_{\lambda+s}, f_{\mu-s} &\leftarrow f + \Delta t\, B \left[ r D_0 - r^* D_2 \right].
\end{aligned}
\tag{S20}
$$

Here every node loses in proportion to its own value. The formulas are conservative, but a Maxwellian is stationary only to $O(\Delta v)$. Tcheremissine [4] gives $5 \times 10^{-5}$ as the admissible fraction of rejected points.

*Transport scheme.* For $v_x > 0$ the transport over half a time step is

$$
\begin{aligned}
&f_j \leftarrow f_j - Co \left( F_{j+1/2} - F_{j-1/2} \right), \qquad Co = \frac{v_x \Delta t}{2 \Delta x}, \\
&F_{j+1/2} = f_j + \tfrac{1}{2} (1 - Co)\, \mathcal{L}\left( f_j - f_{j-1}, f_{j+1} - f_j \right),
\end{aligned}
\tag{S21}
$$

with the mirror image for $v_x < 0$ and the van Leer limiter [6], $\mathcal{L}(a, b) = 2ab/(a + b)$ for $ab > 0$ and zero otherwise.

*Implementation on a GPU.* The method has been implemented on GPUs before [7]; the arrangement of the present code is given here so that the computations can be repeated, and it is not claimed as new. The distribution function is a double-precision array of $N_q \times N_x$ values, node first and cell second. The table of a time step consists of one-dimensional arrays of length $N_c$ with the six node indices, $r$ and the weight of each point, in random order. Because the table is the same in all cells, one point reads and writes six whole rows of the array. The sequential application of the contributions [5] is not parallel. The points are therefore taken in groups of $N_{\mathrm{ch}}$ points with $N_{\mathrm{ch}} N_x \approx 10^7$: inside a group all $\Omega_n$ are computed from the same $f$, as exponentials of sums of $\ln f$, and are added with accumulation of repeated indices; $f$ is updated between groups. One point per group is the sequential scheme and a single group is an explicit Euler step; conservation is exact for any $N_{\mathrm{ch}}$. Positivity is tested after each group. In a cell with a negative node the points that contribute negatively to that node are recalculated by (S20) and, if the node is still negative, rejected.

## S4 Details of the DSMC computations

*Collisions and boundaries.* With $N_{\mathrm{cell}}$ simulated molecules in a collision cell, the number of candidate pairs in one time step is

$$
N_{\mathrm{cand}} = \frac{N_{\mathrm{cell}} (N_{\mathrm{cell}} - 1)}{2} \, \frac{\sigma_T\, v_{r,\max}\, \Delta t}{N_\lambda\, \Delta x}, \qquad \sigma_T = \frac{1}{\sqrt{2}}, \tag{S22}
$$

rounded to an integer at random so that its mean is preserved; $\sigma_T$ is the total cross-section $\pi d^2$ in the units of the main paper. Both partners of a candidate pair are drawn at random from the same cell, and the pair collides with probability $v_r / v_{r,\max}$. The bound $v_{r,\max} = 12 \sqrt{R T_2}$ is fixed; no pair exceeded it. The number of molecules that enter through a boundary in one time step is drawn from a Poisson distribution whose mean is the one-sided number flux of the corresponding Maxwellian multiplied by $N_\lambda \Delta t$. The normal velocity of an entering molecule is drawn from the Maxwellian weighted with $|v_x|$, by rejection, and the molecule is placed at a distance $|v_x| \Delta t\, \mathcal{U}$ inside the boundary, with $\mathcal{U}$ uniform in $(0, 1)$. At the start the left half of the domain is filled with the upstream equilibrium gas and the right half with the downstream one.

*Position of the shock.* The gain $k_s = 5\, \Delta t$ of the frame shift corresponds to a relaxation time of 0.2 time units. The constant $x_a$ was 0 at $Ma = 3$ and between $-0.046$ and $-0.05$ at the higher Mach numbers; at $Ma = 10$ the density midpoint of the time average then lay at $x = 0.004$, and $x_s$ fluctuates by 0.005 (root mean square) within an interval of two time units. The root mean square of the shifts of the interval averages is 0.009 at $Ma = 10$.

*Sampling.* In each sampling bin, which contains eight collision cells, the nine sums of 1, $v_x$, $v_x^2$, $v_x^3$, $v_x^4$, $v_\perp^2$, $v_x v_\perp^2$, $v_x^2 v_\perp^2$ and $v_\perp^4$ over the molecules are accumulated, where $v_\perp^2 = v_y^2 + v_z^2$. All moments follow from the averages of these sums. If the moments are sampled only after the collision step, the peak of $\sigma$ is lower by 1.1 to 1.3 %, that of $m$ by 1.4 to 1.5 %, that of $R$ by 1.2 to 1.4 %, those of $q$ and $\Delta$ by 0.6 to 0.7 % and that of $T_{xx}$ by 0.3 to 0.4 %, at all Mach numbers from 3 to 20, and the momentum flux deviates by up to $2 \times 10^{-3}$.

*Parameters and errors.* Table S1 lists the parameters and Table S2 the median standard error of each profile. The same cells and the same domain serve at all Mach numbers, and only the time step decreases in proportion to $T_2^{-1/2}$. For $Ma = 10$ to 20 the number of time steps per ensemble was kept at $2 \times 10^5$, so that each computation covers the same number of downstream collision times. At $Ma = 50$ and 100 an ensemble has $4 \times 10^5$ and $8 \times 10^5$ time steps and covers 160 time units, of which the first 40 are discarded. In the test with halved cell width and time step at $Ma = 10$ the rise $T_{xx} - 1$ far upstream, at $x = -5.25$, $-5.85$ and $-6.45$, changed by $-0.6$, $-0.6$ and $-1.1$ % of its value, which is two to three standard errors. In the corresponding test at $Ma = 5$ the differences are at most $8 \times 10^{-4}$ of the scale in $\rho$, $u$, $T$, $T_{xx}$, $\sigma$ and $q$ and at most $1.6 \times 10^{-3}$ in $m$, $R$ and $\Delta$, and the thickness changes by $-0.09 \pm 0.06$ %.

Table S1: Parameters of the DSMC computations at finite Mach number. The domain begins at $x = -30$ and ends at $x_R$, and $N_\lambda = 16\,000$. The sampling time is that of one ensemble, in units of $\lambda_1/\sqrt{RT_1}$, after the initial transient has been discarded (about 60 time units for the six computations at $Ma = 3$ to 20, 40 otherwise). The core-hours are the sum over all ensembles. The last two lines are the test with halved cell width and time step and the computation that sampled the distribution function at positions $0.1\,\lambda_1$ apart.

| $Ma$ | $x_R$ | $\Delta x$ | $\Delta t$ | ensembles | sampling time | core-hours |
|---:|---:|---:|---:|---:|---:|---:|
| 3 | 25 | 0.00625 | 0.0060 | 48 | 390 | 47 |
| 5 | 20 | 0.00625 | 0.0040 | 48 | 340 | 64 |
| 8 | 20 | 0.00625 | 0.0025 | 48 | 340 | 104 |
| 10 | 20 | 0.00625 | 0.0020 | 48 | 340 | 131 |
| 15 | 20 | 0.00625 | 0.0013 | 48 | 197.6 | 146 |
| 20 | 20 | 0.00625 | 0.0010 | 48 | 140 | 109 |
| 50 | 20 | 0.00625 | 0.0004 | 24 | 120 | 167 |
| 100 | 20 | 0.00625 | 0.0002 | 24 | 120 | 313 |
| 10 | 20 | 0.003125 | 0.0010 | 24 | 360 | 92 |
| 10 | 20 | 0.00625 | 0.0020 | 45 | 360 | 101 |

Table S2: Median standard error of the DSMC profiles in units of $10^{-4}$ of the scale of each quantity: the jump across the shock for $\rho$ and $T$, the largest magnitude of the profile for $\sigma$, $q$, $m$, $R$ and $\Delta$.

| $Ma$ | $\rho$ | $T$ | $\sigma$ | $q$ | $m$ | $R$ | $\Delta$ |
|---:|---:|---:|---:|---:|---:|---:|---:|
| 3 | 0.44 | 0.49 | 1.4 | 1.3 | 6.7 | 2.8 | 2.5 |
| 5 | 0.32 | 0.32 | 0.96 | 0.76 | 3.8 | 1.5 | 1.3 |
| 8 | 0.24 | 0.22 | 0.73 | 0.52 | 2.6 | 1.0 | 0.92 |
| 10 | 0.21 | 0.20 | 0.65 | 0.46 | 2.2 | 0.89 | 0.81 |
| 15 | 0.21 | 0.20 | 0.65 | 0.47 | 2.3 | 0.90 | 0.82 |
| 20 | 0.21 | 0.20 | 0.66 | 0.47 | 2.4 | 0.92 | 0.82 |
| 50 | 0.21 | 0.18 | 0.62 | 0.44 | 2.0 | 0.80 | 0.75 |
| 100 | 0.15 | 0.13 | 0.44 | 0.31 | 1.5 | 0.59 | 0.53 |

*Published solutions.* Ohwada [8] tabulated $\rho$, $u$ and $T$ of his hard-sphere solution at $Ma = 3$ to three decimals at 25 points. His length unit is $(\sqrt{\pi}/2)\lambda_1$ and his velocity unit $\sqrt{2RT_1}$, and the origin of his table is not the point $\hat{n} = 1/2$; the shift was determined from his tabulated density. The DSMC profiles at $Ma = 3$ differ from the table by at most 0.0012 in $\rho$, 0.0007 in $u$ and 0.0015 in $T$, in the units of the main paper. These are $6 \times 10^{-4}$, $3 \times 10^{-4}$ and $6 \times 10^{-4}$ of the jumps and are close to the rounding of the table, which is 0.0005 for $\rho$ and $T$ and 0.0007 for $u$. Dodulad and Tcheremissine [9] tabulated $\rho$, $T$ and $T_{xx}$ at 37 points for $Ma = 3$ and $Ma = 8$, with $x = 0$ at $\hat{n} = 1/2$ and lengths in $\lambda_1$. At $Ma = 3$ the largest differences between DSMC and their table are 0.003 in $\rho$, 0.006 in $T$ and 0.014 in $T_{xx}$; at $Ma = 8$ they are 0.002, 0.046 and 0.092. Divided by the downstream values, the root-mean-square differences lie between $2 \times 10^{-4}$ and $1.5 \times 10^{-3}$, and the largest difference is 0.4 % (in $T_{xx}$ at both Mach numbers).

## S5 Verification details and convergence tables

*FSM.* Table S3 gives the density thickness for two cell sizes and its Richardson extrapolation, Table S4 the changes under refinement of the velocity cube and of the directions, and Table S5 the dependence on the cube in the limit of infinite Mach number. With cells of 0.15, 0.10 and $0.05\,\lambda_1$ the density thickness $\delta_\rho/\lambda_1$ was 2.4349, 2.4071 and 2.3908 at $Ma = 5$ and 2.3090, 2.2832 and 2.2691 at $Ma = 8$. The ratios of successive differences are 1.71 and 1.84; second order gives $(0.15^2 - 0.10^2)/(0.10^2 - 0.05^2) = 1.67$. From $\Delta x = 0.10$ to $0.05\,\lambda_1$ the largest temperature changes by less than 0.01 %, the minimum of $q$ by 0.08 % at $Ma = 8$ and 0.12 % at $Ma = 15$, and the maximum of $\sigma$ by 0.04 and 0.07 %. Above $Ma = 8$ the directions were varied in one test, at $Ma = 20$ with $\Delta x = 0.05\,\lambda_1$ (Section 4.1 of the main text). With the central differences of the solver the thickness is 2.2019 with 128 directions and 2.2055 with 288; from 128 to 288 directions the largest temperature rose by 0.05 %, the magnitude of the minimum of $q$ rose by 0.07 % and the maximum of $\sigma$ fell by 0.11 %. At this Mach number the solution with $\Delta x = 0.10\,\lambda_1$ and 288 directions, stopped at 450 iterations, has a thickness of 2.2217, a temperature overshoot of 1.184 % and a largest stress of $0.15388\,\rho_1 u_1^2$; the solution with $\Delta x = 0.05\,\lambda_1$ and 288 directions has 2.2055, 1.187 % and $0.15400\,\rho_1 u_1^2$, so that the thickness fell by 0.7 % and the largest stress changed by 0.08 %, as at the lower Mach numbers. The computations at finite Mach number and the one with the delta-function beam treat the beam differently: a Maxwellian times a polynomial with a tabulated beam–beam term in the first case, a single velocity without that term in the second. With $N = 80$, $\Delta x = 0.10\,\lambda_1$ and 288 directions the thickness is 2.2217, 2.2140 and 2.2096 at $Ma = 20$, 30 and 50 and 2.2072 in the limit. The differences from the limit, multiplied by $Ma^2$, are 5.8, 6.1 and 6.2. In the limit the thickness changes by 1.1 % and then by 0.08 % when the cube is refined from $N = 64$ to 80 and 96, but the peaks do not converge monotonically and $\varepsilon$ does not fall from $N = 80$ to 96. At the upstream end of the domain the solution has returned to the upstream state: the temperature at $x = -18\,\lambda_1$ differed from $T_1$ by less than $4 \times 10^{-6}$ for $Ma = 5$ to 15. At the last cell downstream $\rho/\rho_2 - 1$ is $1.7 \times 10^{-5}$ at $Ma = 5$ and below $10^{-6}$ at $Ma = 15$.

The solutions of Table 1 of the main text were started as follows. Those with $\Delta x = 0.05\,\lambda_1$ at $Ma = 10$ and 15 were started from the solution with $\Delta x = 0.1\,\lambda_1$ at the same Mach number, and those at $Ma = 5$ and 8 from an earlier solution on the same velocity cube. At $Ma = 20$ the solution with $\Delta x = 0.1\,\lambda_1$ and 288 directions was stopped at 450 iterations; the test solution with $\Delta x = 0.05\,\lambda_1$ and 128 directions was started from it and converged in 184 iterations with a mixing depth of 6. The solution with $\Delta x = 0.05\,\lambda_1$ and 288 directions was started from this test solution and converged in 202 iterations with a mixing depth of 15, with a last change of $8 \times 10^{-8}$ and a flux error of $1.1 \times 10^{-5}$, at 58 s per iteration on the NVIDIA RTX 2080 Ti GPU. In the limit of infinite Mach number the three computations of the test of the cube used 288 directions and were stopped after 450 iterations. From $N = 80$ to 96 the thickness changed by 0.1 %, the peaks of $q$ and $\sigma$ by 0.3 % and the temperature overshoot by 0.05 percentage points (Table S5). The computation with $N = 96$ was then continued with 128 directions and converged after 1171 iterations in all, with a flux error of $2.4 \times 10^{-5}$; the continuation changed the thickness by 0.2 %, the peaks of $\sigma$ and $q$ by 0.2 and 0.15 % and the overshoot by 0.06 percentage points. This solution with 128 directions was in turn continued with 288 directions and converged after 207 further iterations, at 48 s each, with a last change of $2 \times 10^{-9}$ and a flux error of $9.8 \times 10^{-6}$; it is the solution used in the main text, and it returns to the thickness, peaks and overshoot of the stopped computation with 288 directions (last two lines of Table S5). The conservation defect $\varepsilon$ is 1 to $2 \times 10^{-5}$ for $Ma = 3$ to 8, $1.3 \times 10^{-3}$ at $Ma = 15$ and 3 to $6 \times 10^{-3}$ at $Ma = 20$ to 50, while the thermal width of the beam falls from 0.6 to 0.1 of a velocity step of the cube of $80^3$ nodes.

Table S3: FSM: density thickness $\delta_\rho/\lambda_1$ for two cell sizes, evaluated with central differences of the cell values, and its Richardson extrapolation for a second-order scheme. The last column is the DSMC value of the main text.

| $Ma$ | $N$ | $\Delta x = 0.10\,\lambda_1$ | $\Delta x = 0.05\,\lambda_1$ | extrapolated | DSMC |
| ---: | ---: | ---: | ---: | ---: | ---: |
| 3 | 64 | 2.8248 | 2.8109 | 2.8063 | 2.8045 |
| 5 | 64 | 2.4071 | 2.3908 | 2.3854 | 2.3856 |
| 8 | 80 | 2.2832 | 2.2691 | 2.2644 | 2.2643 |
| 10 | 80 | 2.2570 | 2.2420 | 2.2370 | 2.2360 |
| 15 | 80 | 2.2316 | 2.2157 | 2.2104 | 2.2112 |

*DGFS.* Table S6 lists all computations and Table S7 the differences from the solution with $p = 2$ and $h_e = 0.15\,\lambda_1$ at the same Mach number, as relative $L_2$ norms over $|x| \le 15\,\lambda_1$ after alignment at $\hat{n} = 1/2$. The comparison with the time-dependent solver of [10] at $Ma = 1.59$ was made for helium, as hard spheres of diameter $2.17 \times 10^{-10}$ m, with an upstream temperature of 223 K, a domain of 30 mm ($18.1\,\lambda_1$), eight elements of degree 2 and $32^3$ velocity nodes. With the same boundary states the profiles of $\rho$, $u$ and $T$ differed by 0.5 % of the jump with 8 elements and by 0.2 to 0.3 % with 60 elements of $0.3\,\lambda_1$. In this comparison the relative $L_2$ differences of $\rho$, $u$, $T$ and $q$ were 0.51, 0.50, 0.47 and 2.5 % with eight elements and $32^3$ velocity nodes, 0.35, 0.40, 0.45 and 1.4 % with $48^3$ nodes, and 0.18, 0.23, 0.28 and 1.2 % with 60 elements of $0.3\,\lambda_1$. The negative

Table S4: FSM: change of the thickness and of the peak values in per cent when the velocity cube or the number of directions is refined, at $\Delta x = 0.10\,\lambda_1$. For $q_{\min}$ the change of the magnitude is given. The last two columns give $\varepsilon$ before and after the refinement.

| $Ma$ | refinement | $\delta_\rho$ | $T_{\max}$ | $q_{\min}$ | $\sigma_{\max}$ | $\varepsilon$ before | $\varepsilon$ after |
|---|---|---|---|---|---|---|---|
| 3 | $N = 64 \to 80$ | $+0.03$ | $< 0.01$ | $< 0.01$ | $< 0.01$ | | |
| 8 | $N = 80 \to 96$ | $-0.01$ | $< 0.004$ | $< 0.004$ | $< 0.004$ | $2.1 \times 10^{-5}$ | $9.7 \times 10^{-6}$ |
| 15 | $N = 80 \to 96$ | $-0.03$ | $+0.01$ | 0.09 | $-0.11$ | $1.3 \times 10^{-3}$ | $7.3 \times 10^{-4}$ |
| 3 | $12 \times 24 \to 16 \times 32$ | $< 0.01$ | $< 0.01$ | $< 0.01$ | $< 0.01$ | | |
| 8 | $12 \times 24 \to 16 \times 32$ | $-0.06$ | $-0.01$ | 0.04 | 0.05 | $2.1 \times 10^{-5}$ | $3.9 \times 10^{-5}$ |

Table S5: FSM in the limit of infinite Mach number, $\Delta x = 0.10\,\lambda_1$: dependence on the number of nodes $N$ of the velocity cube and on the number of directions $M$. The three computations with $M = 288$ were stopped at 450 iterations (dagger), with a last change of $6 \times 10^{-7}$. The line with $M = 128$ was continued from the one above it; the last line is the converged solution used in the main paper, continued from the $M = 128$ solution with $M = 288$ for 207 iterations. The thickness is evaluated with central differences of the cell values.

| $N$ | $M$ | $\delta_\rho/\lambda_1$ | $100\,(T_{\max}/T_2 - 1)$ | $q_{\min}/(\rho_1 u_1^3)$ | $\sigma_{\max}/(\rho_1 u_1^2)$ | $\varepsilon$ |
|---|---|---|---|---|---|---|
| 64 | $288^\dagger$ | 2.1827 | 1.29 | $-0.14925$ | 0.15445 | $1.8 \times 10^{-2}$ |
| 80 | $288^\dagger$ | 2.2072 | 1.26 | $-0.14892$ | 0.15485 | $7.0 \times 10^{-3}$ |
| 96 | $288^\dagger$ | 2.2054 | 1.30 | $-0.14929$ | 0.15438 | $6.7 \times 10^{-3}$ |
| 96 | 128 | 2.2005 | 1.24 | $-0.14906$ | 0.15470 | $6.5 \times 10^{-3}$ |
| 96 | 288 | 2.2054 | 1.30 | $-0.14929$ | 0.15438 | $6.7 \times 10^{-3}$ |

part of $g$ was $1.9 \times 10^{-4}$ with $32^3$ nodes and $10^{-8}$ with $48^3$. The reference solution has 21 distinct points across the domain, which is too few to define a thickness. At this Mach number, where the iteration converged fully, a flux error of $1.3 \times 10^{-4}$ ($32^3$ nodes) and $2.4 \times 10^{-5}$ ($48^3$ nodes) remained; this floor is set by the velocity cube.

When the element was halved at $p = 2$, the jump of $\rho$ across element faces, relative to $\rho_2 - \rho_1$, fell by a factor of 7.2 to 7.3, from $1.4$–$2.7 \times 10^{-4}$ to $1.9$–$3.7 \times 10^{-5}$; a third-order scheme gives a factor of 8. Degree 3 on the coarse elements gave a thickness 0.15 % ($Ma = 3$) and 0.17 % ($Ma = 8$) above that of degree 2 on the fine elements.

The velocity cube was refined in two tests at $p = 2$, $h_e = 0.3\,\lambda_1$. At $Ma = 3$, from $64^3$ to $80^3$ nodes, the profiles of $\rho$, $u$, $T$ and $T_{xx}$ changed by 0.02 % or less, $q$ and $\sigma$ by 0.03 %, $m$, $R$ and $\Delta$ by 0.06 to 0.08 % and the thickness by 0.12 %. The solution with $80^3$ nodes has a flux error of $1.3 \times 10^{-4}$, so that these differences include its iteration error and are upper bounds for the effect of the cube. At $Ma = 8$ the cube was refined from $80^3$ to $96^3$ nodes on the same 92 elements. The computation with $96^3$ nodes converged in 501 iterations, at 121 s per iteration on an NVIDIA Quadro RTX 8000 GPU. The profiles of $\rho$, $u$, $T$ and $T_{xx}$ changed by less than 0.01 %, $q$ and $\sigma$ by 0.01 to 0.02 % and $m$, $R$ and $\Delta$ by 0.03 to 0.05 %. The thickness changed from 2.2323 to $2.2325\,\lambda_1$, that is by 0.01 %, and the peak values of $T$, $q$ and $\sigma$ by at most 0.02 %; the conservation defect fell from $2.1 \times 10^{-5}$ to $9.7 \times 10^{-6}$.

With the split the correction coefficients stayed below $3.4 \times 10^{-4}$, and the negative part of $g$ was at most $1.7 \times 10^{-6}$ at $Ma = 3$ and 5, $3.1 \times 10^{-5}$ at $Ma = 8$ and $6.6 \times 10^{-5}$ at $Ma = 10$. The slow convergence of the iteration is seen in the position of the shock: at $Ma = 3$ the point $\hat{n} = 1/2$ moved by $0.013\,\lambda_1$ between iterations 100 and 800. In all computations the flux error was 16 to 130 times the norm of the last update of $g$ and fell with it. The test on the change of $\rho$, $u$ and $T$ can be met while the flux error is still 2.5 to $3.9 \times 10^{-4}$, as in two computations on the coarse elements, and the flux error is therefore given for every solution. In the test of the split at $Ma = 3$ ($p = 2$, $h_e = 0.3\,\lambda_1$) the solutions with and without the split differed by 0.02 % in $\rho$, 0.05 % in $T$, 0.18 % in $q$ and 0.17 % in the thickness. The computations with $p = 2$ and 3 on the coarse elements at $Ma = 3$ needed more than 1000 iterations and reached flux errors of $2.2 \times 10^{-5}$ and $9 \times 10^{-6}$.

*Projection method.* Table S8 gives the tests of the collision operator on a homogeneous gas, on a sphere of radius 6.5 with a cubature of 100 copies of the base lattice. The decay rates of the stress and of the heat flux of a small thirteen-moment perturbation are compared with the first Chapman–Enskog approximation, $p/\mu$ and $\frac{2}{3}p/\mu$ with the pressure $p$ and the viscosity $\mu$; the statistical error of the heat-flux rate is 0.4 to 0.5 %. With the relative speed replaced by a constant, the exact solution of Bobylev and of Krook and Wu [11, 12] was reproduced: the relaxed part of the fourth moment at $t = 2$ was 0.974, 0.984 and 0.990 of the exact one. The collisions with $v_r$ of the order of $\Delta v$, which the two-pair projection cannot represent, carry 5.2, 2.5 and 1.4 % of the collision rate. No contribution was rejected in these tests. The exact collision frequency of the Maxwellian, $4/\sqrt{2\pi}$, fixes the constant $B$ of (32) and the unit of length.

Table S6: DGFS computations. Points: number of solution points in $x$. All iterations met the tolerance of $10^{-7}$. The first line is without the split.

| $Ma$ | $N$ | $p$ | $h_e/\lambda_1$ | points | $\delta_\rho/\lambda_1$ | iterations | flux error |
|---|---|---|---|---|---|---|---|
| 3 | 64 | 2 | 0.30 | 276 | 2.7940 | 147 | $7.0 \times 10^{-5}$ |
| 3 | 64 | 1 | 0.30 | 184 | 2.8205 | 1136 | $1.5 \times 10^{-5}$ |
| 3 | 64 | 2 | 0.30 | 276 | 2.7988 | 1032 | $2.2 \times 10^{-5}$ |
| 3 | 64 | 3 | 0.30 | 368 | 2.8099 | 1123 | $9.2 \times 10^{-6}$ |
| 3 | 80 | 2 | 0.30 | 276 | 2.8021 | 620 | $1.3 \times 10^{-4}$ |
| 3 | 64 | 2 | 0.15 | 459 | 2.8058 | 819 | $1.1 \times 10^{-5}$ |
| 5 | 64 | 2 | 0.30 | 276 | 2.3526 | 172 | $2.5 \times 10^{-4}$ |
| 5 | 64 | 2 | 0.15 | 459 | 2.3775 | 742 | $1.9 \times 10^{-5}$ |
| 8 | 80 | 2 | 0.30 | 276 | 2.2323 | 474 | $2.3 \times 10^{-6}$ |
| 8 | 80 | 3 | 0.30 | 368 | 2.2632 | 141 | $3.9 \times 10^{-4}$ |
| 8 | 80 | 2 | 0.15 | 459 | 2.2594 | 354 | $8.0 \times 10^{-5}$ |
| 8 | 96 | 2 | 0.30 | 276 | 2.2325 | 501 | $5.2 \times 10^{-5}$ |
| 10 | 80 | 2 | 0.30 | 276 | 2.2072 | 734 | $1.4 \times 10^{-5}$ |
| 10 | 80 | 2 | 0.15 | 459 | 2.2341 | 827 | $3.0 \times 10^{-5}$ |

Table S7: DGFS: differences from the solution with $p = 2$, $h_e = 0.15\,\lambda_1$ at the same Mach number and the same velocity cube: relative $L_2$ difference of the profiles in per cent, and relative difference of the thickness in per cent.

| $Ma$ | $p$ | $h_e/\lambda_1$ | $\rho$ | $T$ | $T_{xx}$ | $q$ | $\sigma$ | $m$ | $R$ | $\Delta$ | $\delta_\rho$ |
|---|---|---|---|---|---|---|---|---|---|---|---|
| 3 | 1 | 0.30 | 0.029 | 0.026 | 0.063 | 0.21 | 0.28 | 0.60 | 0.52 | 0.35 | +0.52 |
| 3 | 2 | 0.30 | 0.011 | 0.011 | 0.020 | 0.072 | 0.074 | 0.19 | 0.19 | 0.13 | −0.25 |
| 3 | 3 | 0.30 | 0.008 | 0.008 | 0.015 | 0.053 | 0.054 | 0.14 | 0.14 | 0.098 | +0.15 |
| 5 | 2 | 0.30 | 0.015 | 0.015 | 0.026 | 0.092 | 0.097 | 0.25 | 0.25 | 0.17 | −1.05 |
| 8 | 2 | 0.30 | 0.017 | 0.015 | 0.028 | 0.099 | 0.11 | 0.27 | 0.26 | 0.18 | −1.20 |
| 8 | 3 | 0.30 | 0.018 | 0.016 | 0.023 | 0.073 | 0.077 | 0.20 | 0.19 | 0.13 | +0.17 |
| 10 | 2 | 0.30 | 0.016 | 0.016 | 0.029 | 0.10 | 0.11 | 0.28 | 0.27 | 0.18 | −1.21 |

Six transport schemes were compared at $Ma = 3$ with $\Delta v = 0.5$, $\Delta x = 0.1\,\lambda_1$ and the uniform cubature. Two computations that differed only in the random displacements and in the averaging interval agreed within $3 \times 10^{-4}$ of the jump in $\rho$. With the van Leer limiter and the cubature of the first line of Table 3 the fluxes of the time-averaged solution are equal to the Rankine–Hugoniot values to $3 \times 10^{-6}$. Halving $\Delta t$ with half the points per step changed nothing, so only the number of points per unit time matters. A sphere of radius $7\sqrt{RT_2}$ and a domain of $\pm 20\,\lambda_1$ changed the profiles by less than $10^{-3}$ of the jump. The monotonised central limiter gave the same profiles as van Leer's within $5 \times 10^{-5}$. With minmod and superbee the profiles differed by $4 \times 10^{-4}$ and $1.1 \times 10^{-3}$, and the fluxes were two to three times less uniform. The flux-corrected scheme of [13] was equivalent at $\Delta x = 0.1\,\lambda_1$, but at $0.2\,\lambda_1$ its mass flux was constant only to $1.5 \times 10^{-3}$. First-order upwinding widened the shock to $3.013\,\lambda_1$. The beam operator (38) of the limit of infinite Mach number was tested alone on a homogeneous state. It conserved the invariants to $3 \times 10^{-15}$. The loss rate of the beam was 0.993, 0.9975 and 0.9988 of the exact collision frequency at $\Delta v = 0.080$, 0.049 and $0.034\,u_1$; the deficit is the part of the collisions that the projection drops and it is proportional to $\Delta v^2$. The rate of change of $\langle v_x^2 \rangle$ was within $2 \times 10^{-4}$ of the exact value for isotropic scattering. In the comparison of cubature sizes at $Ma = 3$ with the uniform lattice, $7.2 \times 10^4$, $1.4 \times 10^5$, $2.9 \times 10^5$, $5.7 \times 10^5$, $1.1 \times 10^6$ and $2.3 \times 10^6$ points per step gave thicknesses of 2.820, 2.833, 2.849, 2.858, 2.862 and $2.864\,\lambda_1$.

In the shock computations of Table 3 the fluxes are constant to $1.3 \times 10^{-4}$ at $Ma = 5$, $8 \times 10^{-5}$ at $Ma = 8$, $1.0 \times 10^{-4}$ at $Ma = 10$ and $1.5 \times 10^{-4}$ at $Ma = 15$ and 20; the standard error of the block means is $10^{-4}$ of the jump in $\rho$ and $T$ at $Ma = 5$ and below that at $Ma \geq 8$. In the limit of infinite Mach number the smallest $q/(\rho_1 u_1^3)$ changes from $-0.14910$ to $-0.14915$ and the largest $\sigma/(\rho_1 u_1^2)$ from 0.15443 to 0.15453 between the two finest velocity steps. Linear extrapolation in $\Delta v^2$ from these two steps gives $q_{\min} = -0.14920\,\rho_1 u_1^3$ and $\sigma_{\max} = 0.15464\,\rho_1 u_1^2$. The $\theta_2$ of the discrete upstream state exceeds $3/16$ by the factors 1.00051 and 1.00027 at these steps. At $Ma = 8$ the differences from DSMC fall by factors of 0.53 to 0.66 between $\Delta v = 0.5$ and 0.35, against 0.49 for $\Delta v^2$. Halving $\Delta x$ to $0.05\,\lambda_1$ changed the thickness from 2.851 to $2.856\,\lambda_1$ at $Ma = 3$, and from 2.2080 to $2.2003\,\lambda_1$ at infinite Mach number with $\Delta v = 0.0444\,u_1$.

Table S8: Projection method, homogeneous gas at $\rho = \theta = 1$. Rates are divided by the exact values.

| | $\Delta v = 0.5$ | $\Delta v = 0.35$ | $\Delta v = 0.25$ |
| --- | --- | --- | --- |
| invariants, change in one step | $2.2 \times 10^{-16}$ | $2.2 \times 10^{-16}$ | $4.2 \times 10^{-17}$ |
| $\max \lvert Q \rvert$ of a Maxwellian | $1.1 \times 10^{-17}$ | $3.0 \times 10^{-17}$ | $4.1 \times 10^{-17}$ |
| collision frequency | 1.0026 | 1.0030 | 1.0038 |
| decay rate of the stress | $0.962 \pm 0.005$ | $0.980 \pm 0.003$ | $0.991 \pm 0.001$ |
| decay rate of the heat flux | $0.977 \pm 0.005$ | $0.986 \pm 0.004$ | $0.989 \pm 0.004$ |
| relaxed fourth moment, constant kernel | 0.974 | 0.984 | 0.990 |
| collision rate retained | 0.948 | 0.975 | 0.986 |

*DSMC.* The downstream state was tested with averages of $\rho$, $u$ and $T$ over the region $8 \leq x/\lambda_1 \leq 18$; in the same region the measured collision rate divided by the equilibrium rate of hard spheres is 1 within $4 \times 10^{-5}$. The computation at $Ma = 10$ with the cell width and the time step both halved had 24 ensembles, and the two solutions were compared over $-8 \leq x/\lambda_1 \leq 6$. They differ by at most $1.3 \times 10^{-4}$ of the jump in $\rho$, $5.0 \times 10^{-4}$ in $T$ and $9.1 \times 10^{-4}$ in $T_{xx}$; the largest differences lie between $x = -2\,\lambda_1$ and $-1.5\,\lambda_1$. The density thickness is $2.2359 \pm 0.0005$ with the standard parameters and $2.2357 \pm 0.0007$ with the halved ones, as means over the ensembles; the estimator of Table 5 of the main text, applied to the mean profile, gives 2.2360 for the first. The computation for $Ma \to \infty$ has the cell width and, in units of $\lambda_1/u_1$, the time step of $Ma = 20$. The computations at $Ma = 50$ and 100 have fluxes that are constant to $4 \times 10^{-5}$ and downstream states within $3 \times 10^{-5}$ of the Rankine–Hugoniot values. The straight line in $1/Ma^2$ through the DSMC thicknesses at $Ma = 15$ and 20 gives 2.1928, 2.1914 and $2.1910\,\lambda_1$ at $Ma = 50$, 100 and in the limit, against the computed 2.1911, 2.1903 and $2.1904\,\lambda_1$.

## S6 Computing times per iteration

On one NVIDIA RTX 2080 Ti GPU (11 GB, double precision) an FSM iteration with 288 directions took 17 s for $N = 64$ and 35 s for $N = 80$ with 177 cells, 59 s for $N = 80$ with 292 cells, and 63 s for $N = 96$ with 177 cells; with the delta-function beam and $N = 96$ it took 44 s. With 128 directions it took 28 s for $N = 80$ with 292 cells and 22 s for $N = 96$ with the delta-function beam and 177 cells. A DGFS iteration with the split and 288 directions took 26 s for 276 solution points and 42 s for 459 points at $N = 64$, and 56 s and 91 s at $N = 80$; with $N = 96$ and 276 points it took 121 s on an NVIDIA Quadro RTX 8000 GPU. The projection method at $Ma = 3$ with $2.9 \times 10^5$ cubature points per step took 15 minutes on the GPU and about seven hours on sixteen CPU cores. The grids and times of the solutions of the paper are listed in Table 7 of the main text. Most deterministic solutions used the GPU with 11 GB of memory; the projection solutions with about $10^6$ stored velocity nodes used GPUs with 40 to 80 GB.

## S7 Further figures

Fig. S1 adds to the phase-space picture of Fig. 5 of the main text the reduced distribution $F(x, v_x) = \int f \, \mathrm{d}v_y \, \mathrm{d}v_z$ at seven positions through the shock at $Ma = 20$: at $x = -4\,\lambda_1$ the molecules that travel upstream against the beam form a tail two to three orders of magnitude below the beam.

Figs S2 and S3 show the profiles of the nine moments at $Ma = 3$, 8, 15 and 20 for every method; on the scale of these figures the solutions coincide, and their differences are given in Section 5.2 of the main text.

Fig. S4 shows the profiles of the three solutions in the limit of infinite Mach number, whose peak values and differences are given in Section 5.4 of the main text.

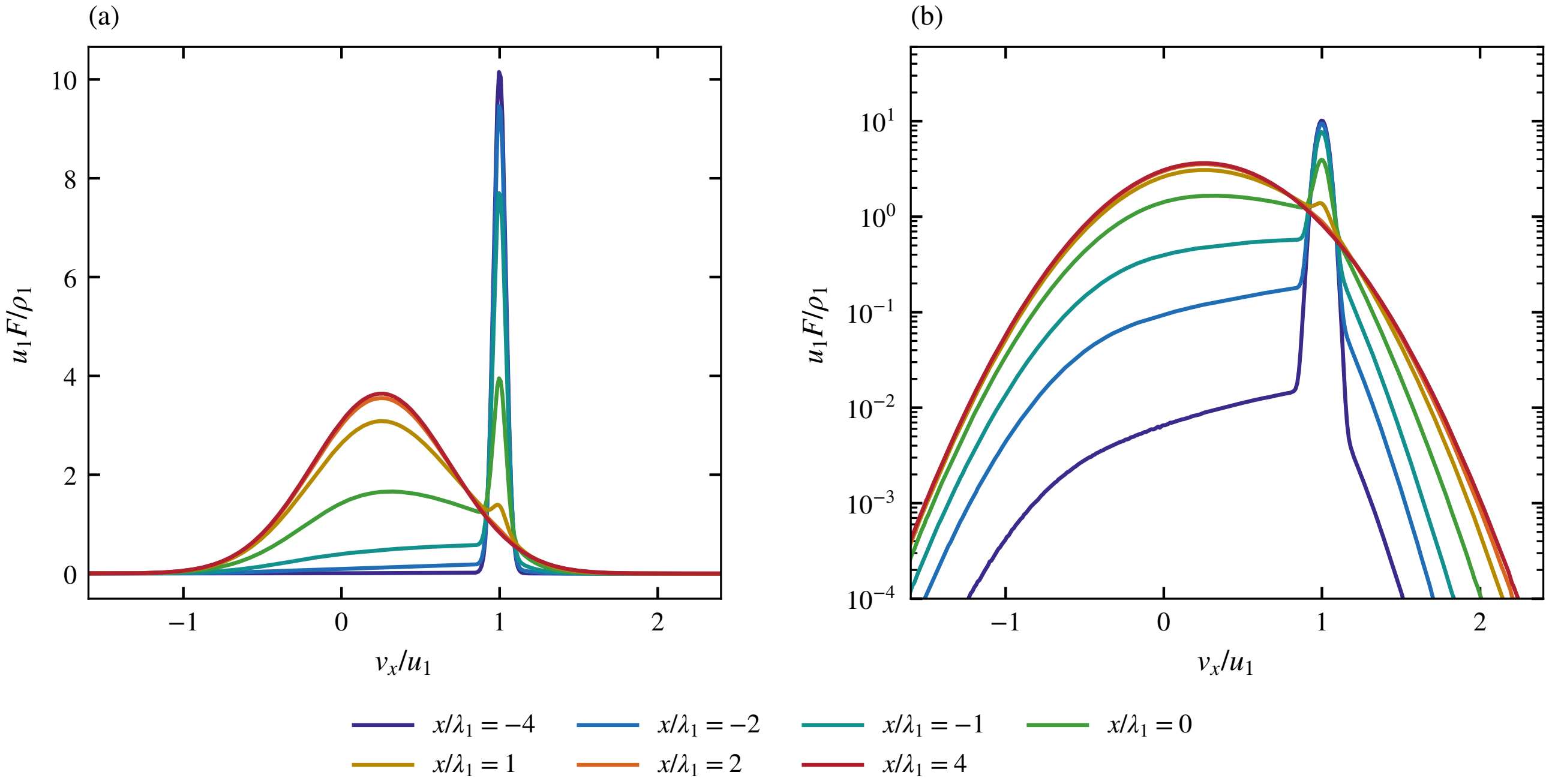


Figure S1: Reduced distribution $u_1F(x, v_x)/\rho_1$ of the DSMC solution at $Ma = 20$ at seven positions $x/\lambda_1 = -4$ to 4, on (a) a linear and (b) a logarithmic scale.

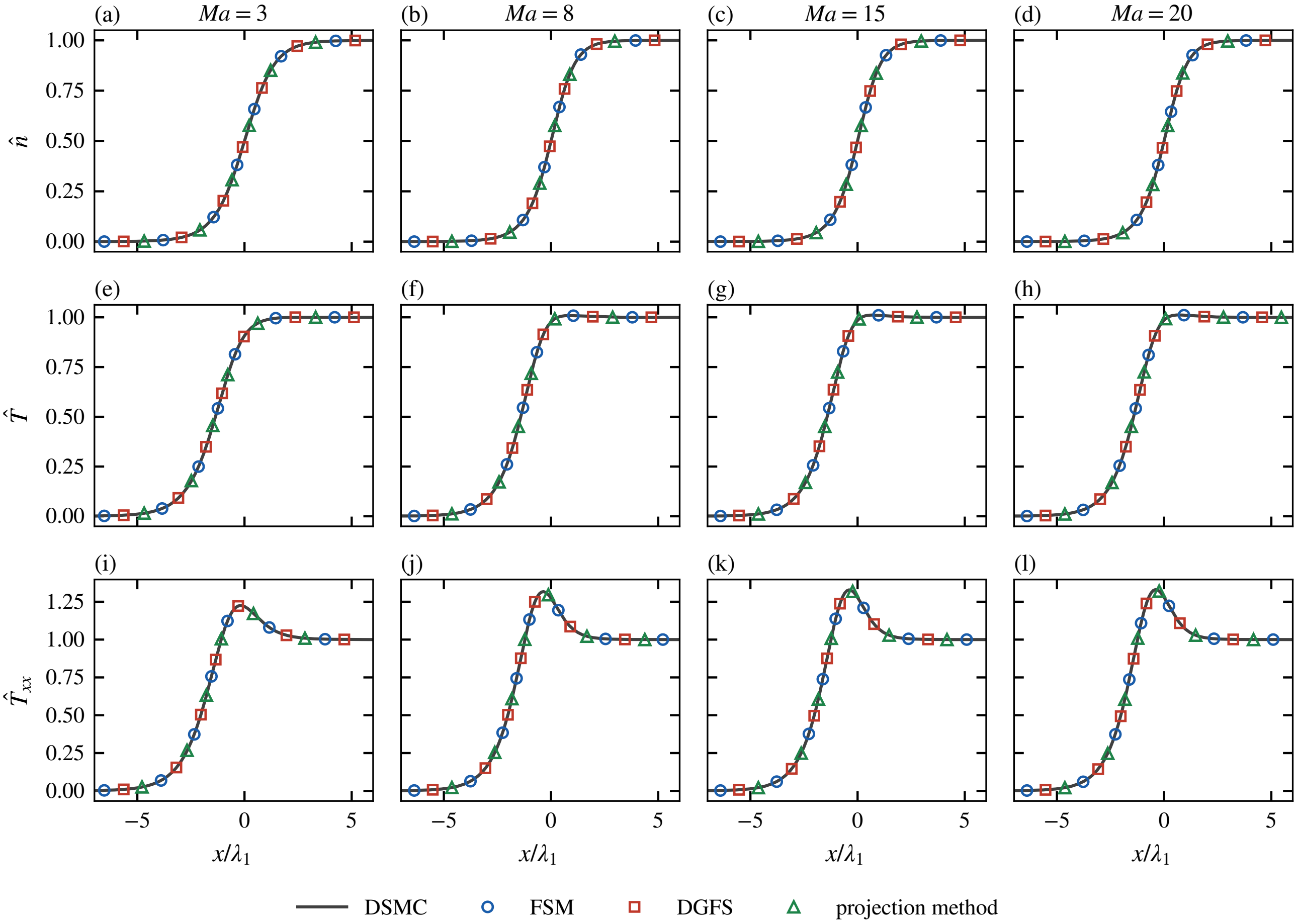


Figure S2: Normalised rise of (a–d) the density, (e–h) the temperature and (i–l) the longitudinal temperature at $Ma = 3, 8, 15$ and $20$ (columns). DSMC is shown as a line, and the deterministic solutions as symbols at a subset of their points. DGFS appears at all four Mach numbers (at $Ma = 20$ stopped at its limit of 1200 iterations before the tolerance was met).

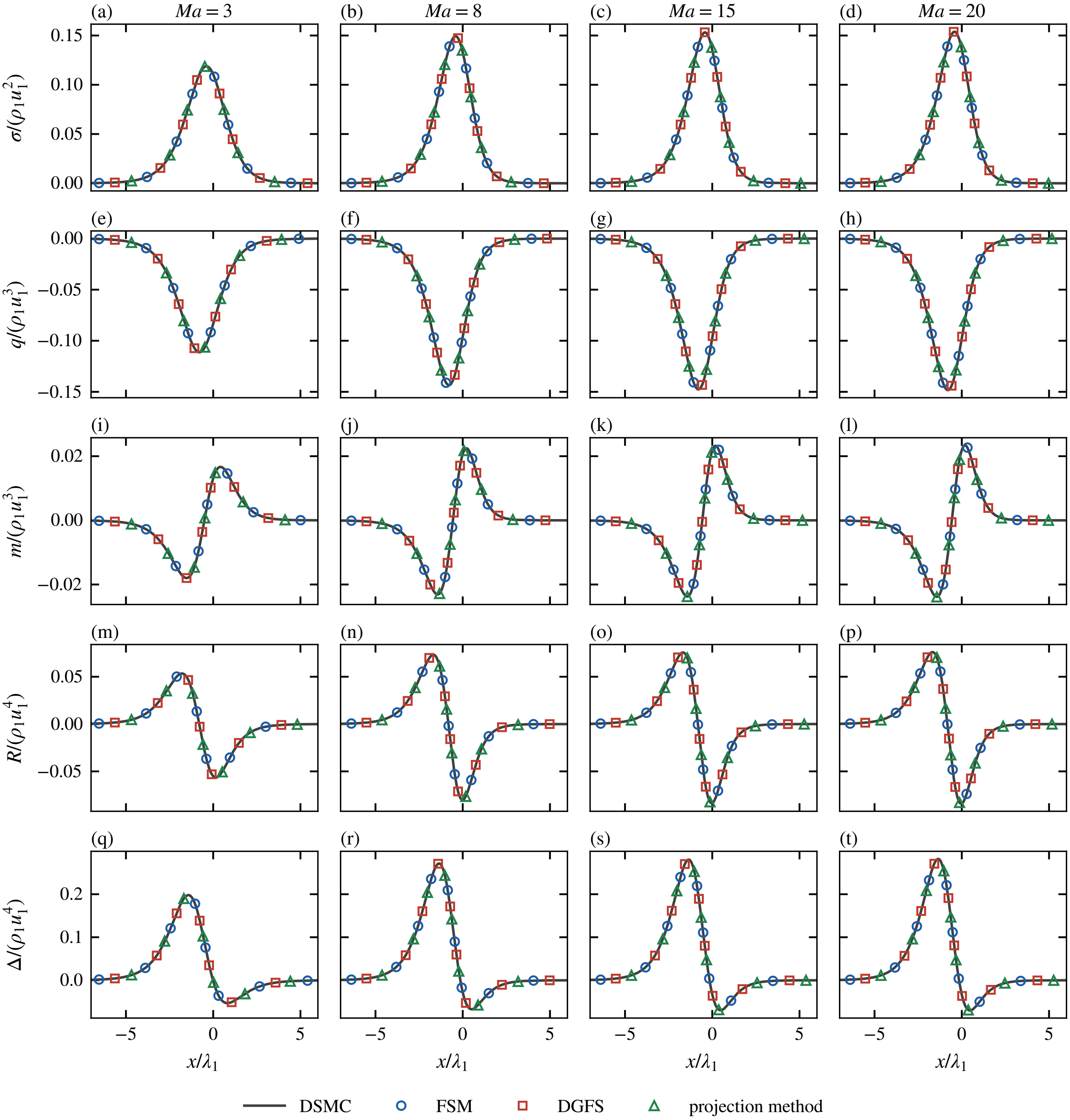


Figure S3: Profiles of (a–d) the stress $\sigma$, (e–h) the heat flux $q$ and (i–t) the moments $m$, $R$ and $\Delta$, divided by $\rho_1 u_1^k$ with $k$ the order of the moment, at $Ma = 3$, 8, 15 and 20 (columns). Methods as in Fig. S2.

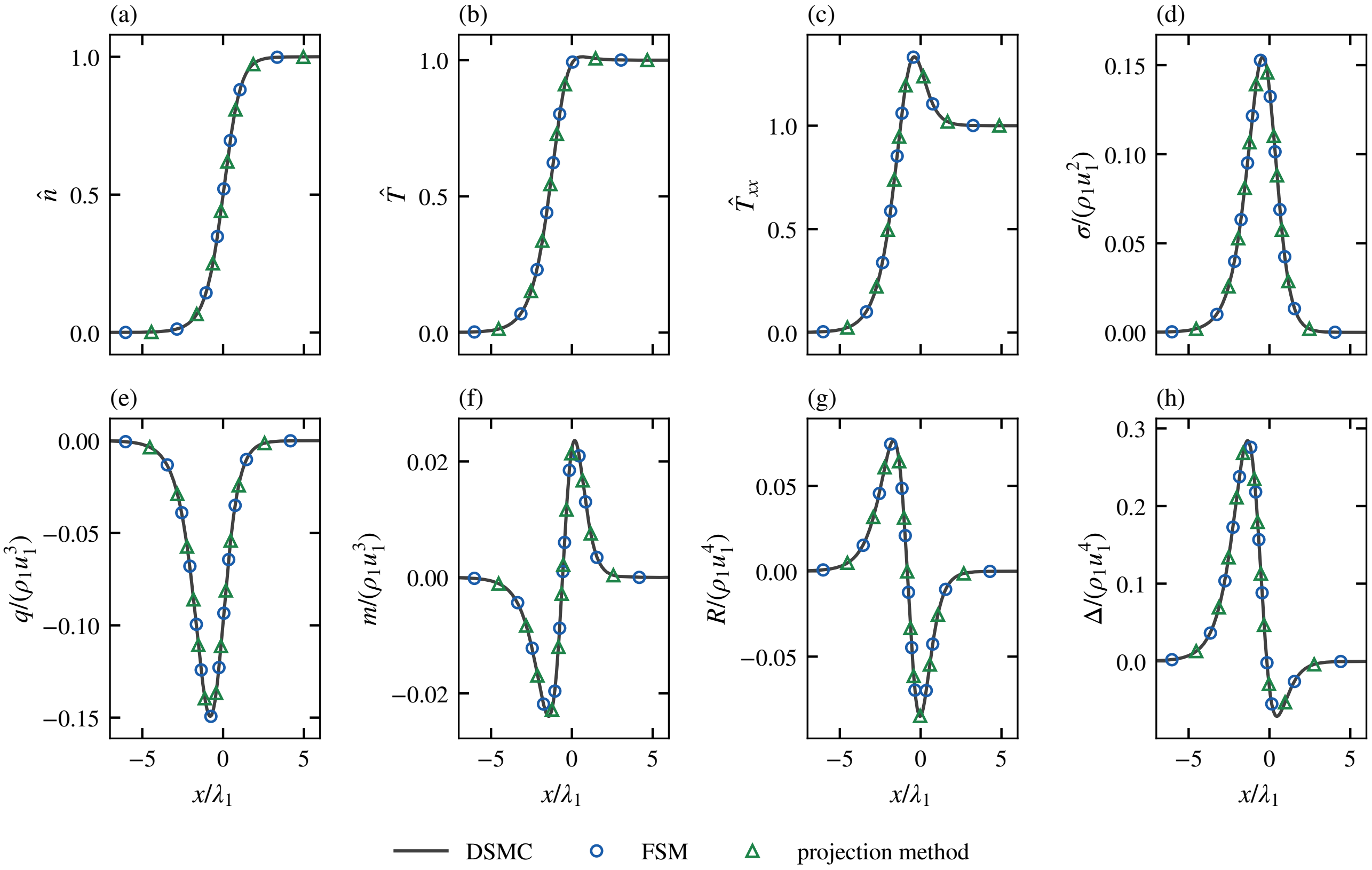



Figure S4: Shock at infinite Mach number: (a–c) normalised rises of the density, the temperature and the longitudinal temperature, (d–h) $\sigma$, $q$, $m$, $R$ and $\Delta$ divided by $\rho_1 u_1^k$, for DSMC, FSM and the projection method.



\end{document}